\documentclass[reprint,aps,prd,showpacs,eqsecnum,twocolumn,superscriptaddress]{revtex4-1}
\usepackage{amsmath,amssymb,graphicx,color,ulem,multirow,inputenc}
\usepackage{hyperref,ulem,url}
\hypersetup{colorlinks=true}

\begin{document}

\title{Black-hole spin-down via the Blandford-Znajek mechanism in binary neutron star merger} 

\author{Kenta Kiuchi}
\affiliation{Max Planck Institute for Gravitational Physics (Albert Einstein Institute), Am M\"{u}hlenberg, Potsdam-Golm, 14476, Germany}
\affiliation{Center for Gravitational Physics and Quantum Information, Yukawa Institute for Theoretical Physics, Kyoto University, Kyoto 606-8502, Japan}

\author{Joaquin Pelle}
\affiliation{Max Planck Institute for Gravitational Physics (Albert Einstein Institute), Am M\"{u}hlenberg, Potsdam-Golm, 14476, Germany}

\author{Alexis Reboul-Salze}
\affiliation{Max Planck Institute for Gravitational Physics (Albert Einstein Institute), Am M\"{u}hlenberg, Potsdam-Golm, 14476, Germany}

\author{Yuichiro Sekiguchi}
\affiliation{Department of Physics, Toho University, Funabashi, Chiba 274-8510, Japan}
\affiliation{Center for Gravitational Physics and Quantum Information, Yukawa Institute for Theoretical Physics, Kyoto University, Kyoto 606-8502, Japan}

\author{Masaru Shibata}
\affiliation{Max Planck Institute for Gravitational Physics (Albert Einstein Institute), Am M\"{u}hlenberg, Potsdam-Golm, 14476, Germany}
\affiliation{Center for Gravitational Physics and Quantum Information, Yukawa Institute for Theoretical Physics, Kyoto University, Kyoto 606-8502, Japan}

\date{\today}
\begin{abstract}
We report a black hole spin-down via the Blandford-Znajek mechanism in a fully general relativistic neutrino-radiation transfer magnetohydrodynamics simulation of a binary neutron star merger  employing a grid spacing of $12.5~{\rm m}$. The seed magnetic field amplified by the Kelvin-Helmholtz instability at the merger grows to a large-scale field via the transverse cascade of the magnetorotational instability inside a massive accretion torus around a black hole formed at $\approx 25~{\rm ms}$ after the merger. The large-scale magnetic field drives a relativistic Poynting flux with the isotropic-equivalent luminosity of $\sim 10^{50}$--$10^{51}~{\rm erg/s}$, and the magnetic-field line penetrating the black-hole horizon spins down the black hole. The black-hole spin-down rate, the outgoing Poynting flux luminosity, and the outgoing angular momentum flux luminosity measured on the horizon are consistent with an analytical estimate within factors of $4$, $4$, and $2$, respectively.
\end{abstract}

\maketitle

{\it Introduction}.--
Association of the short gamma-ray burst GRB170817A with the binary neutron star merger event GW170817~\cite{Goldstein:2017mmi,Savchenko:2017ffs,LIGOScientific:2017vwq,LIGOScientific:2017ync} is the first smoking gun of the merger hypothesis for the central engine of the short gamma-ray bursts~\cite{Eichler:1989,Narayan:1992iy} (see also \cite{Sadeh:2024ywm} as an alternative scenario). Although whether a black hole or a magnetar is the central engine is still under debate~\cite{Metzger:2010pp,Metzger:2018qfl}, the non-detection of the radio brightening due to the energy injection via the magnetar spin-down suggests that the black hole would be formed in this particular event~\cite{Margalit:2017dij,Shibata:2017xdx,Rezzolla:2017aly}. To launch a relativistic jet from the merger remnant composed of the black hole and massive torus, which is necessary to be observed as the short gamma-ray burst~\cite{Nakar:2007yr,Berger:2013jza}, the Blandford-Znajek mechanism~\cite{Blandford:1977} is a fascinating scenario because of the black-hole rotational energy budget of $O(10^{53})~{\rm erg}$ (see below). 

This scenario has been extensively explored in the compact binary merger context since its detection~\cite{Fernandez:2018kax,Christie:2019lim,Gottlieb:2023est,Gottlieb:2023sja,Gottlieb:2024mwu,Rainho:2025ykl}. However, a complete picture is yet elusive since the following key factors still remain uncertain. One is that the origin of the strong, large-scale magnetic field, which is a necessary condition for the Blandford-Znajek mechanism, is uncertain.  Some of the previous simulations initialized a strong large-scale magnetic field {\it after} a black hole is formed or in the massive torus in equilibrium~\cite{Fernandez:2018kax,Christie:2019lim,Gottlieb:2023est,Gottlieb:2023sja,Gottlieb:2024mwu} but the origin of such a field remains unclear~\footnote{Although Ref.~\cite{Rainho:2025ykl} and related works initialized the magnetic field during the inspiral phase, the strong Poynting flux is launched only if they initialized the stellar-scale field strength of $\gtrsim 3.5\times 10^{16}~{\rm G}$, which can not be justified by the Kelvin-Helmholtz instability-driven kinematic dynamo. Their weakly magnetized models with initial magnetic field strengths of $6.4$--$9.5\times 10^{15}~{\rm G}$ could not reproduce the strong Poynting flux. Note that their field strength $B_{\rm max}$ seems to absorb a $1/\sqrt{4\pi}$ factor. Therefore, we correct the field strength mentioned above}. 
The second is that no simulations conducted to date in the merger context show a spin-down of the black hole, which is a smoking gun of the Blandford-Znajek mechanism, i.e., the black-hole rotational energy extraction via the magnetic field penetrating the black-hole horizon
(see Ref.~\cite{Shibata:2023tho} for a black-hole spin-down in the collapsar context). We also note that most of the previous simulations in this context employ the Cowling approximation~\cite{Fernandez:2018kax,Christie:2019lim,Gottlieb:2023est,Gottlieb:2023sja,Gottlieb:2024mwu}. Therefore, it is infeasible to simulate the black-hole spin-down by construction. 

Recent progress in binary neutron star merger simulations suggests that resolving the Kelvin-Helmholtz instability~\cite{Rasio:1999} and the magnetorotational instability~\cite{Balbus-Hawley:1991} is key to large-scale field generation. Due to the very efficient growth of the magnetic field via the Kelvin-Helmholtz instability at the merger, the neutrino viscosity or neutrino drag does not hamper the ideal magnetorotational instability~\cite{Guilet:2016sqd,Kiuchi:2023obe,Kiuchi:2026pgb}. 
The turbulence generated by the magnetorotational instability activates the $\alpha\Omega$ dynamo~\cite{Brandenburg:2004jv,Reboul-Salze:2021}, which results in the large-scale magnetic field generation~\cite{Kiuchi:2023obe,Kiuchi:2026thl}. 
Whether or not the $\alpha\Omega$ dynamo builds up the large-scale magnetic field during the remnant massive neutron star phase could be determined by the condition $t_{\rm life} \gg P_{\alpha\Omega}\sim O(10)~{\rm ms}$~\cite{Kiuchi:2023obe,Kiuchi:2026thl} where $t_{\rm life}$ and $P_{\alpha\Omega}$ are the lifetime of the remnant massive neutron star and the period of the $\alpha\Omega$ dynamo, respectively. The caveat from these simulations is that one needs to employ a very high spatial resolution with $\Delta x \le 12.5~{\rm m}$ to resolve the efficient Kelvin-Helmholtz instability and the subsequent magnetorotational instability inside a remnant massive neutron star. However, for the case of $t_{\rm life}\sim P_{\alpha\Omega}$, a mechanism responsible for the large-scale field generation during a black hole-torus phase is still not well understood. 

These facts motivate us to revisit a binary neutron star merger simulation, which results in $t_{\rm life}=O(10)~{\rm ms}$. In Ref.~\cite{Kiuchi:2022nin}, we conducted a simulation for such a binary neutron star merger model, but the employed resolution $150~{\rm m}$ is not fine enough to capture the Kelvin-Helmholtz instability and the magnetorotational instability, particularly during the hypermassive neutron star phase and early black hole-accretion torus phase, likely underestimating the large-scale magnetic field strength in the remnant system. 
It could result in an earlier jet launching than the timescale of $>O(1)~{\rm s}$ speculated in Ref.~\cite{Kiuchi:2022nin}.

We conduct a fully general relativistic neutrino radiation-transfer magnetohydrodynamics simulation for a binary neutron star merger employing $\Delta x=12.5~{\rm m}$ on the Japanese supercomputer FUGAKU, which results in $t_{\rm life}\approx 25~{\rm ms}$. In this Letter, we report the spin-down of a black hole formed in the binary neutron star merger via the Blandford-Znajek mechanism.

{\it Numerics, model, and grid setup}.--
We employ the in-house numerical relativity code {\tt NANASI} for neutrino-radiation transport magnetohydrodynamics simulations of binary neutron star mergers in numerical relativity~\cite{Kiuchi:2022}. The details for the numerics implemented in the Einstein's equation, relativistic magnetohydrodynamics, neutrino-radiation transfer solvers, and the implementation of the mesh refinement technique can be found in Refs.~\cite{Kiuchi:2012qv,Kiuchi:2023obe,Kiuchi:2026pgb}. 

We employ the SFHo equation of state (EoS) for the neutron star matter~\cite{Steiner:2012rk}, and prepare a non-spinning equal-mass binary with $1.35$--$1.35M_\odot$. Because the SFHo EoS is relatively soft, the remnant massive neutron star transiently formed after the merger is short-lived~\cite{Sekiguchi:2015dma,Fujibayashi:2022ftg}. 
The initial orbital coordinate separation is set to be $\approx 44.4~{\rm km}$. We utilize a public spectral library {\tt FUKA} to generate an orbital eccentricity-reduced quasi-equilibrium configuration of the binary neutron star as initial data~\cite{Grandclement:2009ju,Papenfort:2011}. 

Sixteen concentric Cartesian nested domains are implemented in {\tt NANASI} to cover a wide dynamic range. The finest resolution is $\Delta x_{16}=12.5~{\rm m}$ and the one-sided grid number is $N=337$~\footnote{The grid index runs from $-N-1$ to $N$ in each  direction in a nested domain.}. The same grid number and resolution are prepared in each direction. We employ the 2:1 refinement rule. 
With this, the finest (coarsest) nested domain size is $L_{16}=8.45~{\rm km}~(L_1=276889.6~{\rm km})$, which enables us to resolve the Kelvin-Helmholtz instability~\cite{Rasio:1999} at the merger, the magnetorotational instability~\cite{Balbus-Hawley:1991} inside a remnant hypermassive neutron star as well as inside an accretion torus around a black hole, and a highly spinning black hole with high resolution. To reduce computational costs, we impose orbital-plane symmetry. Thanks to conservative mesh refinement techniques such as the reflux prescription, {\tt NANASI} preserves baryonic mass conservation with an error of $O(10^{-7})M_\odot$ up to the black hole formation~\cite{Kiuchi:2022}. The divergence-free condition and magnetic flux conservation are satisfied to machine precision~\cite{Kiuchi:2012qv,Neuweiler:2024jae}. 

To accelerate the simulation, we remove the finest (second-finest) domain with $\Delta x_{16}=12.5~{\rm m}~(\Delta x_{15}=25~{\rm m})$ at $t-t_{\rm merger}\approx 30~(70)~{\rm ms}$. To validate this strategy, we continue the simulation with $\Delta x_{16}=12.5~{\rm m}~(\Delta x_{15}=25~{\rm m})$ until $t-t_{\rm merger}\approx 40~(200)~{\rm ms}$. The total consumed CPU time is $190$ million core-hours on the Japanese supercomputer FUGAKU.

We initialize the confined poloidal magnetic field loop inside the two neutron stars during the inspiral phase by the prescription in Ref.~\cite{Kiuchi:2014}, assuming that the maximal field strength is $10^{15}~{\rm G}$. Although this field strength is much larger than the observed binary pulsars' field strength~\cite{Lorimer:2008se}, a very recent global numerical relativity magnetohydrodynamics binary neutron star merger simulation with $6.25~{\rm m}$ resolution and with the initialization of the binary pulsar motivated field strength of $3\times 10^{12}~{\rm G}$ demonstrates that the Kelvin-Helmholtz-instability-driven kinematic dynamo establishes the stellar-scale field strength of $\approx 10^{15}~{\rm G}$ within $5~{\rm ms}$ after the merger~\cite{Kiuchi:2026pgb}, which could justify the magnetic-field initialization employed in this paper.  

{\it Result}.--
The merger happens after about $5$ inspiral orbits. Throughout this Letter, we employ the post-merger time, where we define the merger time $t_{\rm merger}$ as the time when the gravitational wave amplitude achieves its peak. A hypermassive neutron star is transiently formed after the merger. It survives until $t-t_{\rm merger}\approx 25~{\rm ms}$~\cite{Sekiguchi:2015dma,Fujibayashi:2022ftg}. After that, a rapidly spinning black hole with $M_{\rm BH}\approx 2.57M_\odot$ and $\chi \approx 0.69$ surrounded by a massive torus with $M_{\rm torus}\approx 0.02M_\odot$ is formed~\footnote{We measure the torus mass at $\approx 30~{\rm ms}$ after the black hole formation (see also the Supplemental Material)}.
The black-hole rotational energy is~\cite{Christodoulou:1970wf}:
\begin{align*}
E_{\rm rot}(M_{\rm BH},\chi) &= M_{\rm BH}\left[1-\sqrt{\frac{1+\sqrt{1-\chi^2}}{2}}\right] 
\nonumber \\
&\approx 3.3 \times 10^{53}\,\mathrm{erg}.
\end{align*}

\begin{figure*}[t]
 	 \includegraphics[width=0.45\linewidth]{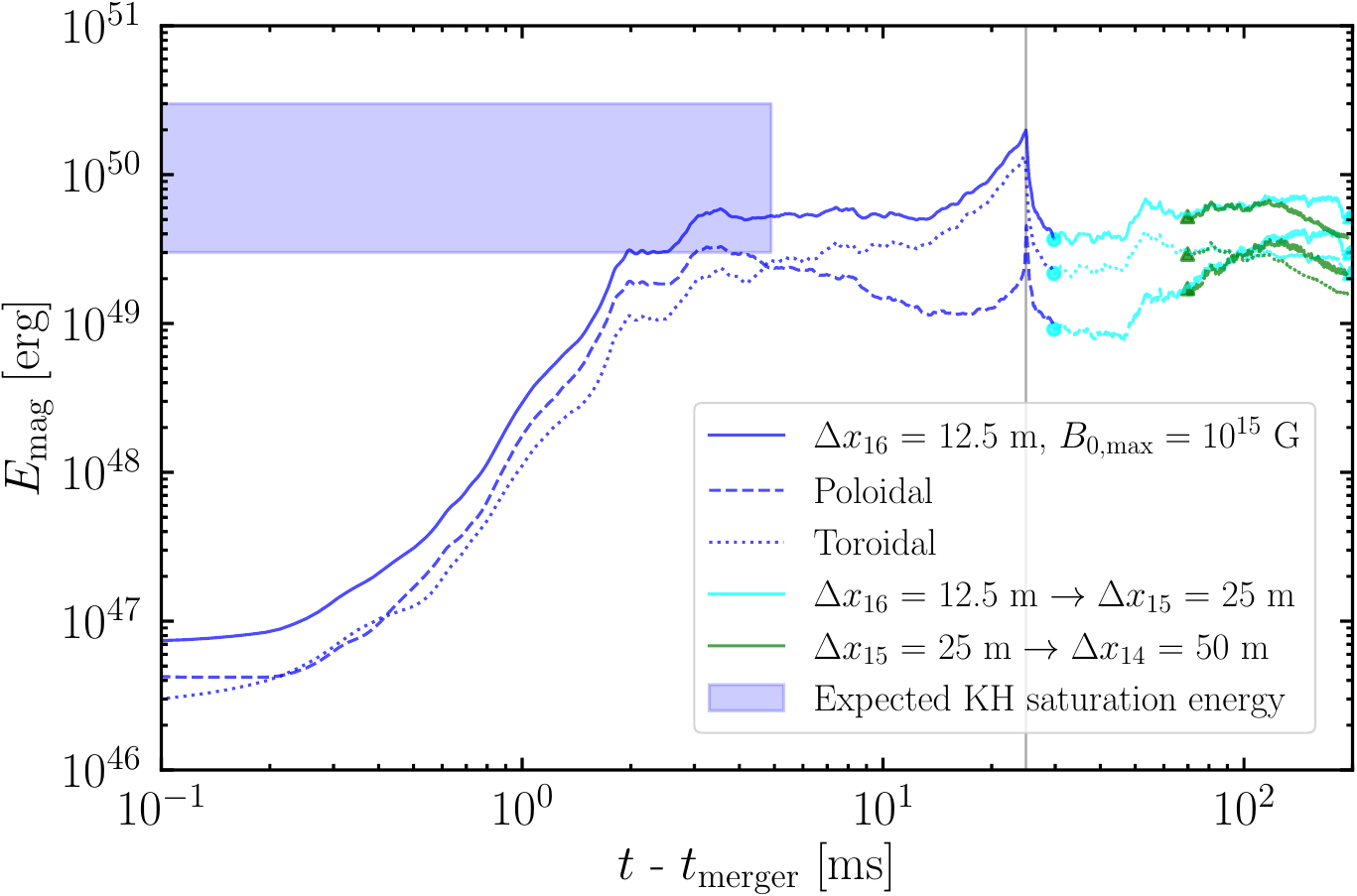}
     \includegraphics[width=0.45\linewidth]{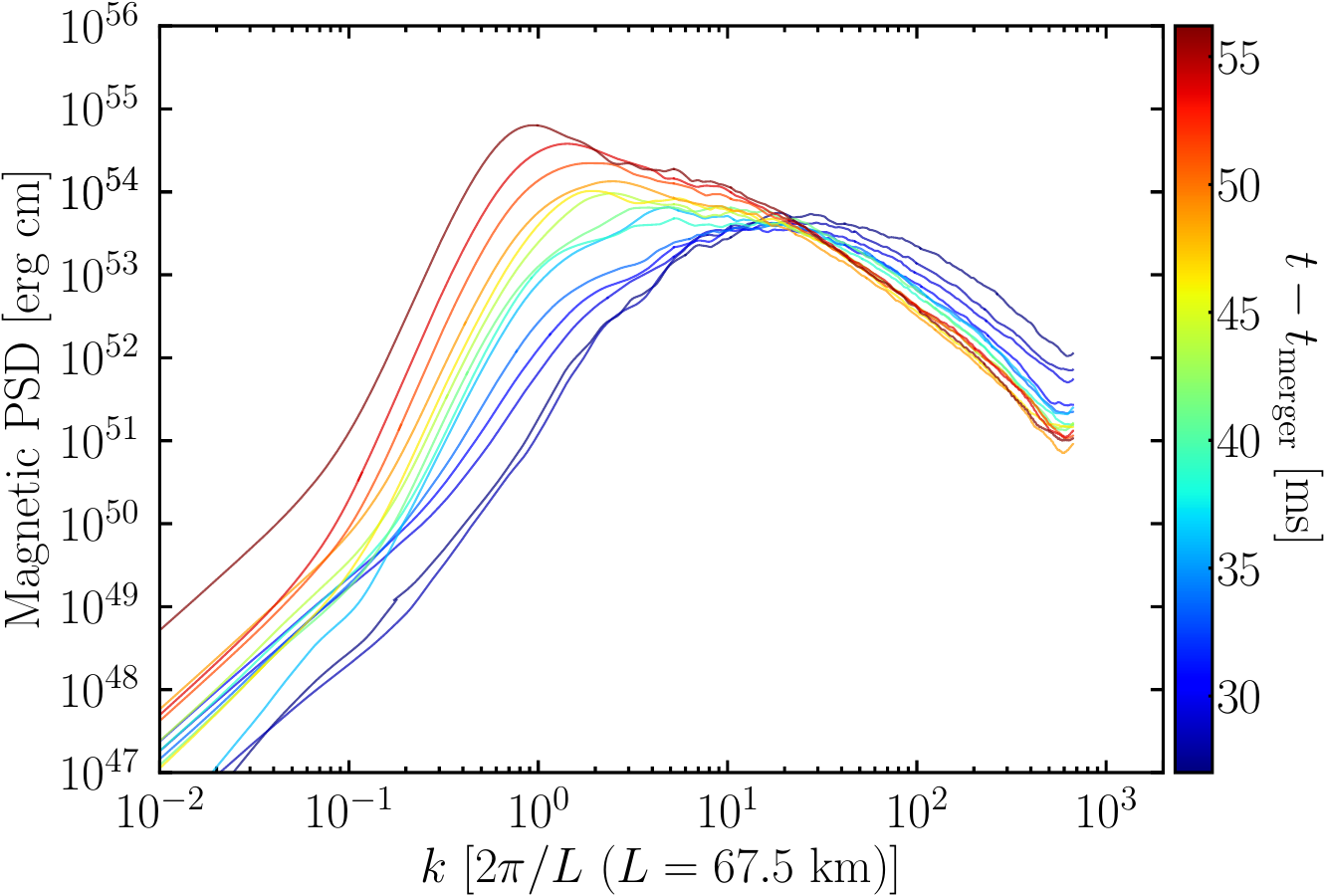}\\
     \includegraphics[width=0.45\linewidth]{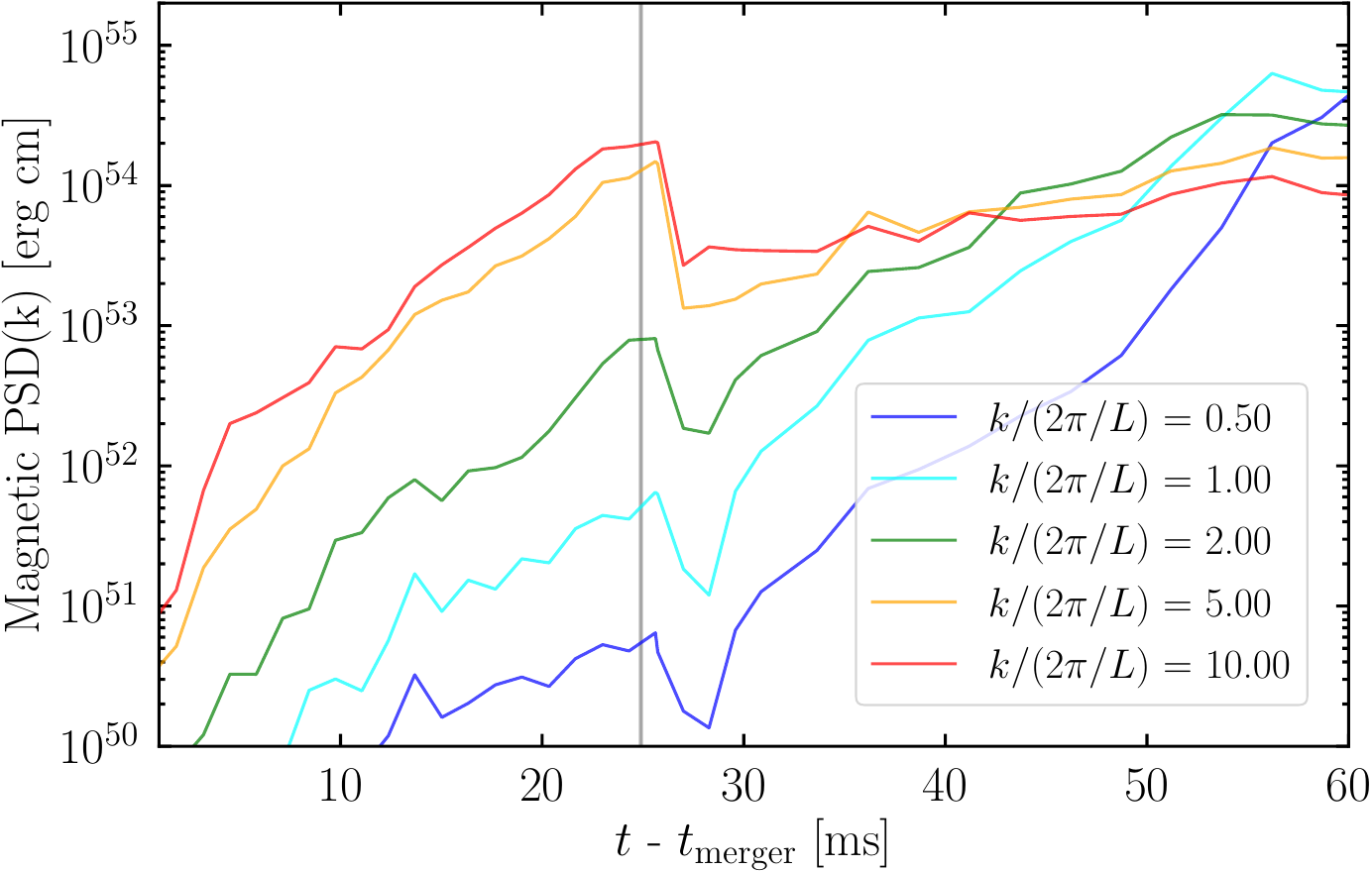}
     \includegraphics[width=0.45\linewidth]{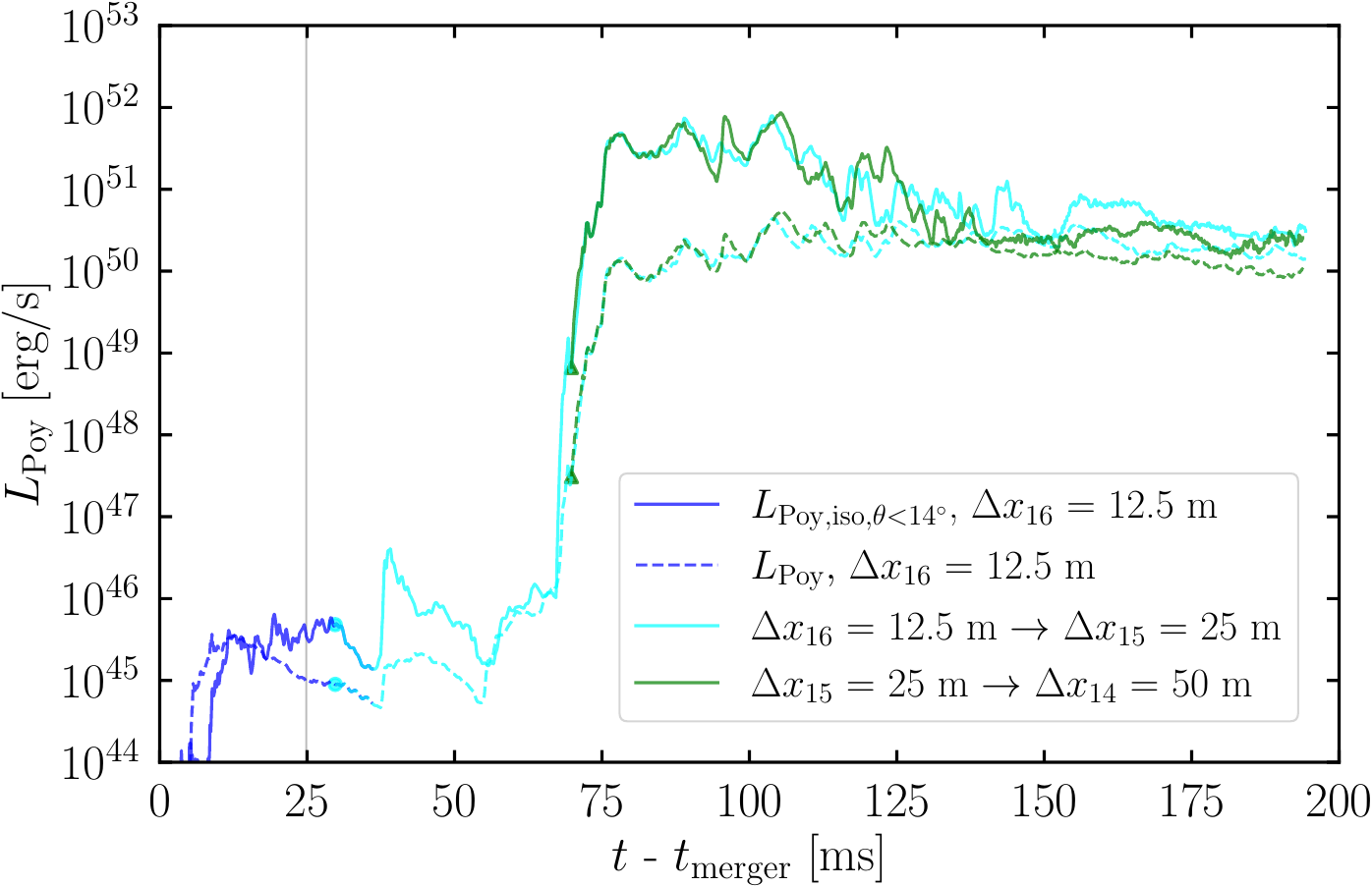}
 	 \caption{(Top-left) The electromagnetic energy. The solid, dashed, and dotted curves denote the total, poloidal, and toroidal energy, respectively. The color-shaded region is an expected saturation energy band due to the Kelvin-Helmholtz instability~\cite{Kiuchi:2026pgb,Aguilera-Miret:2020dhz,Aguilera-Miret:2021fre,Aguilera-Miret:2023qih,Aguilera-Miret:2024cor,Aguilera-Miret:2025nts,Palenzuela:2021gdo,Kiuchi:2017zzg,Kiuchi:2023obe}. 
     (Top-right) The magnetic power spectrum density during a certain time window, which is chosen as {\it after} the black hole formation and {\it before} the jet launching. 
     The size of the largest nested domain for the analysis is $k/(2\pi/L)\approx 0.03$. 
     (Bottom-left) Magnetic power spectrum density amplitude for selected wavenumber. $k/(2\pi/L)=0.5$ corresponds to the wavenumber at the peak amplitude of the kinetic power spectrum density during the accretion torus phase. 
     (Bottom-right) The isotropic equivalent (solid) and the raw (dashed) Poynting flux measured on a sphere with a radius of $500~{\rm km}$. We show all the panels as a function of the post-merger time. 
     In the top-left and bottom-right panels, the blue, cyan, and green curves are presented for $\Delta x_{16}=12.5~{\rm m}$, $\Delta x_{15}=25~{\rm m}$, and $\Delta x_{14}=50~{\rm m}$, respectively. The circle (triangle) symbol denotes the timing when the finest (second finest) domain with $\Delta x_{16}=12.5~{\rm m}~(\Delta x_{15}=25~{\rm m})$ is removed. 
     The vertical gray line presents the black hole formation. 
      }\label{fig:Poynting}
\end{figure*}

During the merger, the Kelvin-Helmholtz instability sets in at the contact interface of the two neutron stars. The electromagnetic energy achieves an efficient amplification up to $\approx 5 \times 10^{49}~{\rm erg}$ at $t-t_{\rm merger}\approx 3~{\rm ms}$ as plotted in the top-left panel of Fig.~\ref{fig:Poynting}, which is within an expected saturation energy band due to the Kelvin-Helmholtz instability~\cite{Kiuchi:2026pgb,Aguilera-Miret:2020dhz,Aguilera-Miret:2021fre,Aguilera-Miret:2023qih,Aguilera-Miret:2024cor,Aguilera-Miret:2025nts,Palenzuela:2021gdo,Kiuchi:2017zzg,Kiuchi:2023obe}. 

Although the Kelvin-Helmholtz instability-induced vorticities are dissipated by the shock waves generated by the collision of the neutron stars at $t-t_{\rm merger}\approx 2~{\rm ms}$, the Kelvin-Helmholtz instability-driven kinematic dynamo continues up to $t-t_{\rm merger} \approx 3~{\rm ms}$, which results in further amplification of the electromagnetic energy and establishes the Kazantsev spectrum~\cite{Kazantsev:1968,Kiuchi:2026pgb} (see the Supplemental Material).

After that, the magnetorotational instability takes over the role of generating the turbulence~\cite{Balbus-Hawley:1991}, and an effective electromotive force is generated by the turbulence~\cite{Kiuchi:2023obe,Brandenburg:2004jv}. 
It should be noted that the system has already entered the {\it non-linear phase} of the magnetorotational instability due to the Kelvin-Helmholtz instability. 
The sign flip in the butterfly diagram is likely to initiate, and the mean poloidal field starts to be generated during the hypermassive neutron star phase (see the Supplemental Material). However, since the lifetime of the hypermassive neutron star is comparable to an expected $\alpha\Omega$ dynamo period of $\sim 10~{\rm ms}$~\cite{Kiuchi:2023obe,Kiuchi:2026thl}, the star collapses to a black hole before the generated large-scale magnetic field grows strong enough to launch the Poynting flux. 

After the accretion torus formation, the large-scale field is continuously generated as shown in the time evolution of the magnetic power spectrum density (see the top-right panel of Fig.~\ref{fig:Poynting}). We find that it is not caused by the $\alpha\Omega$ dynamo because of the absence of the butterfly diagram. One potential caveat is that the orbital plane symmetry could suppress the $\alpha\Omega$ dynamo. However, the accretion torus formed after the black hole-neutron star merger shows the sign-flip pattern in the butterfly diagram both with and without the orbital plane symmetry, which likely indicates the emergence of the $\alpha\Omega$ dynamo in this system~\cite{Hayashi:2021oxy,Hayashi:2022cdq} (see the models Q4B5L and Q4B5n). Therefore, the orbital plane symmetry could not be the reason for the absence of the $\alpha\Omega$ dynamo during the accretion torus phase. 

Magnetic winding is also not the main effect, as the poloidal magnetic field also shifts towards larger scales (see the Supplemental Material). Indeed, the growth rate of the $k/(2\pi/L)=1$ mode with $L=67.5~{\rm km}$ is $\approx 0.09~{\rm ms^{-1}}$, as shown in the bottom-left panel of Fig.~\ref{fig:Poynting}, which is larger than the growth rate of the $\alpha\Omega$ dynamo inside the accretion torus $\sim 1/P_{\alpha\Omega} \approx 0.025$--$0.030~{\rm ms^{-1}}$~\cite{Hayashi:2024jwt,Kiuchi:2022nin}. 
A shearing box-like analysis of the simulation data indicates that the transverse cascade of the magnetorotational instability~\cite{Held:2022gds} is realized in our global simulation, which is likely responsible for the large-scale poloidal field generation (see the Supplemental Material). Also, the enhanced magnetic field exerts a buoyant force on the fluid elements, thereby generating the large-scale poloidal magnetic field due to flux freezing.

Consequently, the Poynting flux is launched by the generated large-scale field at $t-t_{\rm merger}\approx 65~{\rm ms}$, as plotted in the bottom-right panel of Fig.~\ref{fig:Poynting} (see the Supplemental Material for the detailed discussion and the 3D visualization~\cite{FUGAKU2026D}).
On the one hand, the isotropic-equivalent Poynting flux luminosity with an opening angle of $14^\circ$ reaches its peak $\sim 10^{52}~{\rm erg/s}$ at $t-t_{\rm merger}\approx 75~{\rm ms}$, and it starts to decay at $t-t_{\rm merger}\sim 100~{\rm ms}$. On the other hand, the raw Poynting flux luminosity stays almost constant $\sim 10^{50}$--$10^{51}~{\rm erg/s}$ for $t-t_{\rm merger}\gtrsim 75~{\rm ms}$, indicating that the opening angle starts to increase due to the enhanced Poynting flux and the decrease of the gas pressure support from the torus in the funnel region due to the post-merger mass ejection driven by the large-scale magnetic field for $t-t_{\rm merger} \gtrsim 100~{\rm ms}$~\cite{Hayashi:2021oxy} (see Supplemental Material).

We also confirm that energy and angular momentum conservation are satisfied within $1\%$ and $2\%$ accuracy throughout the entire evolution, which is likely acceptable for the purpose of this article (see Supplemental Material). 

\begin{figure}
 \includegraphics[width=0.90\linewidth]{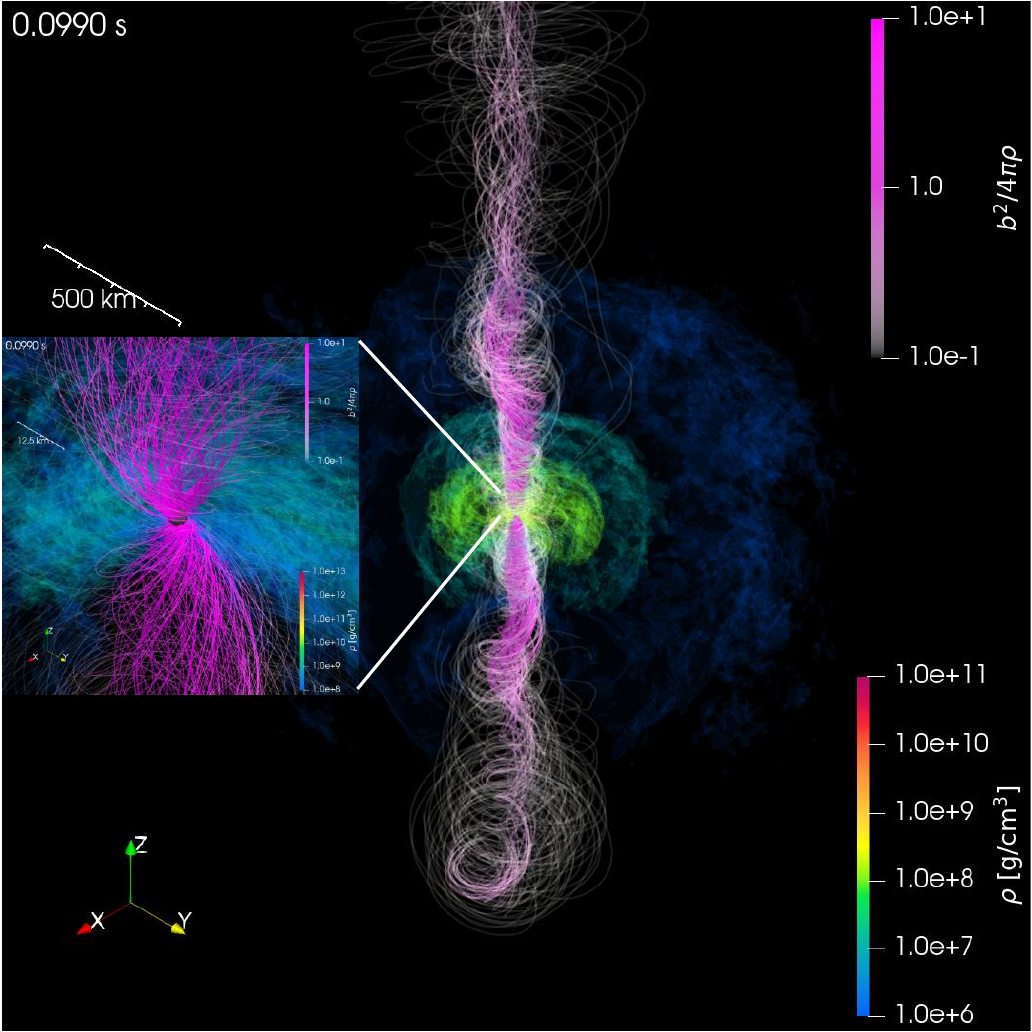}
 \caption{The magnetic-field line structure (purple) and the rest-mass density iso-contour (color) at $t-t_{\rm merger}\approx 100~{\rm ms}$. The inset shows a zoom-in, with the black sphere at the center representing the black hole (see also \cite{FUGAKU2026D}). 
 }\label{fig:B-field}
\end{figure}

\begin{figure*}[t]
 	 \includegraphics[width=0.45\linewidth]{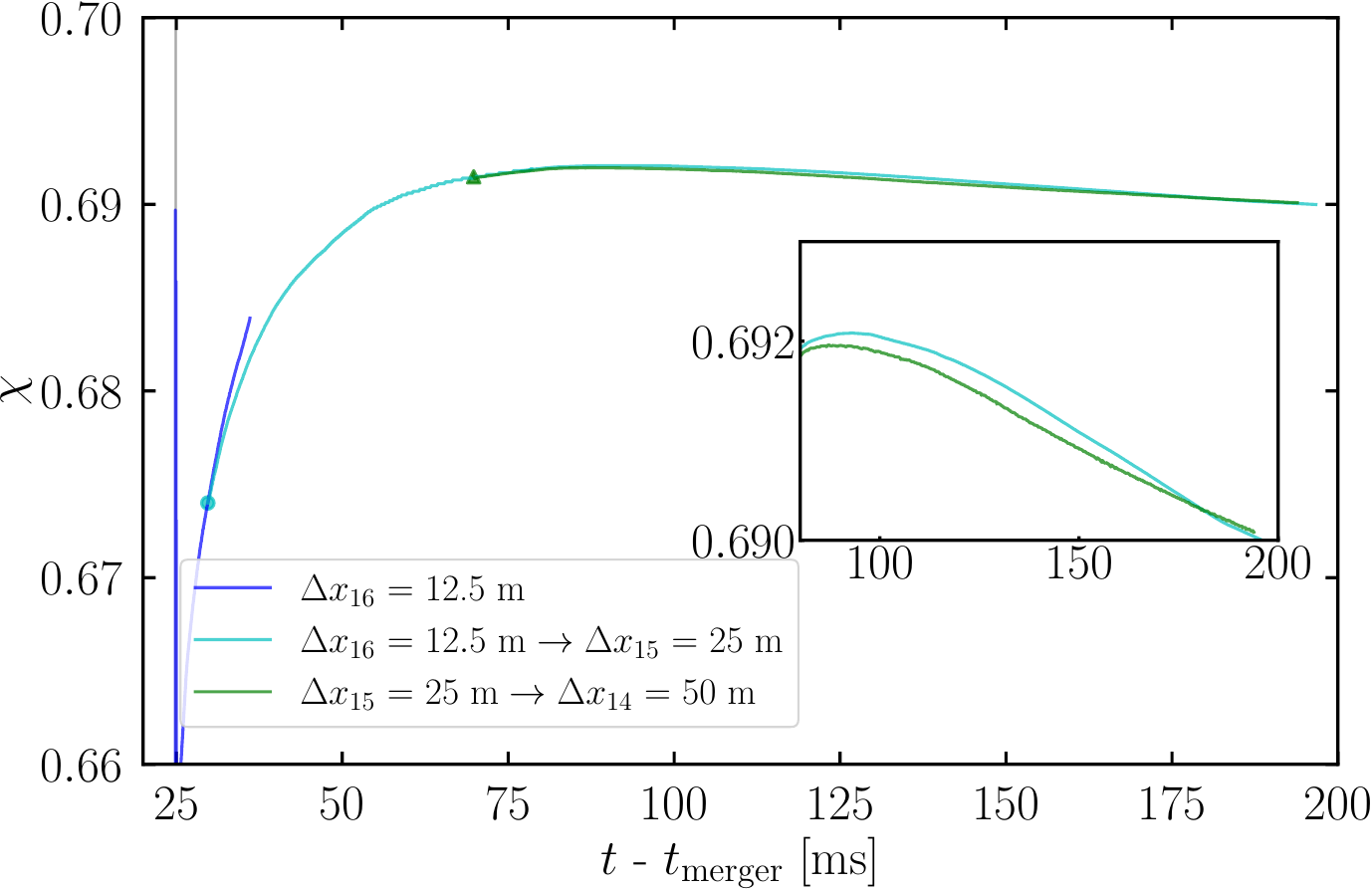}
      \includegraphics[width=0.45\linewidth]{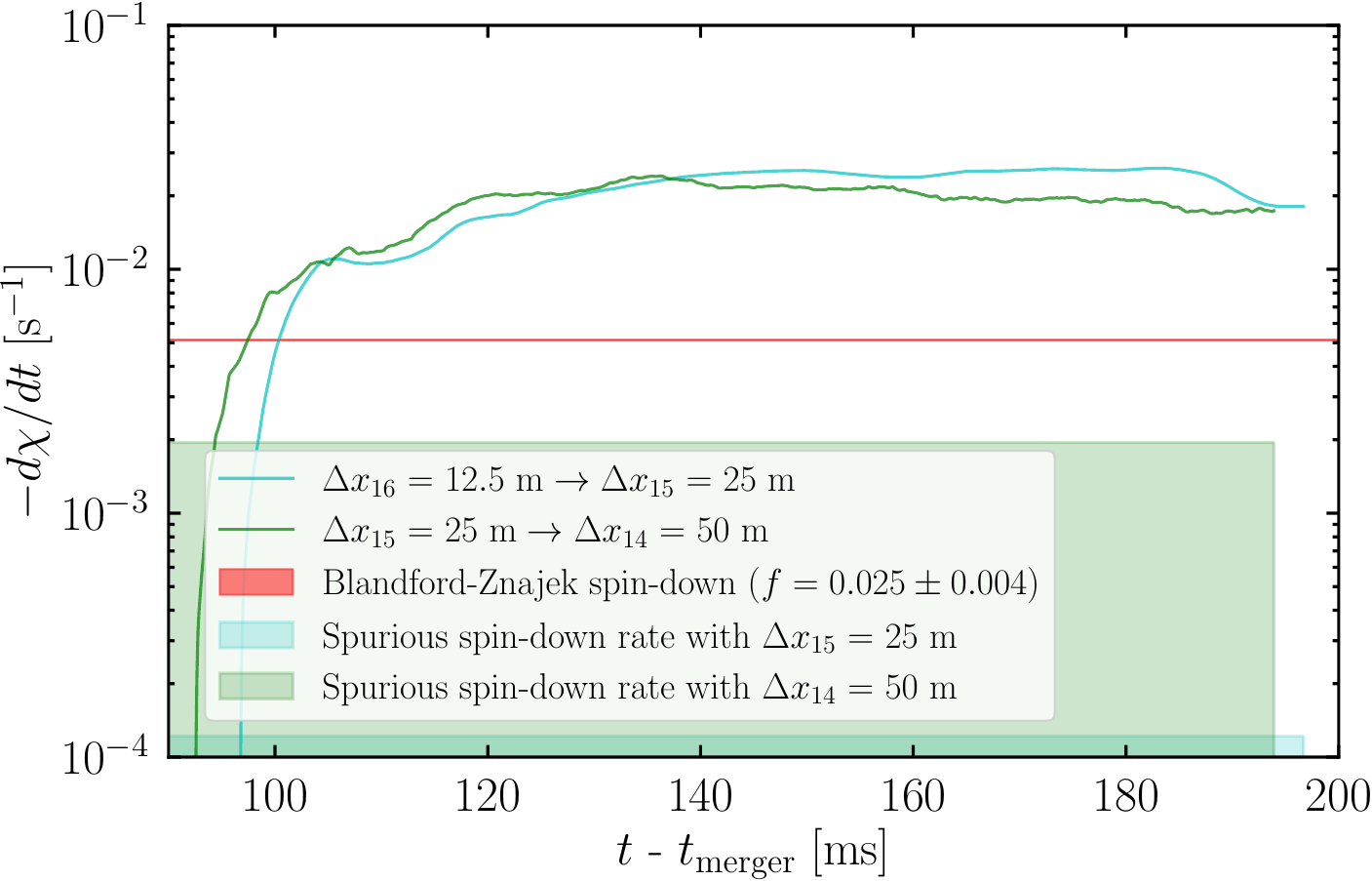}
 	 \caption{(Left) The non-dimensional black hole spin as a function of the post-merger time. The inset presents the zoom-in figure. (Right) The measured spin-down rate as a function of the post-merger time. The color shaded regions denote the spurious spin-down rate with $\Delta x_{15}=25~{\rm m}$ (cyan) and $\Delta x_{14}=50~{\rm m}$ (green). 
     The line style and legend are the same as Fig.~\ref{fig:Poynting}. 
     The red band presents an analytical estimate for the Blandford-Znajek spin-down rate with uncertainty in $f=\Omega_{\rm F}/\Omega_{\rm H}$ (see the text). 
      }\label{fig:spin_down}
\end{figure*}

The large-scale magnetic field generated via the transverse cascade of the magnetorotational instability penetrates the rapidly rotating black hole horizon (see Fig.~\ref{fig:B-field}), which is a necessary condition for the Blandford-Znajek mechanism~\cite{Blandford:1977}. 
The left panel of Fig.~\ref{fig:spin_down} plots a dimensionless black-hole spin as a function of the post-merger time, which indicates the spin-down after $t-t_{\rm merger}\sim 100~{\rm ms}$ (see the inset)~\footnote{Strictly speaking, the decrease of $\chi=J_{\rm BH}/M_{\rm BH}^2$ does not necessarily mean the black-hole spin down because the black-hole mass could increase due to the mass accretion. We confirm that $J_{\rm BH}$ decreases, i.e., the spin-down (see the Supplemental Material).}. We measure the black-hole spin in two independent ways, and the spin-down rate differs by $\approx 25\%$, which should be recognized as the systematics in the spin-down rate measurement (see Supplemental Material). 
Since it is well known that numerical diffusion due to the finite resolution causes a spurious spin-down~\cite{Fujibayashi:2020qda}, we quantify it by using the data in Ref.~\cite{Kiuchi:2022}, in which we simulated an unmagnetized binary neutron star merger with $1.2$--$1.5M_\odot$ and the SFHo equation of state with $\Delta x =150$, $200$, and $250~{\rm m}$~\footnote{The lifetime of the hypermassive neutron star is $\approx 16$--$17~{\rm ms}$, and the black hole mass and the non-dimensional spin are $\approx 2.54M_\odot$ and $0.62$--$0.66$, respectively, in this model. The accretion torus mass is $0.060$--$0.075M_\odot$ at $\approx 30~{\rm ms}$ after the black hole formation. The merger remnant resembles one in the Letter.}. We extrapolate the spurious spin-down rate to the resolutions employed in this Letter (see Supplemental Material). 

The right panel of Fig.~\ref{fig:spin_down} plots the measured spin-down rate as a function of the post-merger time. The color-shaded region shows the estimated spurious spin-down rate for $\Delta x_{15}=25~{\rm m}$ (cyan) and $\Delta x_{14}=50~{\rm m}$ (green). It shows that the measured spin-down rate is not very sensitive to the grid resolution employed and is $10$--$100$ times larger than the spurious spin-down rate. Given the black hole properties and the magnetic field line structures derived from the simulation, we analytically estimate the Blandford-Znajek spin-down rate~\cite{Membrane,Shibata:2023tho}:
\begin{align*}
\frac{d\chi_{\rm BZ}}{dt} &= - 9.3 \times 10^{-3}~{\mathrm{s}^{-1}} \left(\frac{\langle\bar{B}_r\rangle}{1.8\times 10^{15}~{\rm G}}\right)^2  
\nonumber\\
&\times 
\left(\frac{\hat{r}_+ \left( \hat{r}_+ + 2\right)}{6.42}\right)
\left(\frac{M_\mathrm{BH}}{2.57M_\odot}\right)\left(\frac{\chi}{0.69}\right)\left(\frac{1-f}{0.975}\right),
\end{align*}
where $\langle\bar{B}_r\rangle$ is the measured radial magnetic field strength on the horizon, $\hat{r}_+=1+\sqrt{1-\chi^2}$, and $f=\Omega_{\rm F}/\Omega_{\rm H}$ with the magnetic-field line angular velocity $\Omega_{\rm F}$ and the angular velocity of the black-hole horizon $\Omega_{\rm H}=\chi/(2M_{\rm BH}\hat{r}_+)$ (see Supplemental Material for the method to estimate $\langle\bar{B}_r\rangle$ and $f$). 
Actually, the mass accretion onto the black hole and resulting spin-up of the black hole are persistently occurring, so the spin-down rate by the Blandford-Znajek mechanism would be even larger. The change in the dimensionless spin of the black hole due to mass accretion $\Delta m$ is estimated by
\begin{align*}
 \Delta \chi 
 \approx {J_\mathrm{BH}  + \Delta m \ell \over (M_\mathrm{BH} + \Delta m)^2}-{J_\mathrm{BH} \over M_\mathrm{BH}^2} 
 \approx  \chi {\Delta m \over M_\mathrm{BH}}\left({\ell \over M_\mathrm{BH} \chi}-2\right),
\end{align*}
where $J_\mathrm{BH}(=M_\mathrm{BH}^2\chi)$ is the black-hole angular momentum, $\ell$ is the specific angular momentum of the matter that falls into the black hole and we assumed $\Delta m \ll M_\mathrm{BH}$. If we assume that $\ell$ is determined by the specific angular momentum of a particle orbiting the black hole at the innermost stable circular orbit, it is $\approx 2.6M_\mathrm{BH}$ for $\chi=0.69$, and hence, $\Delta \chi \approx 1.2 \Delta m/M_\mathrm{BH}$. We find $\Delta m \approx 8 \times 10^{-4}M_\odot$ for $100~{\rm ms} \lesssim t-t_{\rm mereger} \lesssim 200~{\rm ms}$, so $\Delta \chi \approx 4 \times 10^{-4}$,
i.e., the spin-up rate $\approx +4\times 10^{-3}~{\rm s^{-1}}$. We also confirm that the accretion spins up the black hole by analyzing the angular momentum flux in the radial direction $\oint_{\cal H}\sqrt{-g}({{T^r}_\varphi})^{(\rm HD)}d\theta d\varphi$ integrated on the apparent horizon, which is ingoing throughout the simulation, where $({T^r}_\varphi)^{\rm(HD)}=\rho h u^r u_\varphi$ is a hydrodynamic part of the stress-energy tensor for the magnetohydrodynamic fluid (see the Supplemental Material). 
Thus, if we take into account the accretion spin-up effect, the net spin-down rate by the Blandford-Znajek effect would be $\approx -5\times 10^{-3}~{\rm s}^{-1}$. The red line in the right panel of Fig.~\ref{fig:spin_down} presents this analytic estimation.

Given that several idealized assumptions, e.g., a simplified magnetic-field line geometry, are employed in the analytical estimate, the agreement between the measured spin-down rate and the analytical estimate, within a factor of $\sim4$, is notable. 

The measured black-hole rotational energy decrease during $100~{\rm ms} \lesssim t-t_{\rm merger}\lesssim 200~{\rm ms}$  is~\cite{Christodoulou:1970wf}:
\begin{align*}
\Delta E_{\rm rot} &= E_{\rm rot}(2.5720M_\odot,0.692) - E_{\rm rot}(2.5728M_\odot,0.690) \nonumber\\
&\approx 2.4 \times 10^{51}~{\rm erg}.
\end{align*}

First, we should note that, contrary to the Blandford-Znajek mechanism prediction, the black-hole mass {\it increases} during the spin-down phase. Our interpretation is that mass accretion from the massive torus, which is not accounted for in the analytical work on the Blandford-Znajek mechanism, could overcome the black-hole mass decrease due to the mechanism. Indeed, the analytical estimation of the black-hole mass decrease during the spin-down phase gives $\approx 10^{-5}M_\odot$ on the one hand. As mentioned above, the accreted baryonic mass during the same epoch is $\approx 8 \times 10^{-4} M_\odot$; the black hole mass decrease due to the Blandford-Znajek mechanism is masked by the mass accretion. The accretion spin-up is non-negligible at the early spin-down phase $100~{\rm ms} \lesssim t-t_{\rm merger} \lesssim 120~{\rm ms}$, but becomes less significant after that (see the Supplemental Material).

Second, the released black-hole rotational energy is mostly consumed by black-hole entropy production, i.e., the increase of the irreducible mass, and not mainly by energy extraction via the Blandford-Znajek mechanism~\cite{Lee:1999se}. This explains a gap between a naive estimation $L_{\rm rot}\sim \Delta E_{\rm rot}/0.1~{\rm s}\sim 10^{52}~{\rm erg/s}$ and the time-averaged outgoing Poynting flux luminosity $\langle L_\mathrm{Poy} \rangle\approx 8.6 \times 10^{50}~{\rm erg/s}$ measured on the apparent horizon. We should note that this luminosity is consistent with the analytical estimate of the Blandford-Znajek mechanism~\cite{Blandford:1977,Shibata:2023tho,Membrane}:
\begin{align*}
L_{\rm BZ} &= 2.1\times 10^{50}~{\rm erg/s} \left(\frac{\langle \bar{B}^r\rangle}{1.8\times 10^{15}~{\rm G}}\right)^2
\nonumber\\&\times 
\left(\frac{\hat{r}_++2}{3.72}\right)
\left(\frac{M_{\rm BH}}{2.57M_\odot}\right)^2 
\left(\frac{\chi}{0.69}\right)^2 \left(\frac{f(1-f)}{0.024}\right).
\end{align*}

We also measure the time-averaged outgoing angular momentum flux luminosity for the electromagnetic field on the apparent horizon as ${\langle \mathcal L}_{EM} \rangle\approx 1.2 \times 10^{48}~{\rm erg\cdot s/s}$, which is consistent with the analytical estimation~\cite{Blandford:1977,Shibata:2023tho,Membrane}:
\begin{align*}
\mathcal{L}_{\rm BZ} &= 5.3 \times 10^{47}~{\rm erg\cdot s/s} \left(\frac{\langle\bar{B}^r\rangle}{1.8\times10^{15}~{\rm G}}\right)^2 
\nonumber\\&\times 
\left(\frac{\hat{r}_+(\hat{r}_++2)}{6.42}\right)
\left(\frac{M_{\rm BH}}{2.57M_\odot}\right)^3\left(\frac{\chi}{0.69}\right)\left(\frac{1-f}{0.975}\right).
\end{align*}

Lastly, the time-averaged net outgoing angular momentum flux measured on the apparent horizon $\langle \mathcal{L}_{EM}+\mathcal{L}_{HD} \rangle \approx 7.3 \times 10^{47}~{\rm erg\cdot s/s}>0$ indicates the spin-down of the black hole (see the Supplemental Material). 

With these observables, we conclude that the measured black hole spin-down in the simulation is interpreted as being due to the Blandford-Znajek mechanism~\cite{Blandford:1977}.

In the literature~\cite{Fernandez:2018kax,Christie:2019lim,Gottlieb:2023est,Gottlieb:2023sja,Gottlieb:2024mwu}, the Poynting flux luminosity launched via the Blandford-Znajek mechanism from the compact binary merger remnants stays constant before the system enters the magnetically arrested disk (MAD) state. 
The MAD is defined by $\phi_B = \phi_{\rm MAD}$ where $\phi_B=\Phi_B/\sqrt{M_{\rm BH}^2\dot{M}_{\rm acc}}$ denotes the MADness parameter, with the magnetic flux on the horizon $\Phi_B$ and the baryonic mass accretion rate on the black hole horizon $\dot{M}_{\rm acc}$. 
$\phi_{\rm MAD}$ is the critical MADness parameter, and it is proposed to be $50$~\cite{Tchekhovskoy:2011zx}. 
After the system enters the MAD state, $\phi_B$ stays at $\phi_{\rm MAD}$ and the Poynting flux luminosity decreases as $\propto \dot{M}_{\rm acc} \propto t^{-\alpha}$ with $1.5\lesssim \alpha \lesssim 2$ (see for example Ref.~\cite{Gottlieb:2024mwu}).

\begin{figure*}[t]
 	 \includegraphics[width=0.45\linewidth]{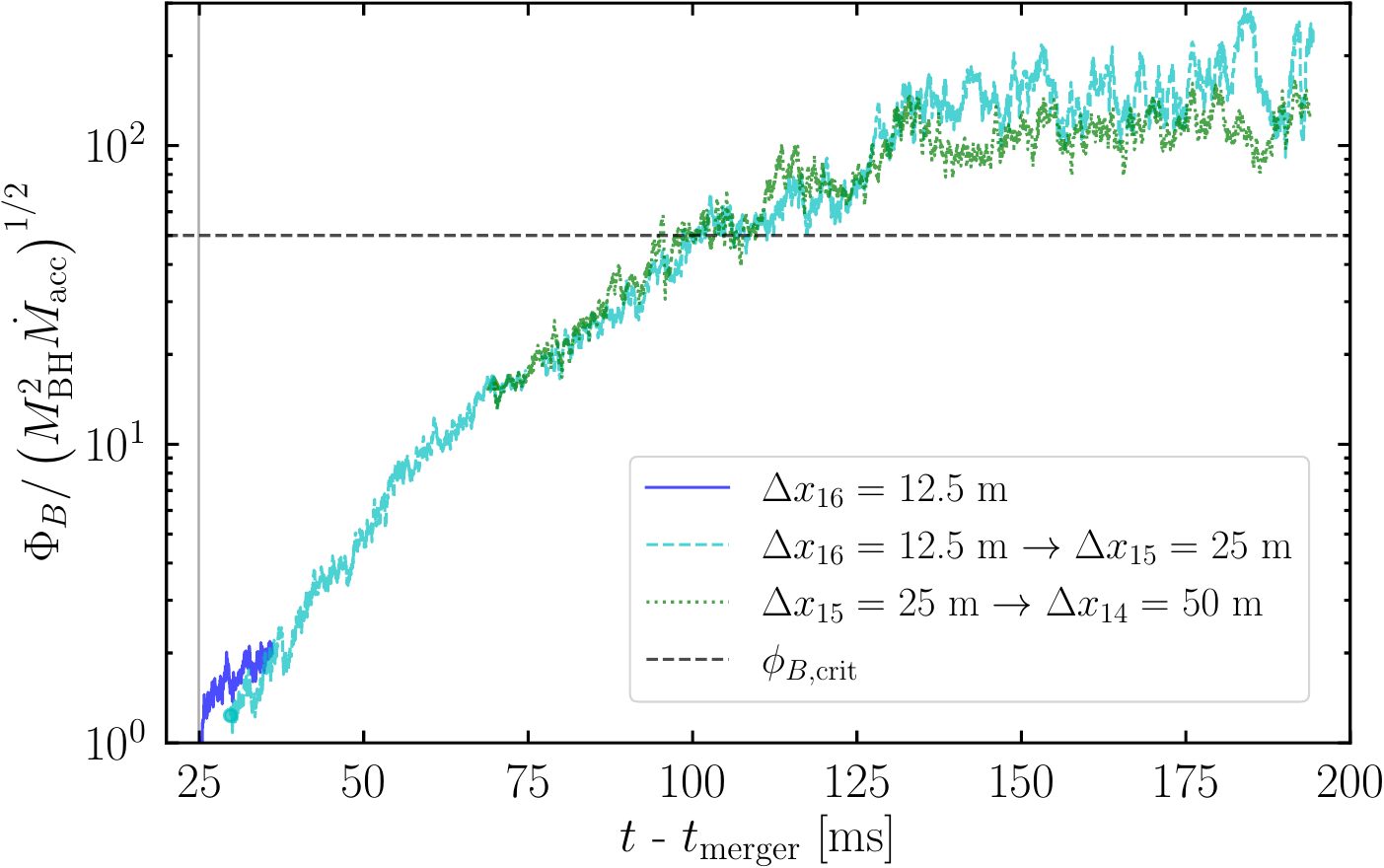}
      \includegraphics[width=0.45\linewidth]{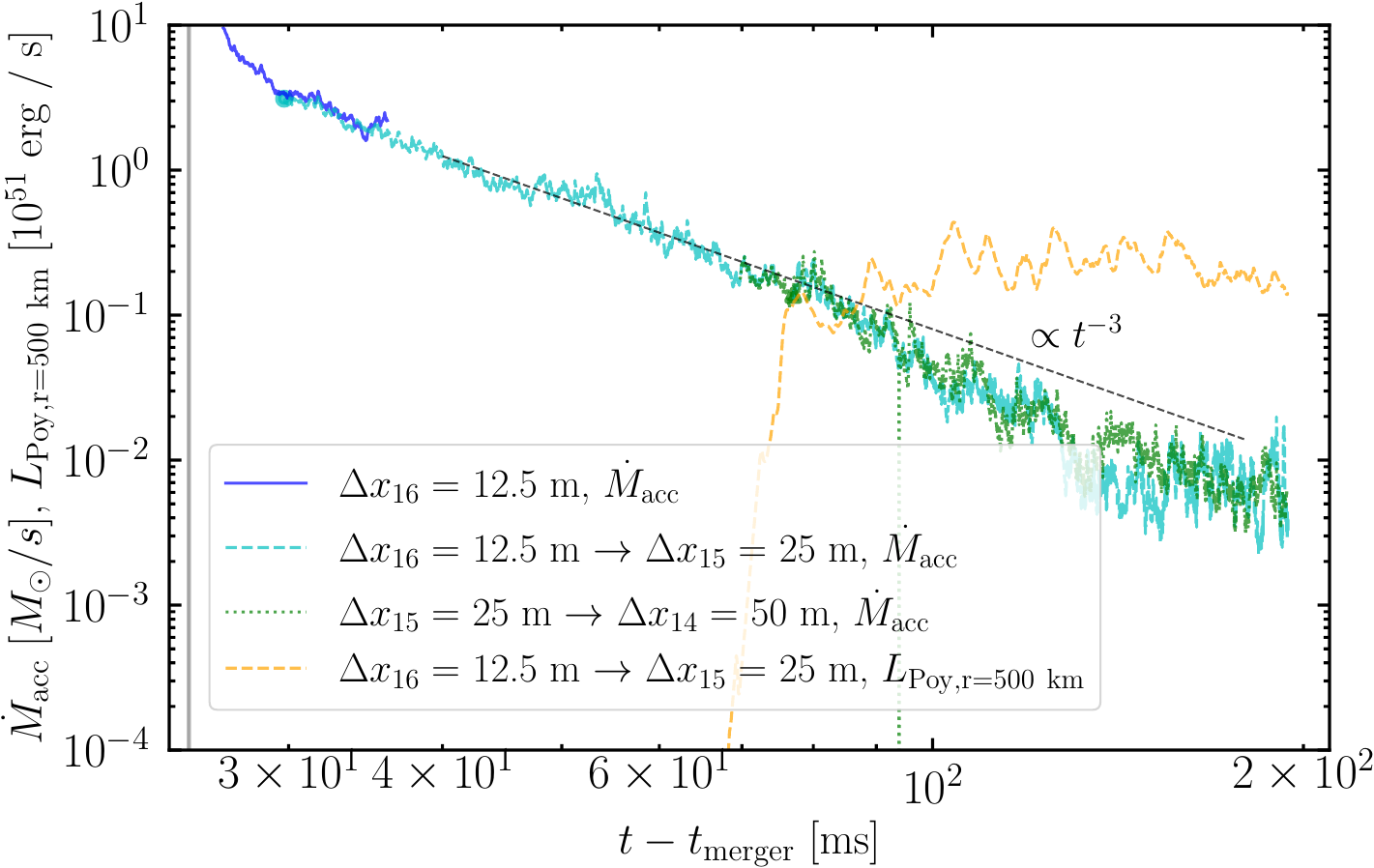}
      \caption{(Left) MADness parameter as a function of the post-merger time. The horizontal dashed line denotes the critical MADness parameter $\phi_{\rm MAD}$. 
     (Right) The baryonic mass accretion rate onto the black hole and the raw Poynting-flux luminosity as a function of the post-merger time.
     In both panels, the line style, legend, and symbols are the same as in Fig.~\ref{fig:Poynting}, except for the orange curve in the right panel. The vertical gray line denotes the timing of the black hole formation. 
      }\label{fig:MAD}
\end{figure*}

The left panel of Fig.~\ref{fig:MAD} shows that the remnant black hole surrounded by the massive accretion torus enters the MAD state at $t-t_{\rm merger}\approx 100~{\rm ms}$. However, the MADness parameter does not saturate at $\phi_{\rm MAD}$. It increases up to $\approx 150$--$200$ and stays approximately constant for $t-t_{\rm merger}\gtrsim 125~{\rm ms}$. The Poynting flux does not seem to follow the baryonic mass accretion rate after $t-t_{\rm merger} \sim 100~{\rm ms}$ (see the right panel in Fig.~\ref{fig:MAD}). 
Hence, the system's evolution could be qualitatively and quantitatively different from that in the literature as long as we define the MAD with $\phi_{\rm MAD}=50$. If we define the MAD state with $\eta\equiv L_{\rm Poy}/(\dot{M}c^2) \ge 1$, the remnant in this Letter does not enter the MAD since $\eta\approx 10^{-2}$ at the final moment of the simulation. 

{\it Discussion}--
The accretion timescale is estimated by $t_{\rm acc}\sim M_{\rm torus}/\dot{M}_{\rm acc}\approx 0.5~{\rm s}$ at the end of the simulation. The spin-down timescale is estimated by $t_{\rm sd}\sim \chi/\dot{\chi}\approx 35~{\rm s}$. This naive estimation indicates that the accretion would complete before all the black-hole rotational energy of $\approx 3 \times 10^{53}~{\rm erg}$ is consumed via the Blandford-Znajek mechanism. After the gas pressure of the torus becomes weaker than the magnetic pressure at the funnel region, the opening angle of the magnetosphere increases, eventually leading to reconnection around the equatorial plane~\cite{Lyutikov:2011tk} and halting the spin-down by the Blandford-Znajek mechanism. This mechanism would prevent the overproduction of the jet energy with $\ll E_\mathrm{rot} \sim 3 \times 10^{53}$\,erg and can explain why the typical energy of short gamma-ray bursts is not $O(10^{52\text{--}53})$\,erg but $O(10^{50})$\,erg~\cite{Nakar:2007yr}. The accertion time scale of $\sim 0.5~{\rm s}$ is overall consistent with the short gamma-ray burst~\cite{Nakar:2007yr,Berger:2013jza}.
It is interesting to explore the system's final fate by conducting a resistive magnetohydrodynamics simulation in the future~\cite{Beaudoin:2026kka}. 

Binary neutron star mergers with a short-lived remnant could be detected as a short gamma-ray burst with $L_{\rm iso}\sim 10^{50}~{\rm erg/s}$ associated with a dim kilonova with $M_{\rm eje}\sim 0.01-0.02M_\odot$ in the future (see the Supplemental Material for the ejecta). The electromagnetic emission from this type of binary neutron star mergers could be quantitatively different from those producing a long-lived remnant $t_{\rm life}\gtrsim 10~{\rm s}$ with $L_{\rm iso}\sim 10^{52}~{\rm erg/s}$ and $M_{\rm eje}\gtrsim 0.1M_\odot$~\cite{Kiuchi:2023obe}, producing an intermediate-lived remnant $t_{\rm life}\sim 0.1~{\rm s}$ with $L_{\rm iso}\sim 10^{51}~{\rm erg/s}$ and $M_{\rm eje}\approx 0.08 M_\odot$~\cite{Kiuchi:2026thl}, or producing the black hole promptly $t_{\rm life}\approx 0~{\rm s}$ with $L_{\rm iso}\sim 10^{49}~{\rm erg/s}$ and $M_{\rm eje}\approx 6\times 10^{-3}M_\odot$~\cite{Hayashi:2024jwt}. We should conduct further parameter exploration in binary neutron star mergers.

We employed Fourier analysis on the $k_x$--$k_y$ plane of the transfer function for the transverse cascade of the magnetorotational instability~\cite{Held:2022gds}. However, there is large-scale vertical motion due to the magnetic buoyancy force or the large-scale motion due to the spiral arm. To firmly pin down these effects, we plan to conduct a more detailed Fourier analysis that accounts for the density stratification of the disk for the transverse cascade of the magnetorotational instability~\cite{Held:2023yre}. 

The condition for the emergence of the $\alpha\Omega$ dynamo in the accretion torus phase should be pursued further because the accretion torus formed in Ref.~\cite{Kiuchi:2022nin} shows the sign flip in the butterfly diagram, and the torus in this Letter does not. A potential key difference between them is that the MRI already saturates in the latter, but not in the former, at the formation of the accretion torus. 
We plan to conduct a more in-depth analysis of this point. 

{\it Summary}.--
For the first time, we coherently simulate large-scale magnetic field generation via the Kelvin-Helmholtz instability-driven kinematic dynamo during the hypermassive neutron star phase and the magnetorotational instability inside the accretion torus surrounding the black hole, launching the Poynting flux, and the black-hole spin-down via the Blandford-Znajek mechanism in a short-lived binary neutron star merger. 

Our series of works suggests that large-scale magnetic field generation via the magnetorotational instability and the resultant jet launch via the Blandford-Znajek mechanism in binary neutron star mergers could be viable, provided a black hole surrounded by a massive torus forms~\cite {Hayashi:2024jwt,Kiuchi:2026thl}. The long-lived remnant massive neutron star also could drive the jet~\cite{Kiuchi:2023obe}. 
This indicates that a short gamma-ray burst could be a promising electromagnetic counterpart, irrespective of the fate of binary neutron star mergers in the current and next-generation gravitational wave detectors. 

{\it Acknowledgments}.--This work used computational resources of the supercomputer FUGAKU provided by RIKEN through the HPCI System Research Project (Project ID: hp240532, hp250570, hp250066, hp260063). The simulation was also performed on Sakura, Momiji, Raven, and Viper clusters at the Max Planck Computing and Data Facility. This work was in part supported by the Grant-in-Aid for Scientific Research (grant Nos. 23K25869 and 23H04900) of Japan MEXT/JSPS. KK thanks the Computational Relativistic Astrophysics members at AEI, especially Kota Hayashi, for the visualization. KK also thanks Ore Gottlieb for a fruitful discussion at the KITP Santa Barbara. 

{\it Data availability} 
The data supporting the findings of this article are available upon request. The prerequisite is to prepare storage of 100 TB for the data transfer. 

{\it Code availability} 
The numerical relativity code {\tt NANASI} and data analysis tool are available from the corresponding author upon reasonable request. 


\appendix
\section*{Supplemental Material}
\section{Evolution of the system}
\begin{figure*}[t]
  	 \includegraphics[width=0.95\linewidth]{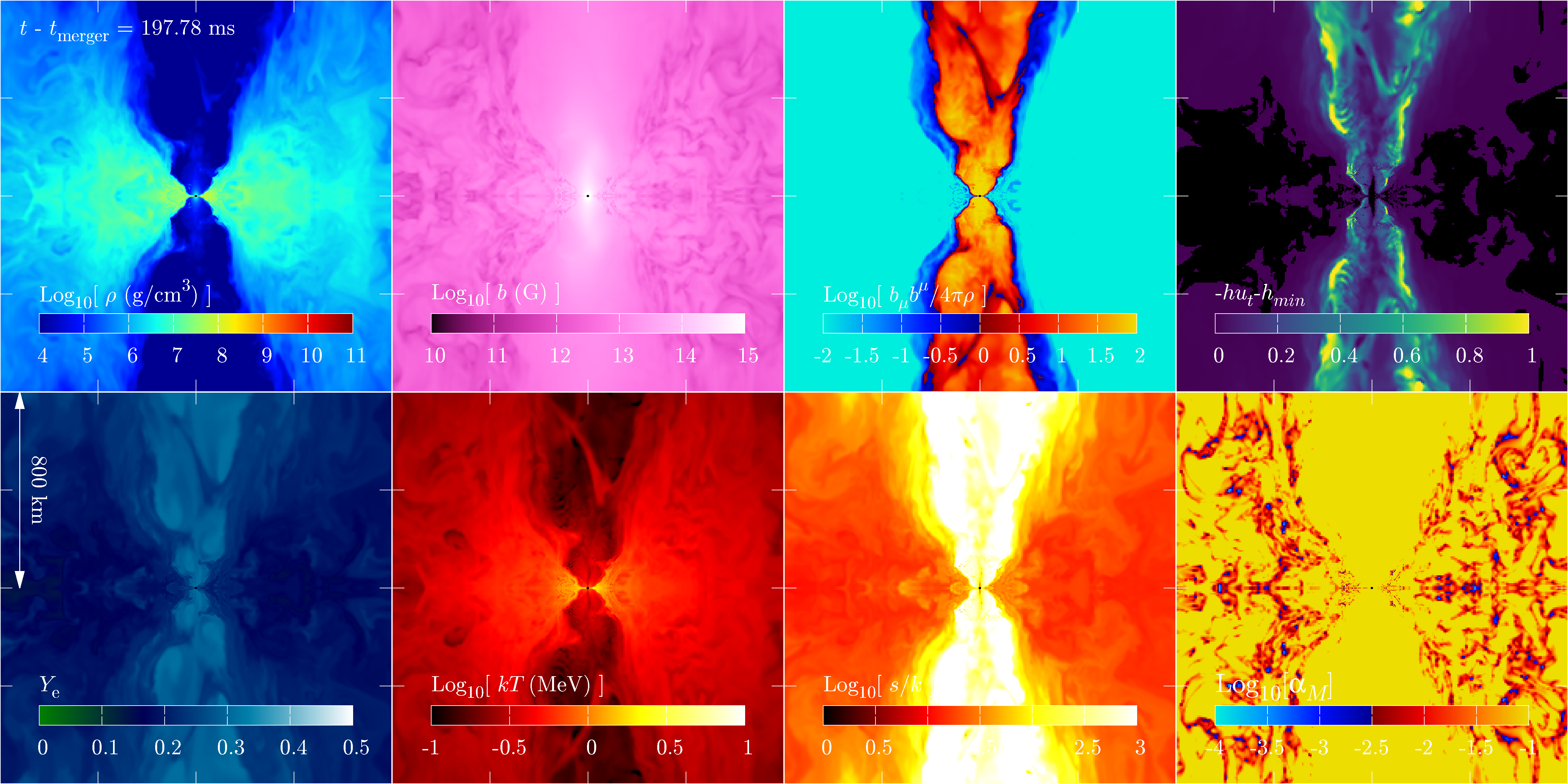}
 	 \caption{Snapshot of a meridional plane at $t-t_{\rm merger}\approx 200~{\rm ms}$ in the $\Delta x_{15}=25~{\rm m}$ simulation. From the top-left to the bottom-right panel, the panels show the rest-mass density, the magnetic-field strength, the magnetization parameter, the unboundness with the Bernoulli criterion, the electron fraction, the temperature, the specific entropy, and the Shakura-Sunyaev parameter, respectively (see also \url{https://www2.yukawa.kyoto-u.ac.jp/~kenta.kiuchi/anime/FUGAKU2026D/out_yuv420p_xz.mp4} for the visualization). 
      }\label{fig:2D}
\end{figure*}

Figure~\ref{fig:2D} plots the profiles of several physical quantities on a meridional plane at $t-t_{\rm merger}\approx 200~{\rm ms}$. From the top-left to the bottom-right panel, the panels plot the rest-mass density, the magnetic-field strength, the magnetization parameter $\sigma_B \equiv b^2/(4\pi \rho)$, the unboundness with the Bernoulli criterion, the electron fraction, the temperature, the specific entropy, and the Shakura-Sunyaev parameter, respectively. 

\section{Energy and angular momentum conservation}
We monitor the conservation of energy and angular momentum. Strictly speaking, the angular momentum may not be defined in a gauge-invariant way in general relativity in the absence of the rotational Killing vector~\cite{Gourgoulhon:2007ue,Shibata-textbook}. However, the ADM-like angular momentum~\cite {Gourgoulhon:2007ue,Shibata-textbook} could give a sense of how the angular momentum is well conserved. 

Energy conservation means
\begin{align}
M_{\rm ADM,0} = M_{\rm ADM}^{(\rm MHD)}(t) + E_{\rm GW}(t) + E_{\rm \nu}(t) + M_{\rm BH}(t),
\end{align}
where $M_{\rm ADM,0}$ denotes the ADM mass given by the initial data. We evaluate the ADM mass during the evolution by the volume integral~\footnote{We factor out the contributions from the gravitational waves, the neutrino, and the black hole by limiting the integration volume/only taking into account the stress-energy tensor for the magnetohydrodynamics fluid.}:
\begin{widetext}
\begin{align}
M_{\rm ADM}^{(\rm MHD)}(t) 
= \int_{\Sigma_t'} \left[-\frac{\psi}{16\pi}\tilde{R} + \rho_H^{(\rm MHD)} \psi^5 + \frac{1}{16\pi}\psi^{5}\tilde{A}_{ij} \tilde{A}^{ij}-\frac{1}{24\pi}\psi^5 K^2\right] d^3x,
\end{align}
\end{widetext}
where $\Sigma_t'$ denotes a portion of the hypersurface $\Sigma_t$ except for the black hole interior and $\rho_H^{(\rm MHD)}=n^\mu n^\nu T^{(\rm MHD)}_{\mu\nu}$. $n^\mu$ is a unit normal vector to the hypersurface and $T_{\mu\nu}^{(\rm MHD)}$ denotes the stress-energy tensor for the ideal magnetohydrodynamics fluid. $E_{\rm GW}$ is the energy carried by the gravitational waves with $l=|m|=2$ mode. $E_\nu$ is the energy carried by the neutrino:
\begin{align}
E_\nu = \int_{\Sigma_t'} \rho_H^{(\rm Rad)} \psi^5 d^3x, 
\end{align}
where $\rho_H^{(\rm Rad)}=n^\mu n^\nu T^{(\rm Rad)}_{\mu\nu}$.  $T_{\mu\nu}^{(\rm Rad)}$ denotes the stress-energy tensor for the neutrino $\nu_e,\bar{\nu}_e,\nu_x$. $M_{\rm BH}$ is the mass of the black hole estimated by
\begin{align}
M_{\rm BH} = \frac{C_e}{4\pi}, \label{eq:MBH}
\end{align}
where $C_e$ denotes the circumferential equatorial radius of the apparent horizon. Given the extraction radius of the gravitational waves, typically, $r_{\rm ext}\approx 600M_{\rm ADM,0}$, the volume integration on $\Sigma'_t$ is performed inside the sphere with $r \le r_{\rm ext}$. 

The angular momentum conservation means
\begin{align}
J_z^{\rm ADM-like,0} = J_{\rm ADM-like}^{(\rm MHD)}(t) + J_{\rm GW}(t) + J_{\rm \nu}(t) + J_{\rm BH}(t),
\end{align}
where $J_z^{\rm ADM-like,0}$ denotes the ADM-like angular momentum given by the initial data. We evaluate the ADM-like angular momentum during the evolution by the volume integral: 
\begin{widetext}
\begin{align*}
J_{\rm ADM-like}^{(\rm MHD)}
&=
\int_{\Sigma_t'} ( -y S_x^{(\rm MHD)} + x S_y^{(\rm MHD)} ) d^3x \nonumber\\
&+\frac{1}{8\pi} \int_{\Sigma_t'}\psi^6 \left[-{\tilde{A}_x}^y +{\tilde{A}_y}^x +\frac{1}{2}\tilde{A}_{ij}\left(y {\tilde{\gamma}^{ij}}_{,x}-x {\tilde{\gamma}^{ij}}_{,y}\right)
+4 K \left(y \partial_x \ln \psi - x \partial_y \ln \psi \right) 
\right]d^3x,
\end{align*}
\end{widetext}
where $S^{\rm (MHD)}_i=-\sqrt{\gamma}{\gamma^\mu}_i n^\nu T^{\rm (MHD)}_{\mu\nu}$. $J_{\rm GW}$ is the angular momentum carried by the gravitational waves with $l=|m|=2$ mode. $J_\nu$ is the angular momentum carried by the neutrino:
\begin{align}
J_\nu = \int_{\Sigma_t'} ( -y S_x^{(\rm Rad)} + x S_y^{(\rm Rad)} ) d^3x,
\end{align}
where $S^{\rm (Rad)}_i=-\sqrt{\gamma}{\gamma^\mu}_i n^\nu T^{\rm (Rad)}_{\mu\nu}$. $J_{\rm BH}$ is the black hole angular momentum:
\begin{align}
J_{\rm BH} = M_{\rm BH}^2 \chi,
\end{align}
where $\chi$ is the non-dimensional spin of the black hole. 
We evaluate $\chi$ in two ways~\cite{Kiuchi:2009jt}. The first method is 
\begin{align}
\hat{A}_{\rm AH}=\frac{A_{\rm AH}}{16\pi M_{\rm BH}^2}=\frac{1+\sqrt{1-\chi^2}}{2}, \label{eq:chi1}
\end{align}
where $A_{\rm AH}$ denotes the apparent horizon area. The second method is
\begin{align}
\frac{C_p}{C_e} = \frac{\sqrt{2\hat{r}_+}}{\pi}\int^{\pi/2}_0 \sqrt{1-\frac{\chi^2}{2\hat{r}_+}\sin^2\theta}d\theta,  \label{eq:chi2}
\end{align}
where $\hat{r}_+=1+\sqrt{1-\chi^2}$ and $C_p$ denotes the polar circumferential radius of the apparent horizon. We should note that $C_e$, $C_p$, and $A_{\rm AH}$ are calculated in our apparent horizon finder. Also, Eqs.~(\ref{eq:MBH}), (\ref{eq:chi1}), and (\ref{eq:chi2}) hold in the Kerr black hole spacetime. Since our system contains a massive torus, we should keep in mind that these estimations give an approximate value of the black-hole spin. In the following, we call the non-dimensional black-hole spin $\chi_1(\chi_2)$ estimated by the first (second) method. 

\begin{figure*}[t]
 	 \includegraphics[width=0.45\linewidth]{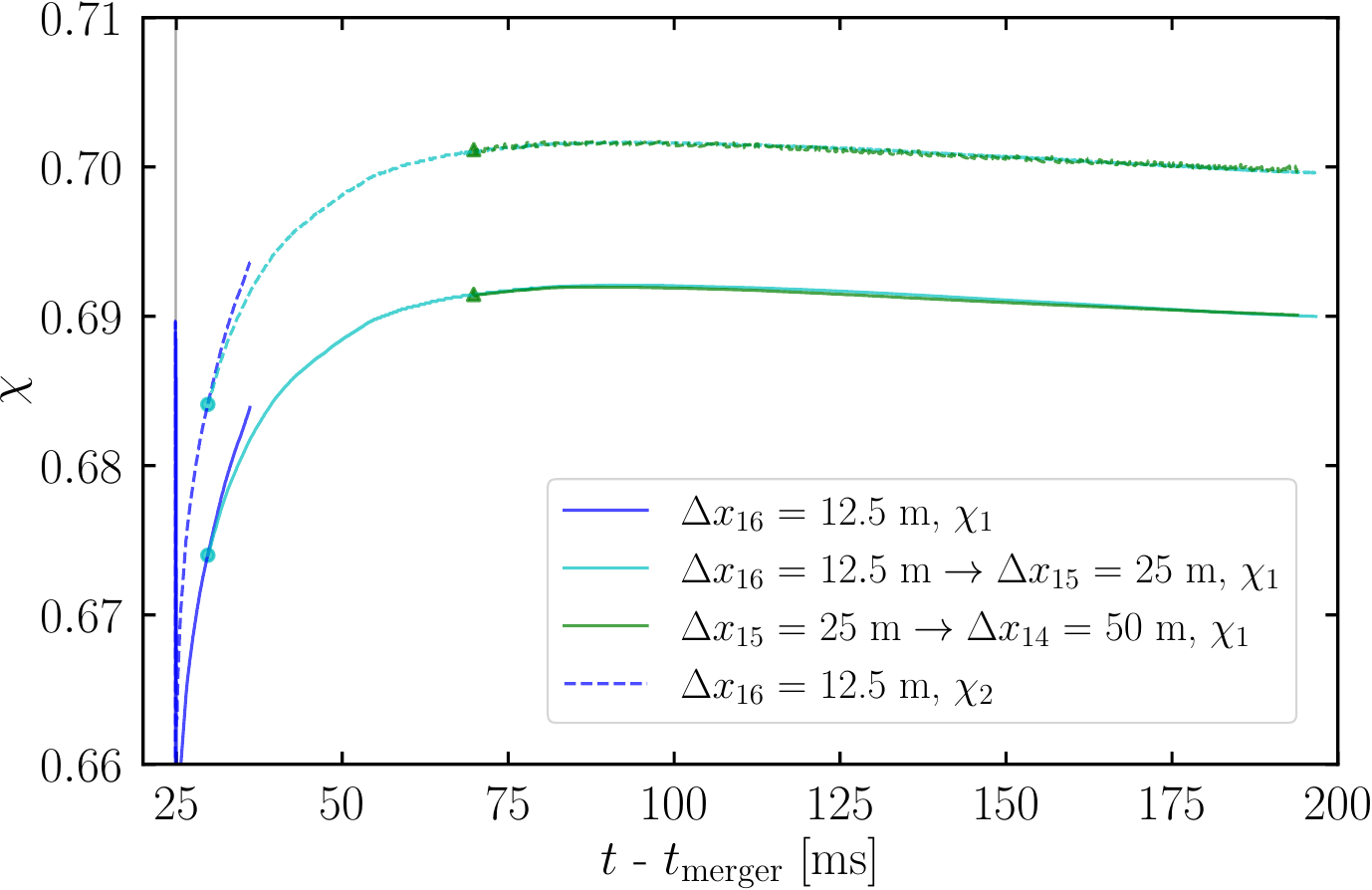}
     \includegraphics[width=0.45\linewidth]{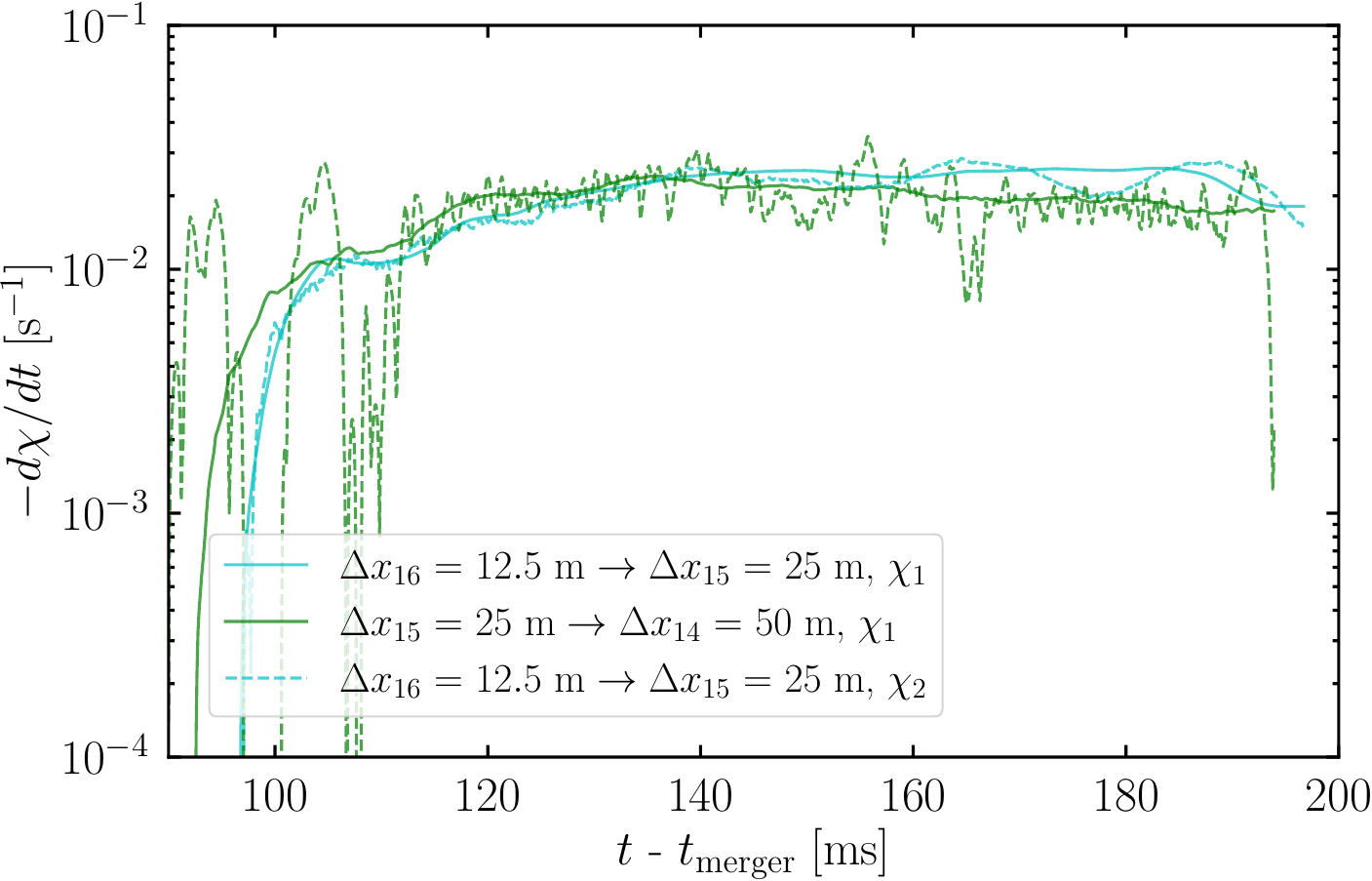}\\
     \includegraphics[width=0.45\linewidth]{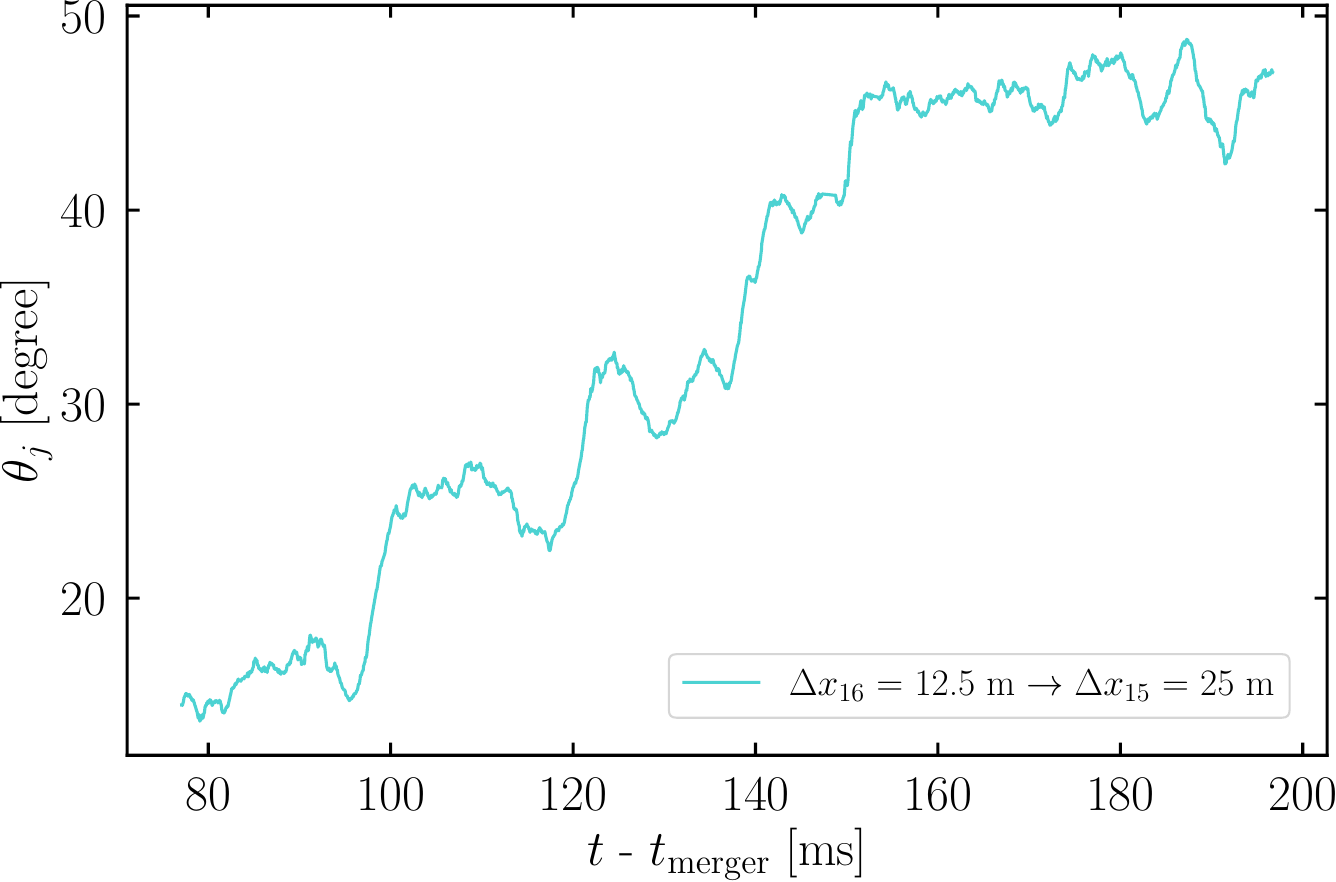}
 	 \caption{(Top-left) Non-dimensional black-hole spin as a function of the post-merger time. (Top-right) Spin-down rate as a function of the post-merger time. 
     (Bottom) The opening angle of the jet as a function of the post-merger time. 
     The line color and legend are the same as in Fig.~1 in the main text. 
     The solid and dashed curves in the top panels denote the spin estimated by the first and second methods, respectively (see the text). 
      }\label{fig:spin}
\end{figure*}

Figure~\ref{fig:spin} plots the non-dimensional black-hole spin and the spin-down rate estimated by the two independent methods as a function of the post-merger time. The spin value itself differs by $\approx 1.5\%$, and the spin-down rate differs by $\sim 25\%$ in the $\Delta x_{15}=25~{\rm m}$ simulation. In the following and in the main text, we use $\chi_1$ unless otherwise stated. The bottom panel of the figure shows the jet opening angle defined by~\cite{Hayashi:2024jwt}
\begin{align*}
&\theta_j \equiv \cos^{-1}\left(1-\frac{A_{\rm mag}}{2\pi}\right)\frac{180^\circ}{\pi},\\
&A_{\rm mag} = \oint_{\sigma_B\ge 1} \sin \theta d\theta d\phi,
\end{align*}
where we set the radius of the sphere as $100~{\rm km}$. It shows the jet opening angle starts to increase at $t-t_{\rm merger} \approx 100~{\rm ms}$.

\begin{figure*}[t]
 	 \includegraphics[width=0.45\linewidth]{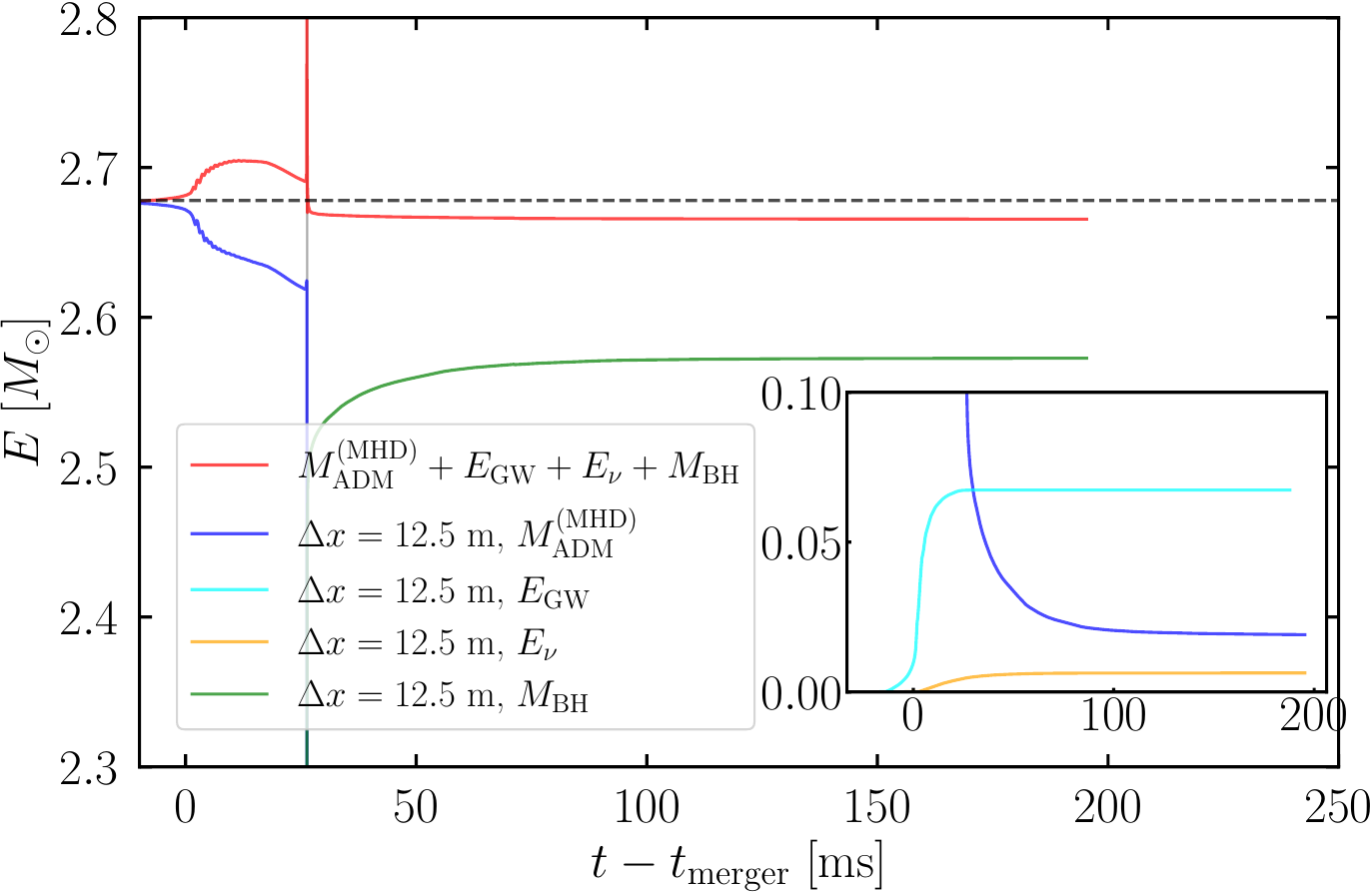}
     \includegraphics[width=0.45\linewidth]{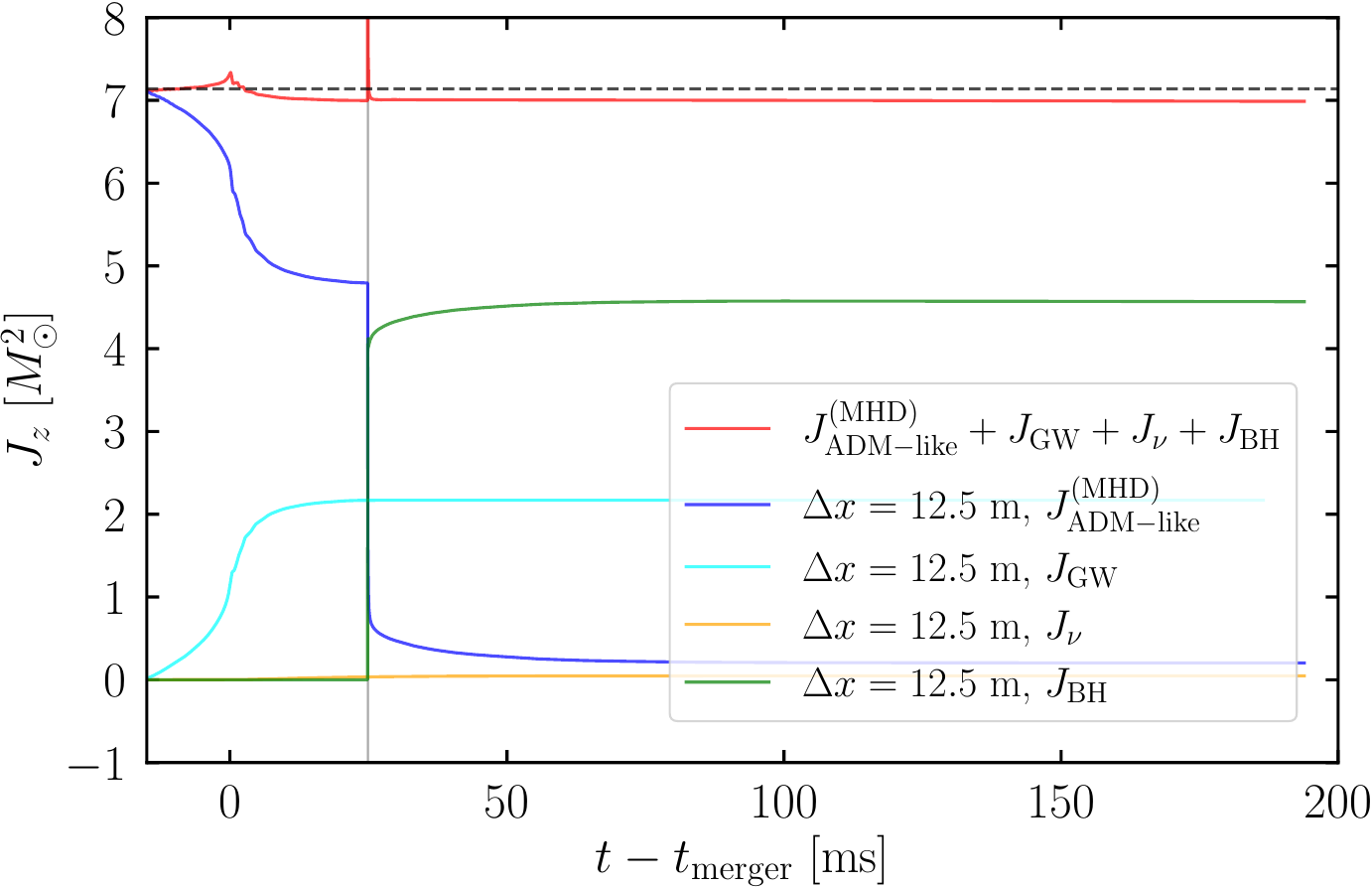}\\
      \includegraphics[width=0.4\linewidth]{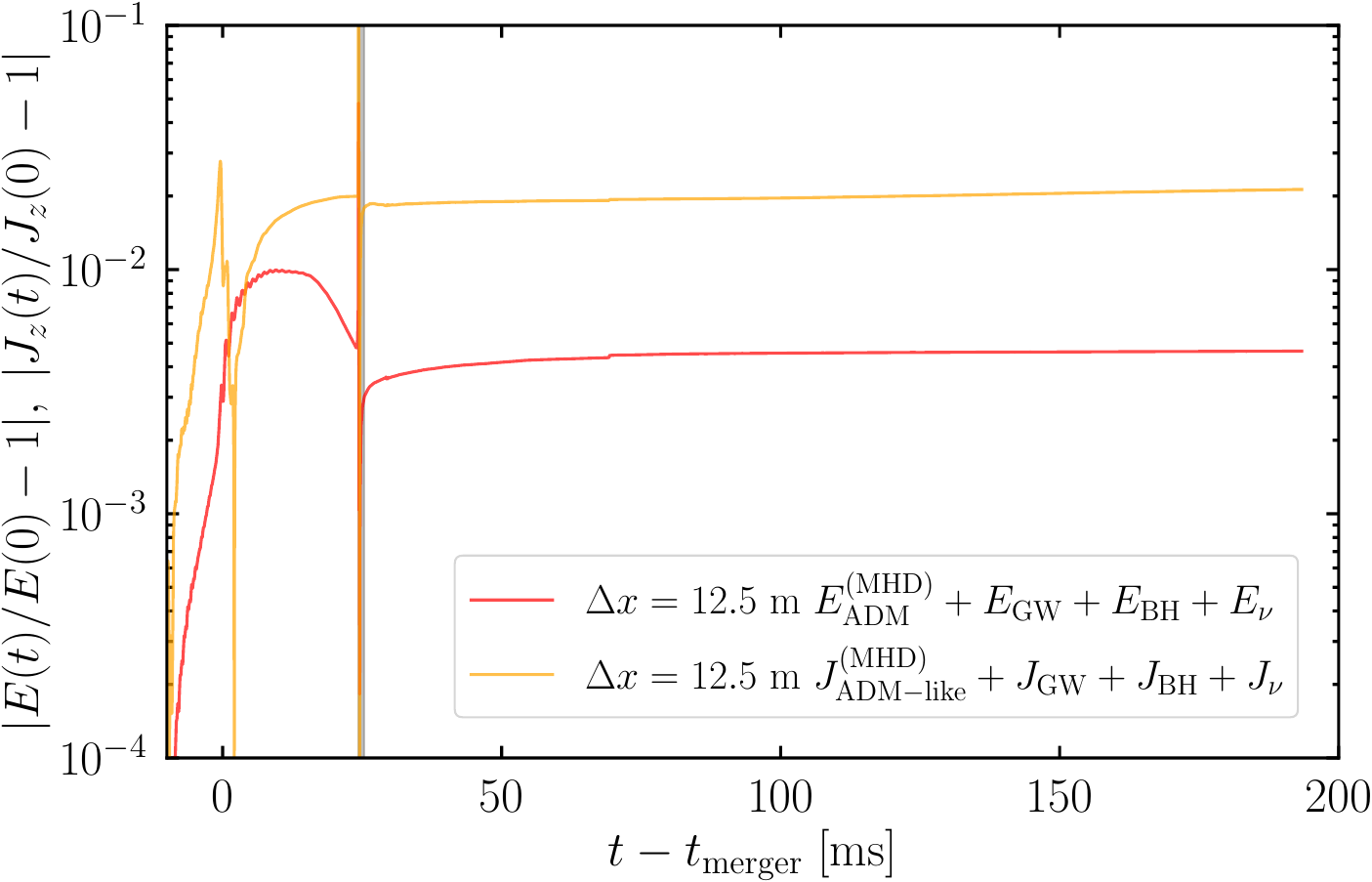}
 	 \caption{(Top-left) Energy conservation as a function of the post-merger time. The blue, cyan, orange, and green curves are the ADM mass, the energy carried by the $l=|m|=2$ mode gravitational waves, the energy carried by the neutrino, and the black hole mass, respectively. The red curve is the sum of each component. 
     (Top-right) Angular momentum conservation as a function of the post-merger time. The line colors correspond to those in the top-left panel. 
     (Bottom) Relative error for the energy and angular momentum. The red (orange) curve is for the energy (angular momentum). 
     The horizontal dashed lines in the top panels denote the initial value of the ADM mass and ADM-like angular momentum. The vertical gray line denotes the timing of the black hole formation. 
      }\label{fig:conservation}
\end{figure*}

Figure~\ref{fig:conservation} plots the energy conservation (top-left panel), the angular momentum conservation (top-right panel), and the relative error (bottom panel) as a function of the post-merger time. It shows that the energy and angular momentum are conserved within $1\%$ and $2\%$ throughout the simulation. 
 
\section{Large-scale magnetic field generation}
For the analysis in this section, we calculate the kinetic and the magnetic power spectrum defined by
\begin{align}
&P_K(k)= \frac{1}{2}\int \tilde{(\sqrt{\rho w}v_{(\varphi)})}\tilde{(\sqrt{\rho w}v_{(\varphi)})}^* k^2 d\Omega_k,\\
&P_B(k)= \frac{1}{8\pi}\int \tilde{B}^{i}\tilde{B}^{i*}k^2 d\Omega_k, \label{eq:PSD}
\end{align}
where $\tilde{B}^i$ and $\tilde{B}^{i*}$ denote the Fourier component and its complex conjugate of the magnetic field $B^i$. $d\Omega_k$ is a solid angle in the $k$-space. 
$\rho w$ and $v_{(\varphi)}$ denote the conserved density and the rotational velocity, respectively. We employ the power spectrum density stitching prescription in Ref.~\cite{Kiuchi:2026thl} to calculate the power spectrum density spanning several orders of magnitude in $k$. Specifically, we utilize nested data from the finest domains with ${\rm lv}=16$ to the domain with ${\rm lv}=8$, where the size of the domain is $L_{8}\approx 2163~{\rm km}$. After removing the first finest domain, we employ the second finest domain with ${\rm lv}=15$.  

\subsubsection{Hypermassive neutron star phase}
\begin{figure*}[t]
 	 \includegraphics[width=0.45\linewidth]{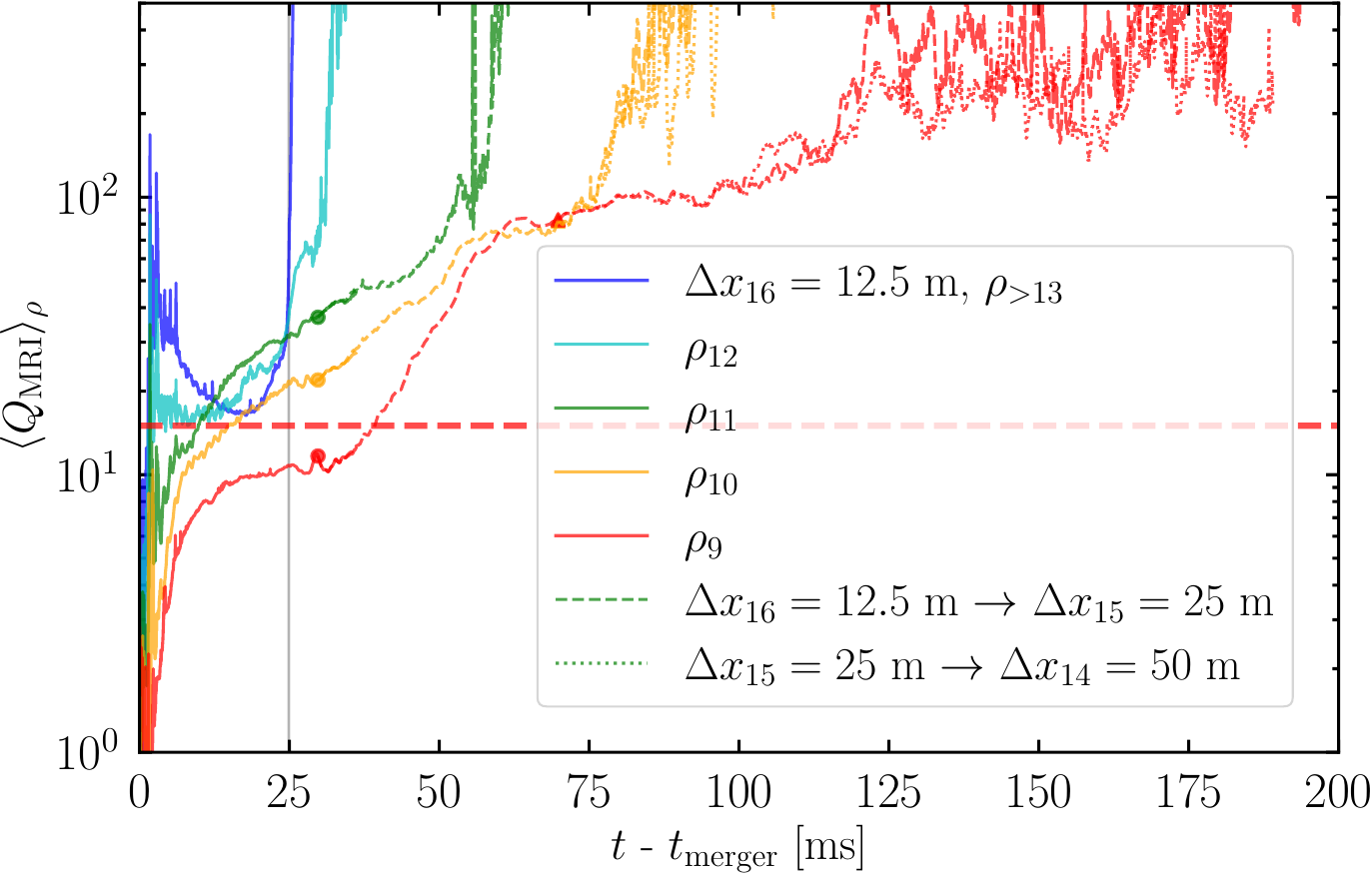}
    \includegraphics[width=0.45\linewidth]{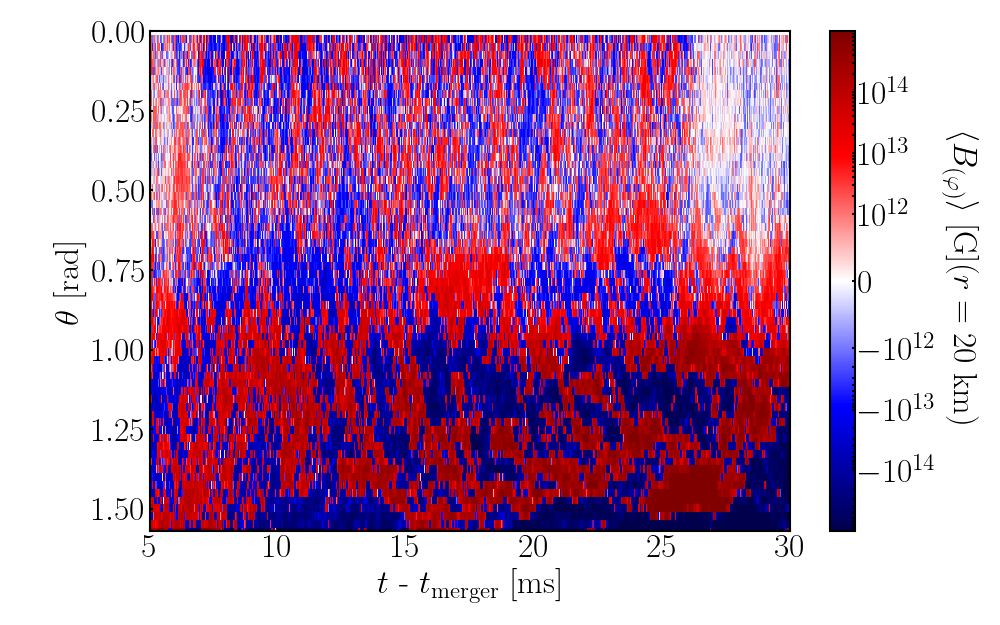}\\
     \includegraphics[width=0.45\linewidth]{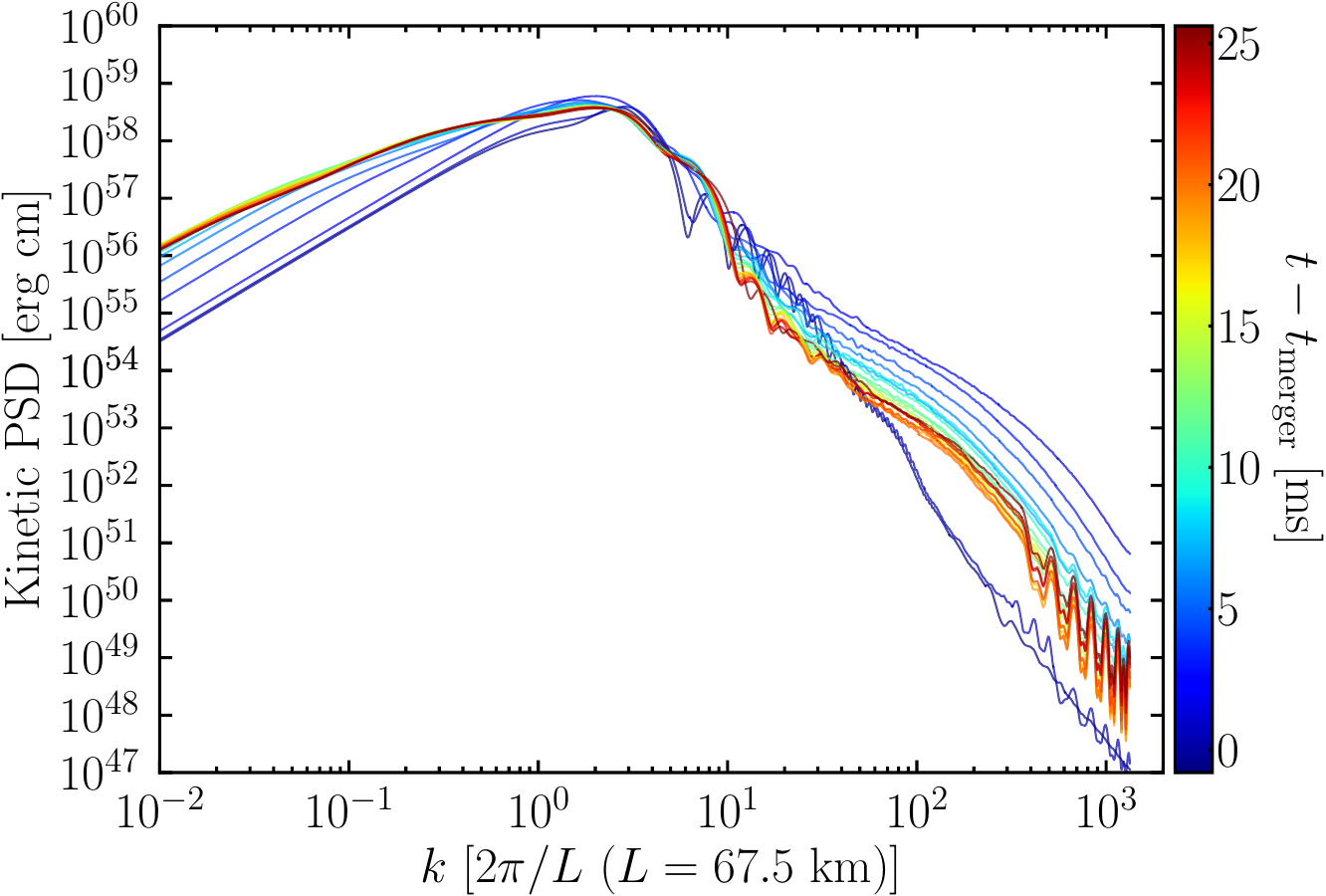}
        \includegraphics[width=0.45\linewidth]{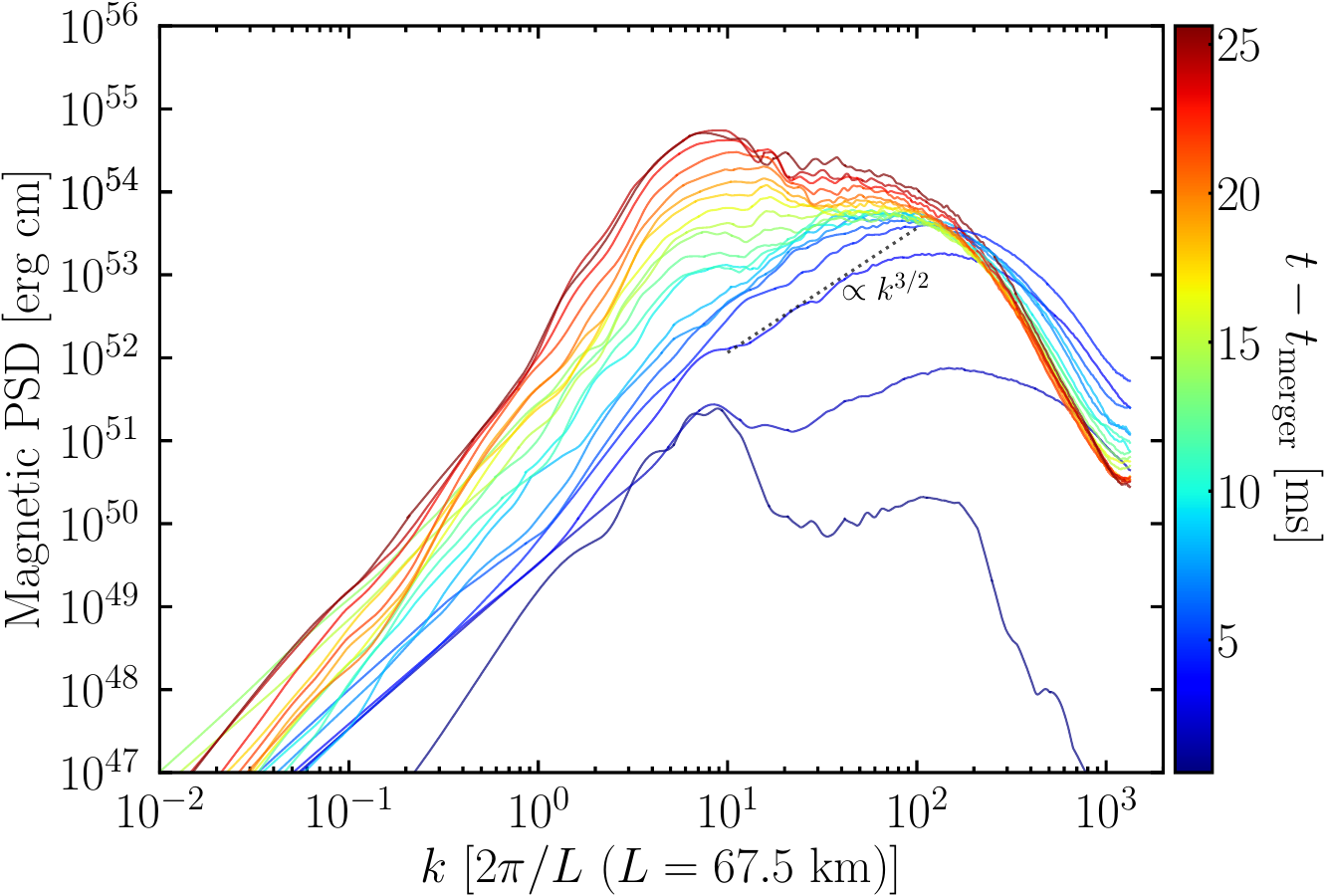}\\
 	 \caption{(Top-left) The rest-mass density foliated MRI quality factor as a function of the post-merger time for $a=12,11,10,9$ in cyan, green, orange, and red. The blue denotes the rest-mass density greater than $10^{13}~{\rm g~cm^{-3}}$. The horizontal dashed line presents the critical quality factor~\cite{Hawley:2011tq}. The vertical gray line presents the time of black hole formation. 
     (Top-right) The butterfly diagram for the toroidal magnetic field measured on the sphere with $r=20~{\rm km}$. (Bottom-left) The kinetic power spectrum density during the hypermassive neutron star phase. (Bottom-right) The magnetic power spectrum density during the hypermassive neutron star phase. The dashed line shows the Kazantsev spectrum $\propto k^{3/2}$. 
      }\label{fig:MRI}
\end{figure*}

The prerequisite of the magnetorotational instability (MRI)-driven dynamo is that the employed grid resolution is fine
 enough to resolve the MRI~\cite{Balbus-Hawley:1991}. We quantify the ability of our grid setup to resolve the MRI with the rest-mass density foliated MRI quality factor:
 \begin{align}
 Q_{\rm MRI,\rho_a} = \frac{\int_{a \le \log_{10}\rho \le a+1} \frac{\lambda_{\rm MRI}}{\Delta x}d^3x}{\int_{a \le \log_{10}\rho \le a+1} d^3x}, 
 \end{align}
 where $\lambda_{\rm MRI}=2\pi B^z/(\sqrt{4\pi\rho}\Omega)$ is the fastest growing mode of the MRI.  
 The top-left panel of Fig.~\ref{fig:MRI} plots the MRI quality factor as a function of the post-merger time, and it shows that the MRI is well resolved throughout the simulation. 

We also confirm the generation of the mean poloidal field:~\url{https://www2.yukawa.kyoto-u.ac.jp/~kenta.kiuchi/anime/FUGAKU2026D/out_yuv420p_Mean.mp4}, which shows that the mean radial magnetic field is generated inside the hypermassive neutron star for $t-t_{\rm merger} \lesssim 25~{\rm ms}$ (see also the MRI quality factor:\url{https://www2.yukawa.kyoto-u.ac.jp/~kenta.kiuchi/anime/FUGAKU2026D/out_yuv420p_Mean_MRI.mp4}). We should note that the mean poloidal field can not be generated without the effective electromotive force due to the MRI-driven turbulence if the fluid flow is purely azimuthal~\cite{Kiuchi:2023obe}, which is likely a good approximation during the hypermassive neutron star phase. However, after black hole formation, this is not the case because of the accretion onto the black hole. 

The top-right panel of Fig.~\ref{fig:MRI} shows the butterfly diagram during the hypermassive neutron star, which collapses to a black hole at $t-t_{\rm merger}\approx 25~{\rm ms}$. The azimuthally averaged toroidal magnetic field is measured on the sphere with a radius of $\approx 20~{\rm km}$. Although it is not clear, it may indicate the initiation of the sign-flip pattern.

The bottom panels in Fig.~\ref{fig:MRI} plot the kinetic and magnetic spectrum density during the hypermassive neutron star phase. The peak in the kinetic power spectrum density appears $k/(2\pi/L)\approx 3$--$4$ corresponding to $\approx 17$--$23~{\rm km}$ scale. The Kelvin-Helmholtz instability-driven kinematic dynamo established the Kazantsev spectrum in the magnetic power spectrum by $t-t_{\rm merger}\approx 3$~ms~\cite{Kazantsev:1968,Kiuchi:2026thl}. 

\subsubsection{Accretion torus phase}
\begin{figure*}[t]
    \includegraphics[width=0.45\linewidth]{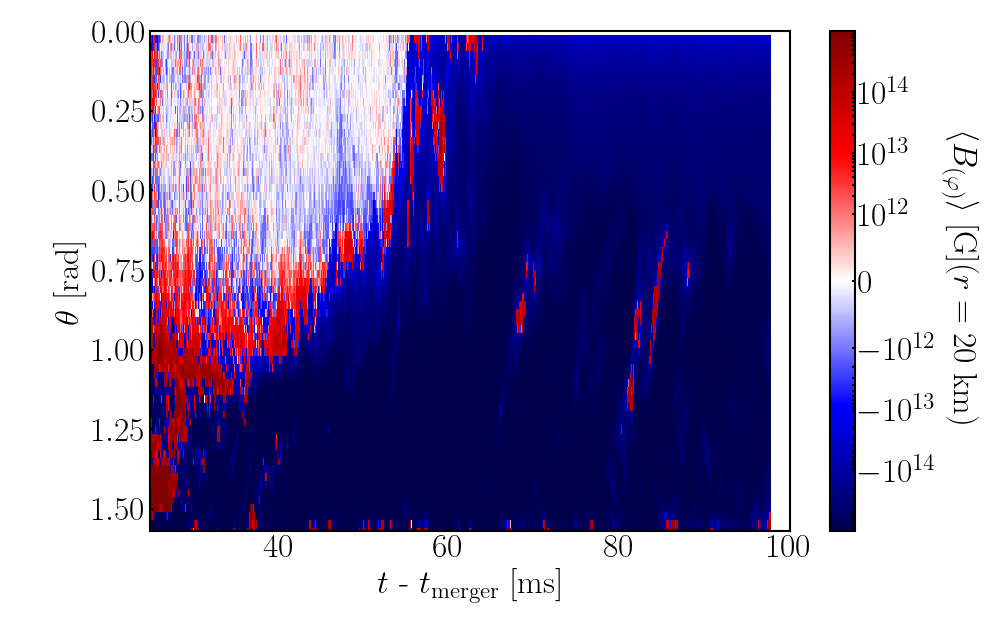}
    \includegraphics[width=0.45\linewidth]{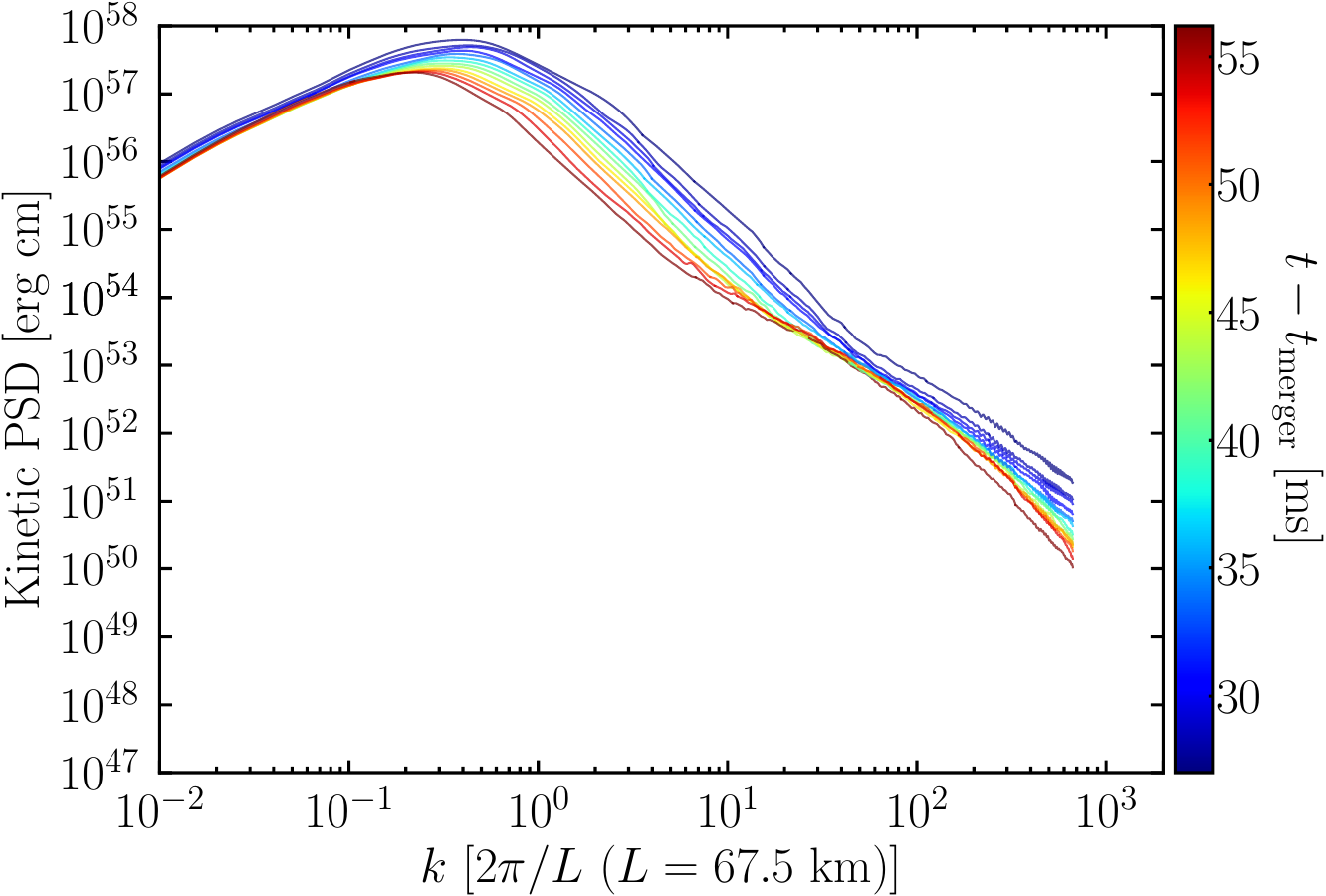}\\
     \includegraphics[width=0.45\linewidth]{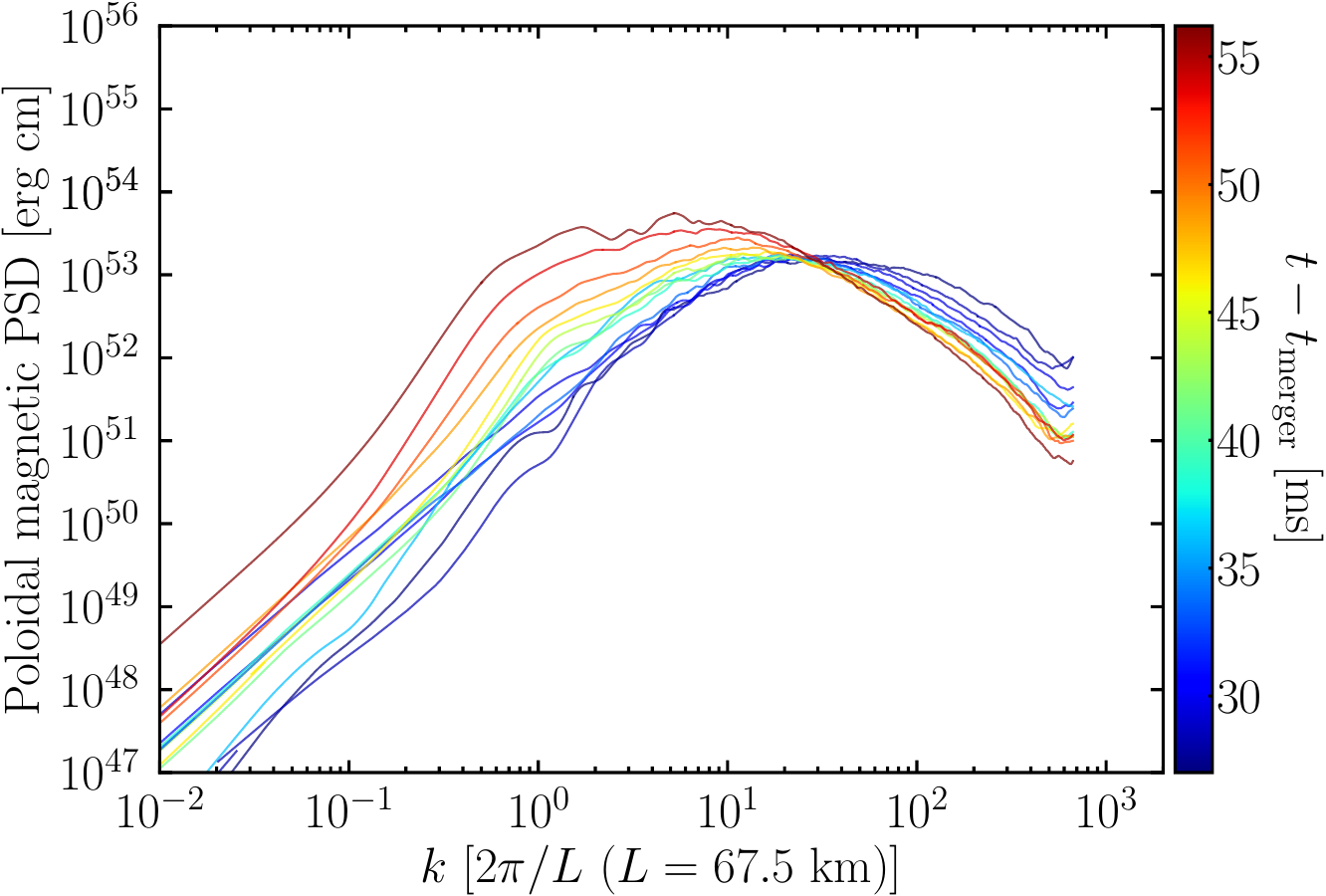}
      \includegraphics[width=0.45\linewidth]{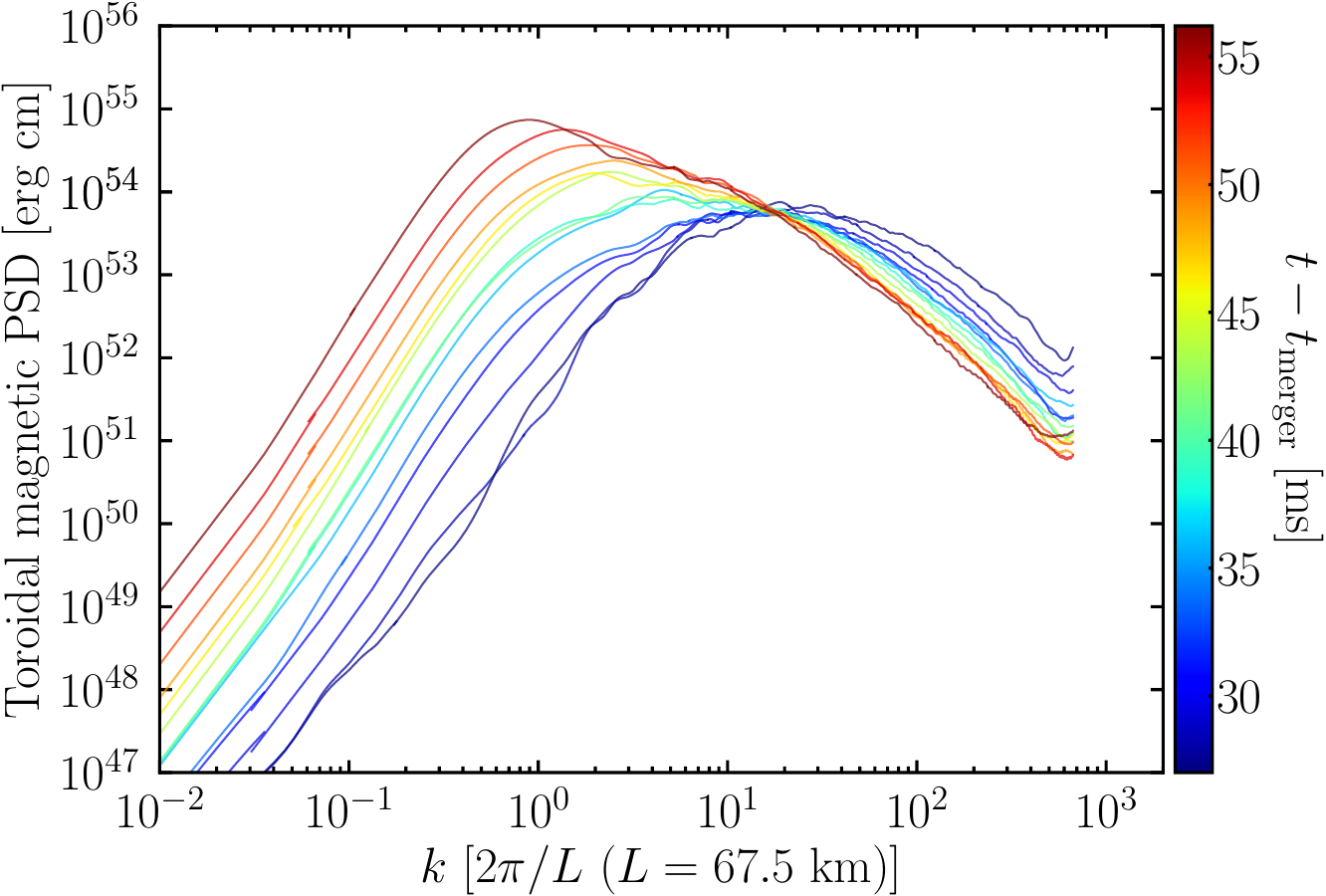}\\
 	 \caption{(Top-left) The same as the top-right panel in Fig.~\ref{fig:MRI}, but for the accretion torus phase. 
     (Top-right) The same as the bottom-left panel in Fig.~\ref{fig:MRI}, but for the accretion torus phase. 
     (Bottom-left) The evolution of the poloidal magnetic power spectrum density for the accretion torus phase. (Bottom-right) The evolution of the toroidal magnetic power spectrum density during the accretion torus phase. 
      }\label{fig:Torus}
\end{figure*}

The top-left panel of Fig.~\ref{fig:Torus} shows the butterfly diagram during the black hole-accretion torus phase, which does not exhibit a clear sign flip. Also, the sign flip in the mean poloidal field generation is less clear, contrary to the hypermassive neutron star phase. It suggests that the $\alpha\Omega$ dynamo is not responsible for the large-scale field generation during the black hole-accretion torus phase. 
The top-right panel in Fig.~\ref{fig:Torus} shows the kinetic power spectrum density peak shifts to $k/(2\pi/L)\approx 0.5$, corresponding to the scale of $\approx 135~{\rm km}$. 
The middle panels in Fig.~\ref{fig:Torus} plot the poloidal and toroidal decomposition of the magnetic power spectrum density. Practically, we decompose into $B^{(R)}, B^{(z)}$ and $B^{(\varphi)}$ in Eq.~(\ref{eq:PSD}). It shows that the poloidal magnetic field shifts towards the large scale. The toroidal magnetic field shifts towards even larger scales due to the winding of the large-scale poloidal field.

To understand this shift, we conduct a shearing-box-like analysis following Ref.~\cite{Held:2022gds}. Given local data centered at $(R,\phi,z)=(R_0,0,0)$ in the cylindrical coordinate system with a certain time slice $t-t_{\rm merger}=\tilde{t}_0$, we relate local Cartesian coordinates $(X,Y,Z)\in [-L_{\rm shear}/2,L_{\rm shear}/2]^3$ to the global Cartesian coordinates employed in the simulation in such a way that
\begin{align}
&R=R_0+X,~\phi=\phi(\tilde{t})+\frac{Y}{R_0},~\phi(\tilde{t})=\Omega_0 (\tilde{t}-\tilde{t}_0),\\
&x=R\cos(\phi(\tilde{t})),~y=R\sin(\phi(\tilde{t})),~z=Z
\end{align}
where $\tilde{t}$ denotes the post-merger time, and $\Omega_0=\Omega(R_0)\propto R_0^{-q}$ with $q=-d\ln \Omega/d\ln R$. We select $\tilde{t}_0=30~{\rm ms}$ and $R_0=20$ and $30~{\rm km}$. We also estimate $\Omega_0=4.2(2.5)\times 10^3~{\rm rad/s}$, $q=1.26$, and the pressure scale height $H=6(11)~{\rm km}$ for $R_0=20(30)~{\rm km}$ from the simulation data for $30~{\rm ms}\le t-t_{\rm merger}\le 45~{\rm ms}$, which is chosen such that it is after the accretion torus formation and before the jet launching. By setting $L_{\rm shear}=6.4(12.8)~{\rm km}$ for $R_0=20(30)~{\rm km}$, a shearing box approximation $L_{\rm shear}/(2R_0) \approx 0.16(0.21)\ll 1$ is reasonably satisfied. For $R_0=20(30)~{\rm km}$, we utilize the nested domain data with ${\rm lv}=13(12)$, which has $\Delta x_{\rm lv}=100(200)~{\rm m}$.

In each time slice, we subtract the background flow such that 
\begin{align}
&\delta v^i(X,Y,Z,\tilde{t})=v^i(X,Y,Z,\tilde{t})-\langle v^i\rangle_Y(X,Z,\tilde{t}),\\
&\delta B^i(X,Y,Z,\tilde{t})=B^i(X,Y,Z,\tilde{t})-\langle B^i\rangle_Y(X,Z,\tilde{t}),
\end{align}
where $\langle\cdot\rangle_Y=1/L_{\rm shear}\int^{L_{\rm shear}/2}_{-L_{\rm shear}/2}(\cdot) dY$, which allows us to estimate the wave interaction of the turbulent components. We compute the Fourier component $\tilde{(\cdot)}$ inside the "shearing" box. Following Ref.~\cite{Held:2022gds}, the radial magnetic field energy evolves
\begin{widetext}
\begin{align}
&\partial_t \left(\frac{|\delta\tilde{B}^x|^2}{2}\right)=-q k_y \partial_{k_x} \left(\frac{|\delta\tilde{B}^x|^2}{2}\right) + N^{(b)}_x,\\
&N^{(b)}_x = \frac{i}{2}\delta \tilde{B}^{x*} \left[k_y \tilde{F}_z-k_z\tilde{F}_y\right] + \text{c.c.},\\
&\tilde{F}_y(k^i)
=\int d^3k' \Big[\delta\tilde{v}^z({k^i}')\delta\tilde{B}^x(k^i-{k^i}')
-\delta\tilde{v}^x({k^i}')\delta\tilde{B}^z(k^i-{k^i}')\Big],\\
&\tilde{F}_z(k^i)
=\int d^3k' \Big[\delta\tilde{v}^x({k^i}')\delta\tilde{B}^y(k^i-{k^i}')
-\delta\tilde{v}^y({k^i}')\delta\tilde{B}^x(k^i-{k^i}')\Big],
\end{align}
\end{widetext}
where we neglect the Ohmic dissipation term since we employ ideal magnetohydrodynamics. 
$N^{(b)}_x$ is called the transfer function describing how the waves with different wave numbers interact through the electromotive force due to the turbulence ${\bf F}={\bf \delta v}\times {\bf\delta  B}$. After computing $N^{(b)}_x$ for $30~{\rm ms} \le t-t_{\rm merger} \le 45~{\rm ms}$, we take the time-average of it.

\begin{figure*}
    \includegraphics[width=0.45\linewidth]{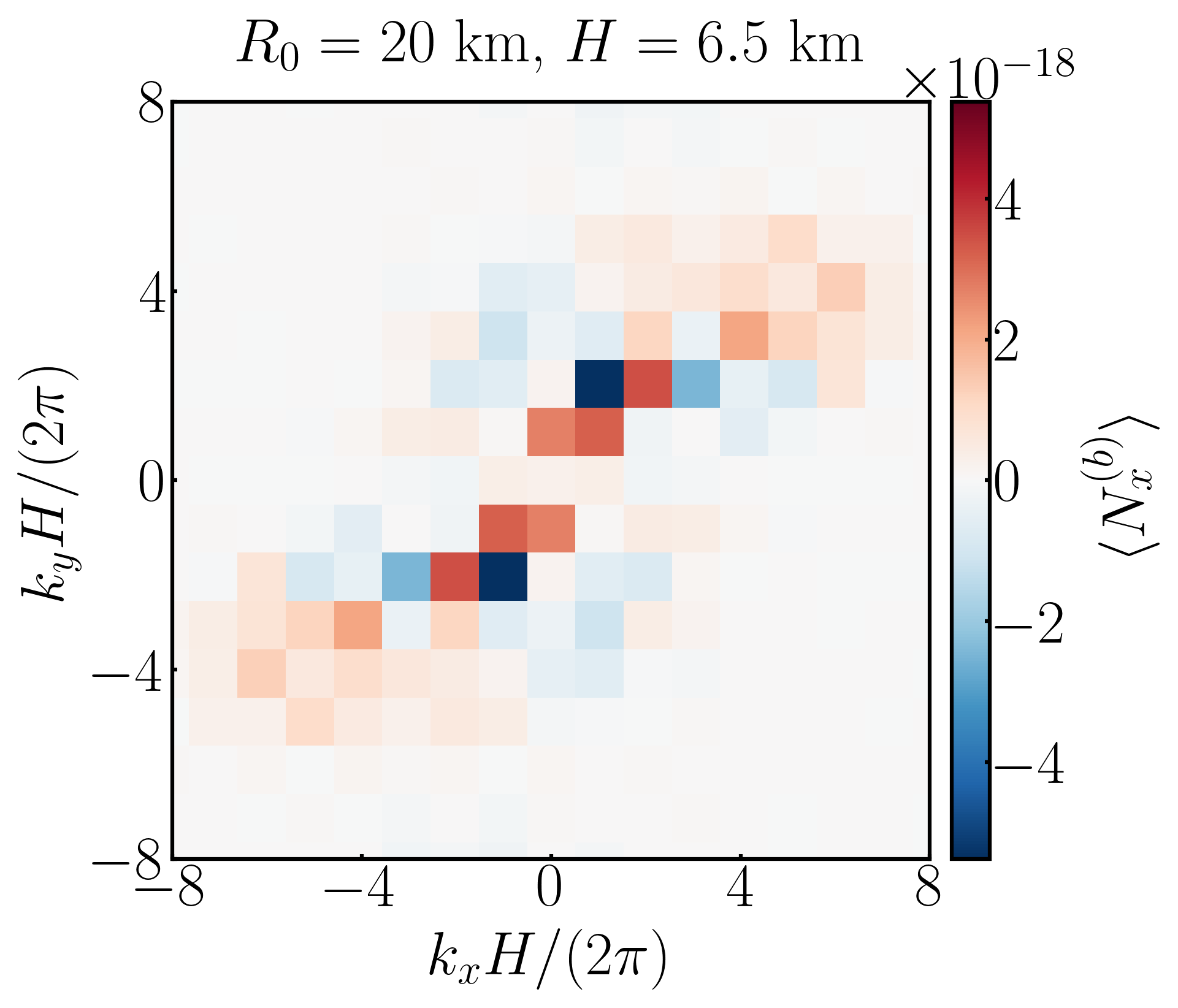}
    \includegraphics[width=0.45\linewidth]{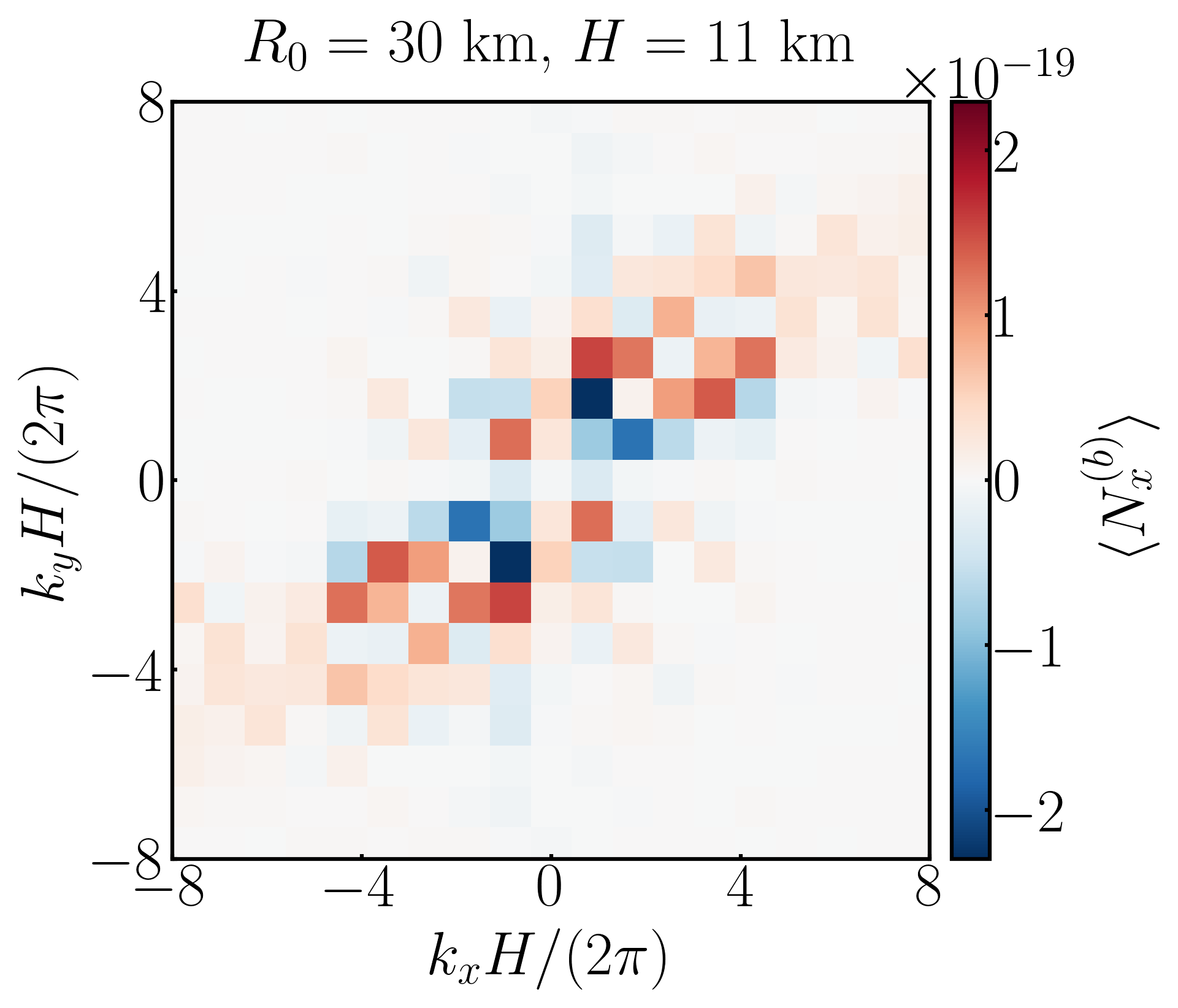}
    \caption{
    (Left) The time-averaged transfer function $\langle N^{(b)}_x\rangle$ on the $k_x$--$k_y$ plane with $R_0=20~{\rm km}$. (Right) The same as the left panel, but with $R_0=30~{\rm km}$. The slice with $k_zH/(2\pi)=1$ is chosen. 
    }\label{fig:Nbx}
\end{figure*}

Figure~\ref{fig:Nbx} plots the time-averaged $N^{(b)}_x$ profiles on the $k_x$--$k_y$ plane with $R_0=20$ and $30~{\rm km}$. It shows that the profile is not concentric but is distorted in the trailing direction, with $k_x/k_y>0$, due to the shear motion. Because of the coexistence of the "receiver" and "giver" regions with $N^{(b)}_x>0$ and $N^{(b)}_x<0$ within $|k_{x,y}H/(2\pi)|\lesssim 3$--$4$, it suggests that the non-linear interactions of the waves with different wave numbers re-seed the energy to the large-scale radial (poloidal) field $\delta \tilde{B}^x$. Also, these features are qualitatively similar in the two independent "shearing" box analyses with $R_0=20$ and $30~{\rm km}$, which have different background flows and different resolutions. 
We furthermore confirm these features are essentially similar with different $k_z$ slices. These findings are qualitatively consistent with the transverse cascade due to the magnetorotational instability with the shear flow in Ref.~\cite{Held:2022gds}.

\section{Spurious spin-down rate estimate}
\begin{figure*}[t]
 	 \includegraphics[width=0.45\linewidth]{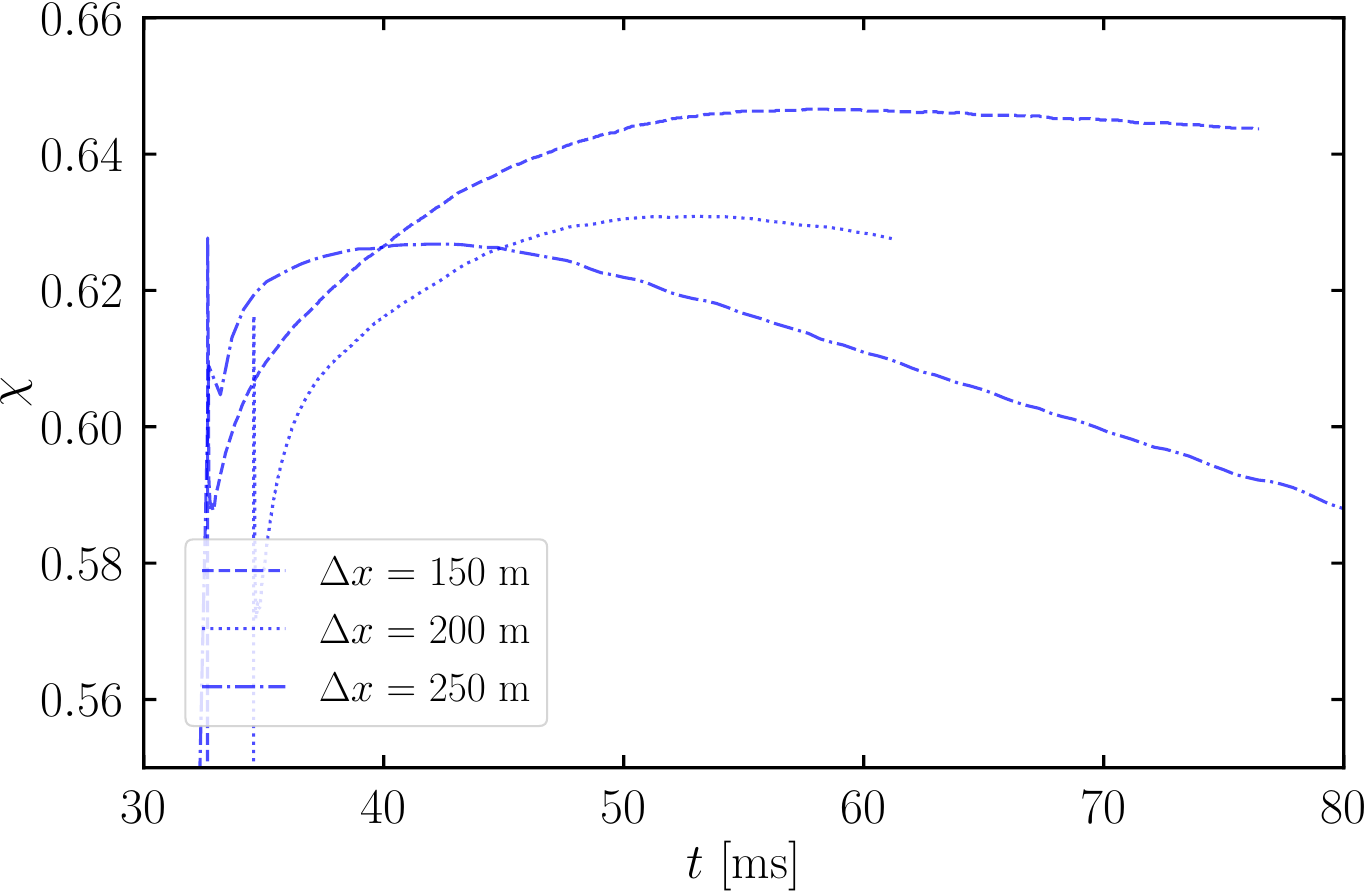}
      \includegraphics[width=0.45\linewidth]{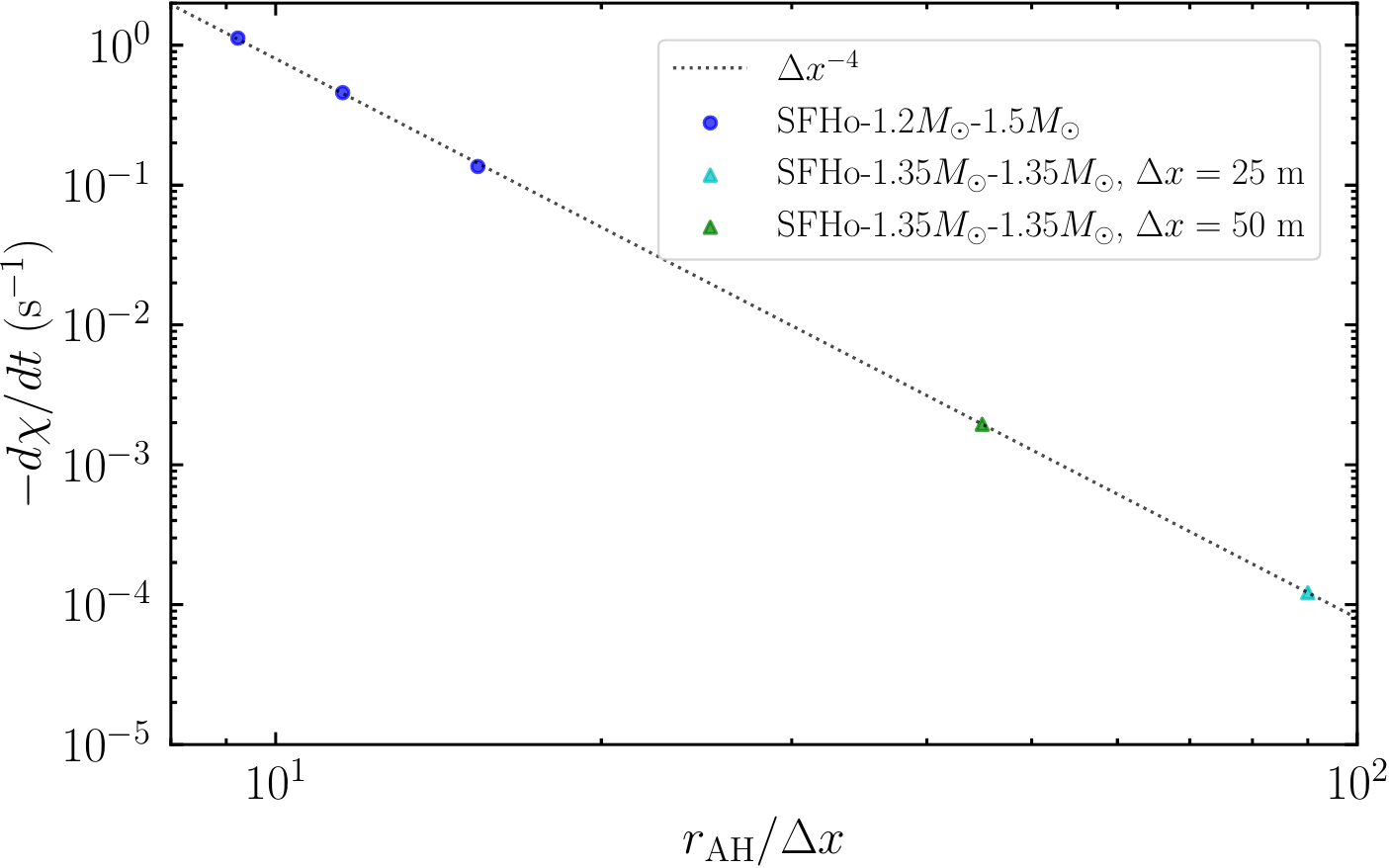}
 	 \caption{(Left) Non-dimensional black-hole spin evolution in the unmagnetized SFHo-$1.2$-$1.5M_\odot$ binary neutron star merger model in Ref.~\cite{Kiuchi:2022}. The dashed, dotted, and dashed-dotted curves denote the employed finest grid resolution with $\Delta x=150~{\rm m}$, $200~{\rm m}$, and $250~{\rm m}$, respectively. (Right) The spurious spin-down rate measured in the left panel as a function of the apparent horizon polar radius divided by the grid resolution (blue circles), and its extrapolation to $25~{\rm m}$ (cyan) and $50~{\rm m}$ (green).  
      }\label{fig:BHspin}
\end{figure*}

Figure~\ref{fig:BHspin} plots the non-dimensional black-hole spin evolution for the binary neutron star models in Ref.~\cite{Kiuchi:2022} (see their Fig.~21), which demonstrates that the numerical dissipation causes spurious spin-down. We quantify the spin-down rate by fitting the data, and we plot the spurious spin-down rate as a function of $r_{\rm AH}/\Delta x$ where $r_{\rm AH}$ is the polar radius of the apparent horizon in the right panel of Fig.~\ref{fig:BHspin}. It shows fourth-order convergence, consistent with the discretization accuracy implemented in the {\tt NANASI} Einstein solver~\cite{Kiuchi:2022}. 
Given the resolution employed in the main paper, we extrapolate the spurious spin-down rate, which results in $-d\chi/dt\approx 1.2\times 10^{-4}~{\rm s^{-1}}$ and $1.9\times 10^{-3}~{\rm s^{-1}}$ for $25~{\rm m}$ and $50~{\rm m}$ resolution, respectively.

\section{Validation for the nested domains removal}
\begin{figure*}[t]
 	 \includegraphics[width=0.45\linewidth]{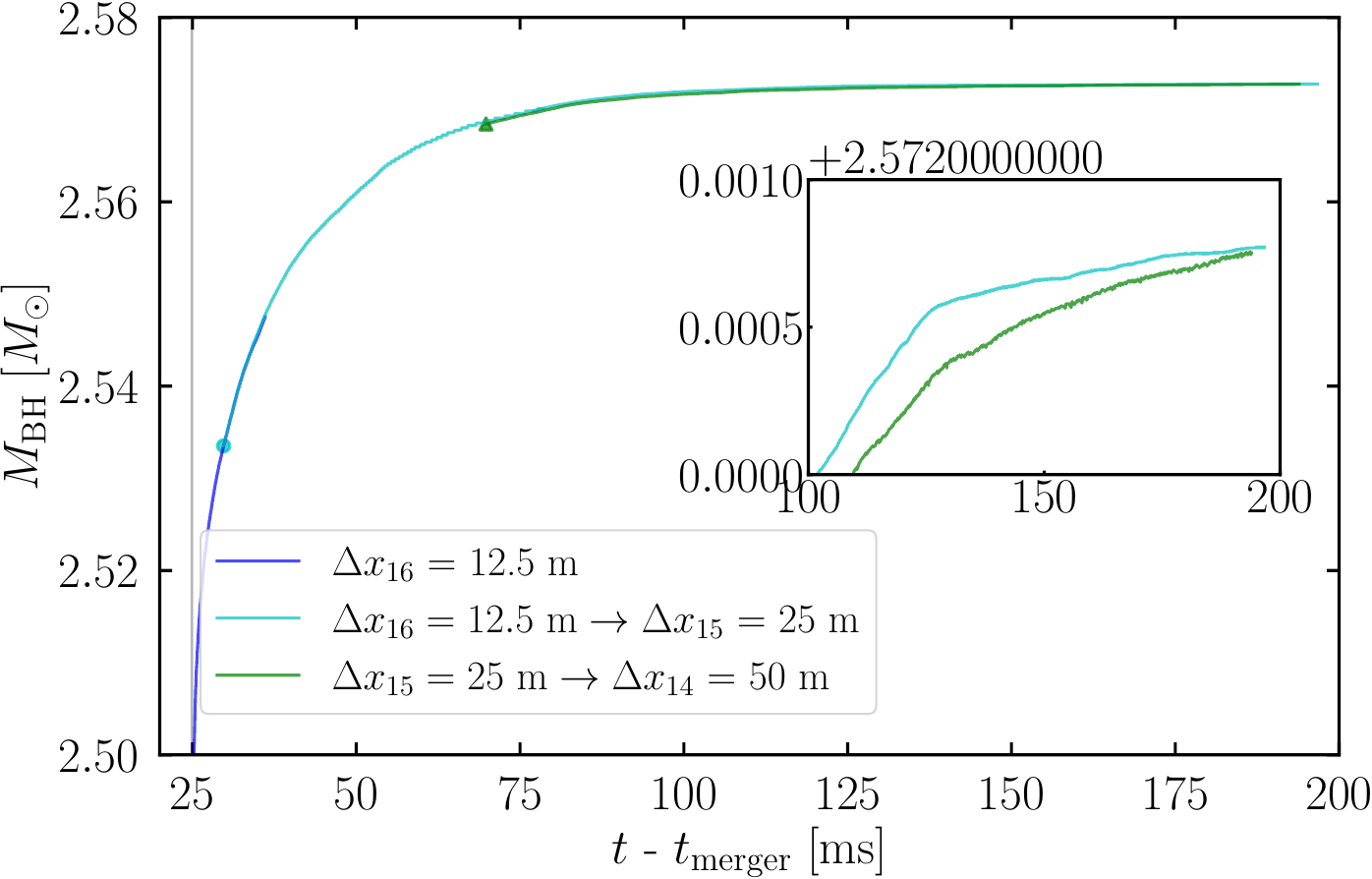}
      \includegraphics[width=0.45\linewidth]{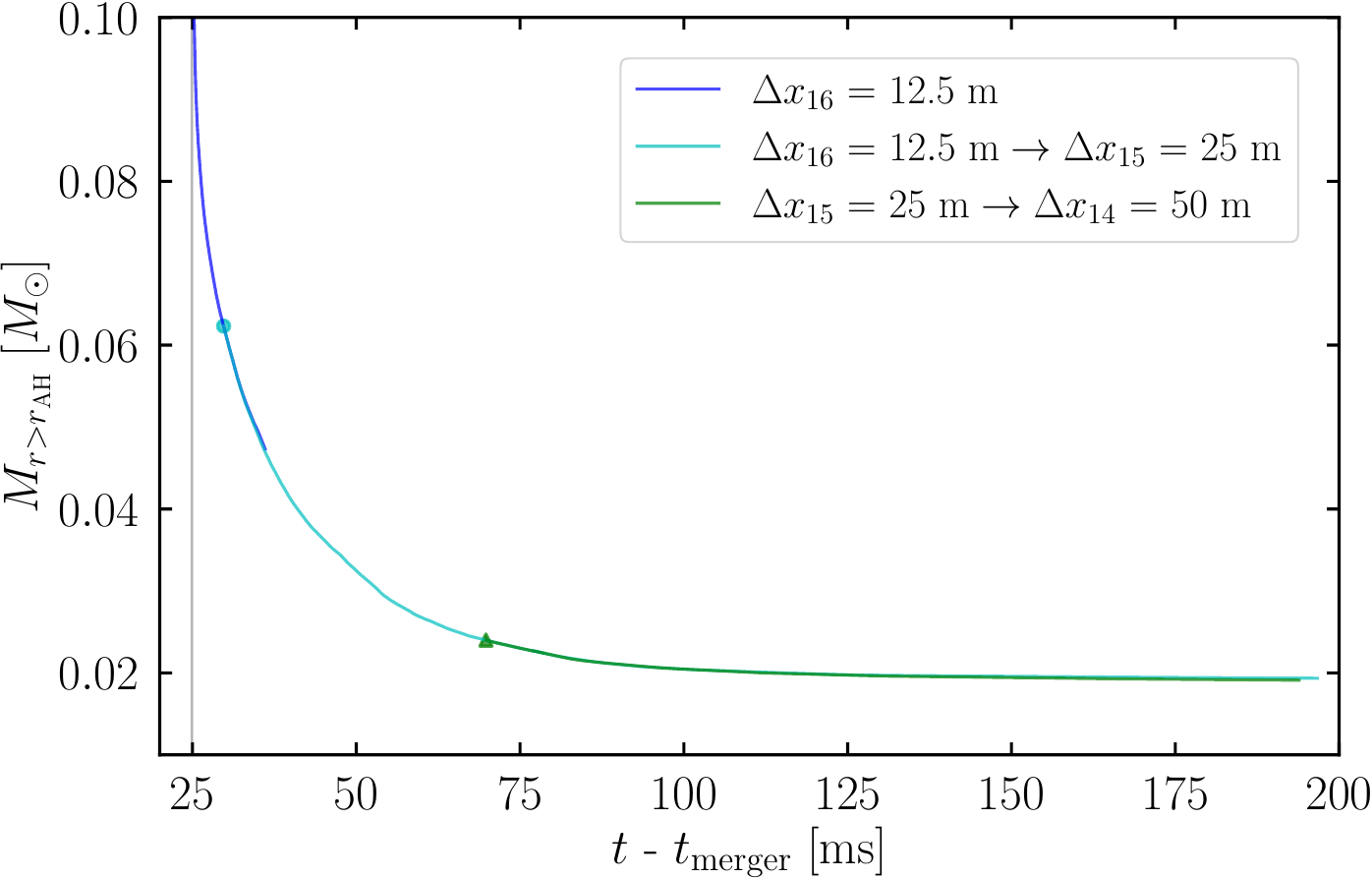}\\
      \includegraphics[width=0.45\linewidth]{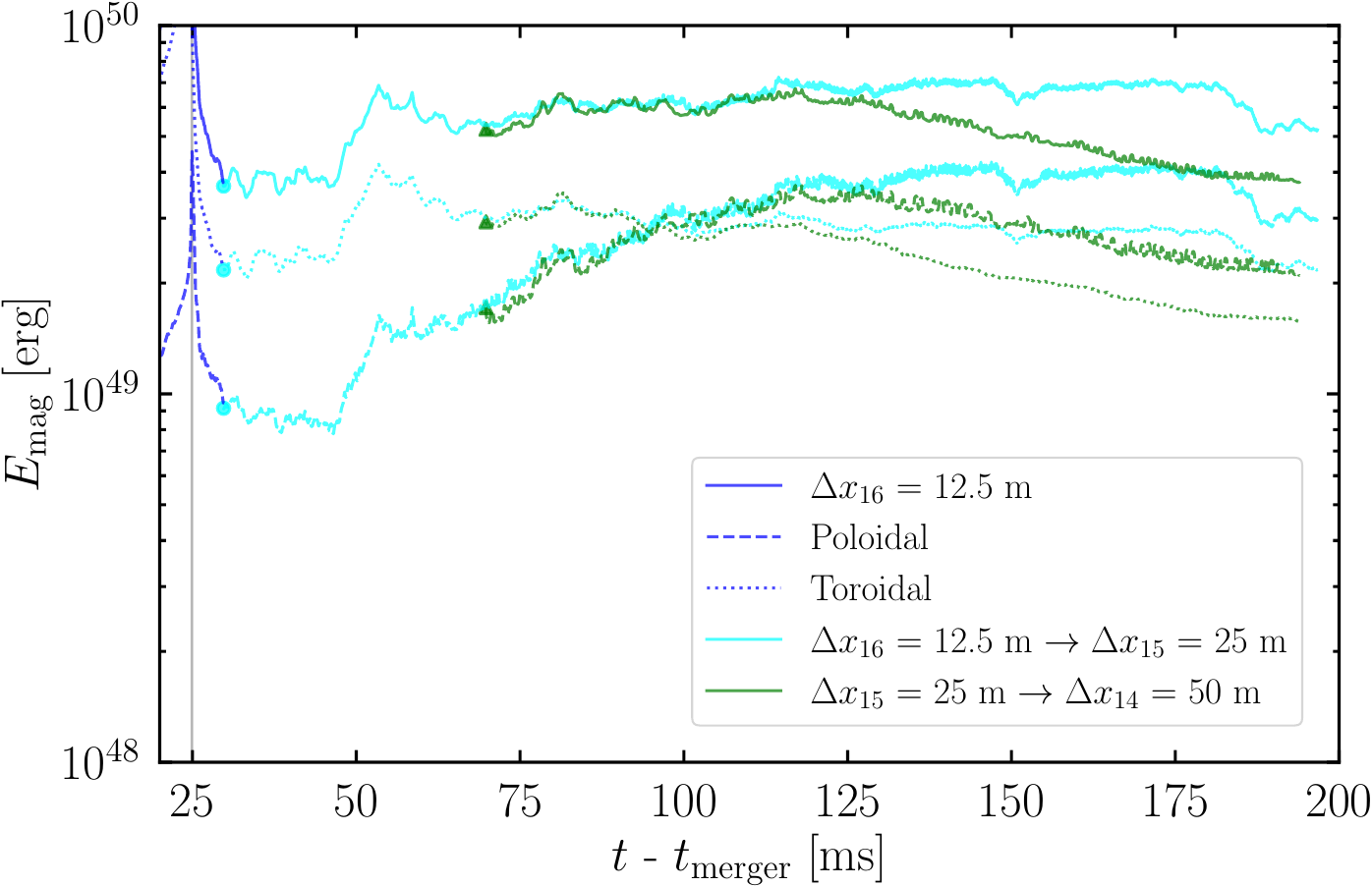}
      \includegraphics[width=0.45\linewidth]{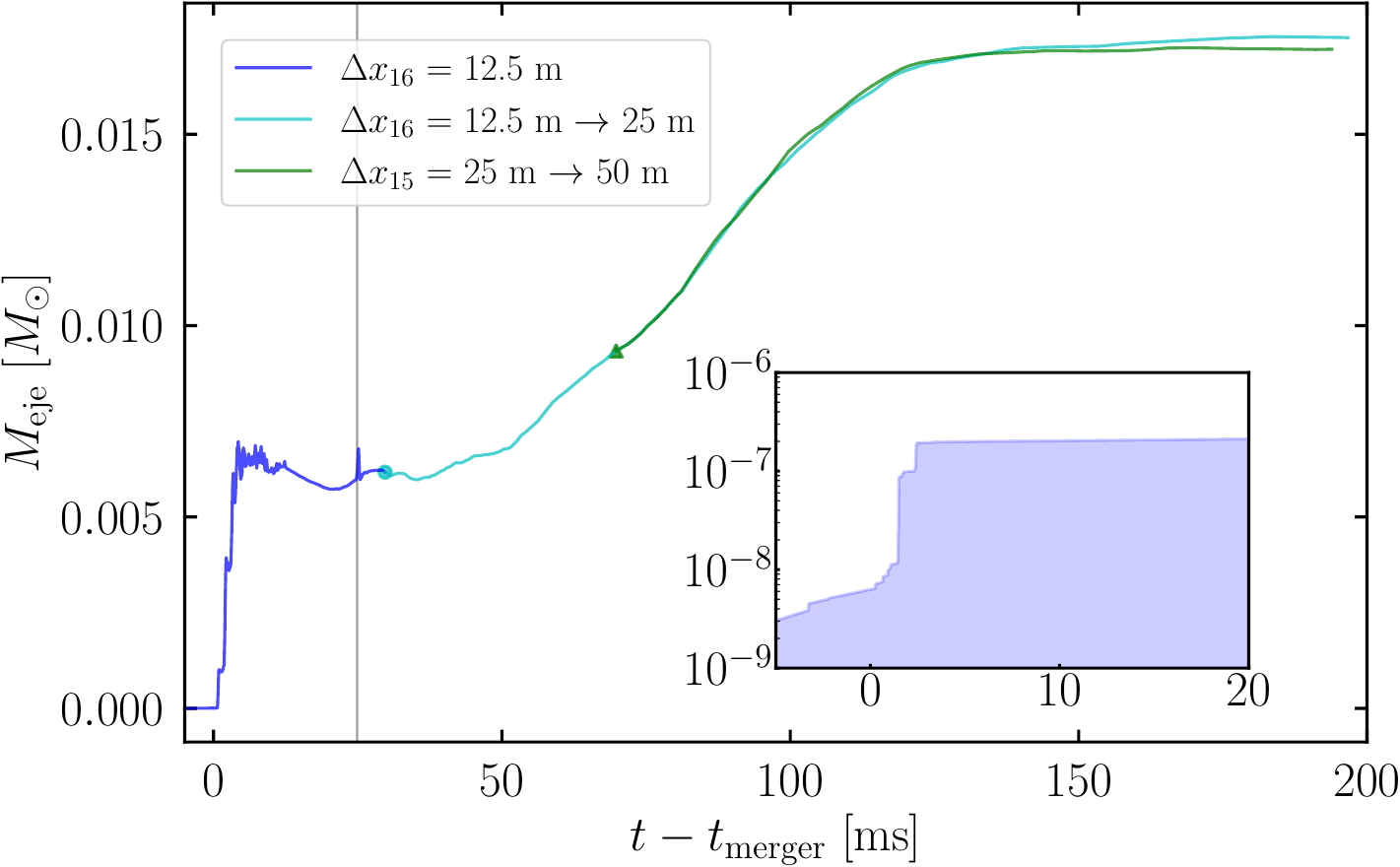}
 	 \caption{(Top-left) Black-hole mass as a function of the post-merger time. The inset magnifies the figure for $100~{\rm ms} \lesssim t-t_{\rm merger} \lesssim 200~{\rm ms}$. 
     (Top-right) Baryonic mass outside the apparent horizon as a function of the post-merger time. (Bottom-left) Electromagnetic energy for the total (solid), poloidal (dashed), and toroidal (dotted) components as a function of the post-merger time, respectively. 
     (Bottom-right) Ejecta mass with the Bernoulli criterion as a function of the post-merger time. The inset shows the baryonic mass conservation error. 
     In all panels, the line color and legend are the same as in Fig.~1 in the main text. 
     The vertical gray line denotes the timing of the black hole formation. 
      }\label{fig:BH}
\end{figure*}

Figure~\ref{fig:BH} plots the black hole mass, the baryonic mass outside the apparent horizon, the electromagnetic energy, and the ejecta mass with the Bernoulli criterion as a function of the post-merger time. The difference in the overlapping regions is rarely seen in the black hole mass and the baryonic mass outside the horizon. 
The total electromagnetic energy at $t-t_{\rm merger}\approx 200~{\rm ms}$ differs by $\sim 20\%$ in $25~{\rm m}$ resolution and $50~{\rm m}$ resolution due to the most likely MRI-driven turbulence. 
Indeed, the $25~{\rm m}$ resolution can resolve the MRI better than the $50~{\rm m}$ resolution (see Fig.~\ref{fig:MRI} for $t-t_{\rm merger} \gtrsim 125~{\rm ms}$). Consequently, the final ejecta mass driven by the large-scale magnetic field is slightly larger at $25~{\rm m}$ resolution than at $50~{\rm m}$ resolution. Nevertheless, it validates our nested-domain removal strategy. 

\section{Non-dimensional spin-down rate formula in the Blandford-Znajek mechanism}
The energy and angular momentum decrease rates of the black hole in the Blandford-Znajek process are given by~\cite{Blandford:1977,Shibata:2023tho}
\begin{align}
&\frac{dM_{\rm BH}}{dt} = - \frac{f(1-f)}{3}(B^r)^2 M_{\rm BH}^2 \chi^2 \left(\hat{r}_++2\right),\\
&\frac{dJ_{\rm BH}}{dt} = - \frac{2(1-f)}{3} \left(B^r\right)^2 M_{\rm BH}^3\chi \hat{r}_+ \left(\hat{r}_++2\right),
\end{align}
where $f=\Omega_F/\Omega_H$ with the angular velocity of the magnetic-field line $\Omega_F$ and the angular velocity of the black-hole horizon $\Omega_H$ (see below for its estimation). With this, the non-dimensional black-hole spin-down rate is
\begin{align}
&\frac{d\chi_{\rm BH}}{dt} = \frac{1}{M_{\rm BH}^2}\frac{dJ_{\rm BH}}{dt} - \frac{2\chi}{M_{\rm BH}} \frac{dM_{\rm BH}}{dt}\nonumber\\
&=-\frac{2(1-f)}{3}(B^r)^2M_{\rm BH}\chi \left(\hat{r}_++2\right) \left(\hat{r}_+-f\chi^2\right).
\end{align}
This equation is used in the main text. 

The left panel of Fig.~\ref{fig:Br} shows that the black-hole angular momentum indeed decreases for $100~{\rm ms}\lesssim t-t_{\rm merger} \lesssim 200~{\rm ms}$.

\section{Luminosity evaluation on the horizon}
We start from the energy and angular momentum equations for magnetohydrodynamics:
\begin{align*}
&\partial_t \left(-\sqrt{-g}{T^t}_t\right) + \partial_i \left(-\sqrt{-g}{T^i}_t\right) = G_0,\\
&\partial_t \left(\sqrt{-g}{T^t}_\varphi\right) + \partial_i \left(\sqrt{-g}{T^i}_\varphi\right) = G_\varphi,
\end{align*}
where $G_0$ and $G_\varphi$ are source terms whose explicit expression can be found in Ref.~\cite{Kiuchi:2022}. If we integrate in volume and apply Gauss's theorem in the flux term, these equations are cast into
\begin{widetext}
\begin{align*}
&\partial_t \int \left(-\alpha\sqrt{\gamma}{T^t}_t\right)d^3x + \oint_{S_\infty} \left(-\alpha\sqrt{\gamma}{T^i}_t\right)dS_i - \oint_{\cal H} \left(-\alpha\sqrt{\gamma}{T^i}_t\right)dS_i= \int G_0 d^3x,\\
&\partial_t \int \left(\sqrt{-g}{T^t}_\varphi\right) d^3x + \oint_{S_\infty} \left(\alpha \sqrt{\gamma}{T^i}_\varphi\right)dS_i - \oint_{\cal H} \left(\alpha\sqrt{\gamma}{T^i}_\varphi\right)dS_i = \int G_\varphi d^3x,
\end{align*}
\end{widetext}
where $S_\infty$ and $\cal H$ denote the surface of the sphere at infinity and the apparent horizon surface, respectively. Assuming no flux at infinity and a purely radial flow on the horizon, we arrive at
\begin{align*}
&\partial_t \int \left(-\alpha\sqrt{\gamma}{T^t}_t\right)d^3x  = \oint_{\cal H} \left(-\alpha\sqrt{\gamma}{T^r}_t\right)d\theta d\varphi + \int G_0 d^3x,\\
&\partial_t \int \left(\sqrt{-g}{T^t}_\varphi\right) d^3x = \oint_{\cal H} \left(\alpha\sqrt{\gamma}{T^r}_\varphi\right)d\theta d\varphi + \int G_\varphi d^3x.
\end{align*}
Therefore, we define energy flux luminosity and Poynting flux luminosity on the apparent horizon:
\begin{widetext}
\begin{align}
&L_{\rm HD} \equiv - \oint_{\cal H} \alpha \sqrt{\gamma}\left({T^r}_t\right)^{(\rm HD)} d\theta d\varphi = \oint_{\cal H} \sqrt{\gamma} D h v^r \left(\frac{\alpha}{w} + v^iu_i \right)d\theta d\varphi,\\
&L_{\rm EM} \equiv -  \oint_{\cal H} \alpha \sqrt{\gamma}\left({T^r}_t\right)^{(\rm EM)} d\theta d\varphi = \oint_{\cal H} \frac{\sqrt{\gamma}}{4\pi} \left[ b^2 w v^r \left(\frac{\alpha}{w}+v^iu_i\right)
-\alpha b^r (v^i b_i)
\right]d\theta d\varphi, \label{eq:Poy}
\end{align}
\end{widetext}
where $(T^{\mu\nu})^{\rm (HD)}$ and $(T^{\mu\nu})^{\rm (EM)}$ denote the stress-energy tensor for the relativistic fluid and electromagnetic field, respectively. The ingoing (outgoing) luminosity implies the black-hole mass increase (decrease). 

An alternative definition of the energy flux could be found in the 3+1 formulation~\cite{Kiuchi:2022}:
\begin{widetext}
\begin{align}
\partial_t \left(\sqrt{\gamma}\rho_H\right) + \partial_i \left
(\sqrt{\gamma}\left[\rho h w^2 v^i + \left(P-\frac{B^2}{4\pi}+\frac{b^2}{8\pi}\right)\beta^i+\frac{B^2}{4\pi}\left(v^i + \beta^i\right)-\frac{\alpha}{4\pi w} \left(B^j u_j\right)B^i\right]\right) = \text{Source term},
\end{align}
\end{widetext}
where $\rho_H = T^{\mu\nu}n_\mu n_\nu$. If we introduce an electric field $E^i\equiv - \epsilon^{ijk} u_j B_k/w$ describing the ideal magnetohydrodynamics~\cite{Shibata-textbook}, the second, third, and fourth terms in the flux term are
\begin{widetext}
\begin{align}
&-\frac{B^2}{4\pi} + \frac{b^2}{8\pi} = - \frac{E^2+B^2}{8\pi},\\
&\frac{B^2}{4\pi}\left(v^i + \beta^i\right)-\frac{\alpha}{4\pi w} \left(B^j u_j\right)B^i = \frac{\alpha}{4\pi} {\epsilon^i}_{jk} E^j B^k. \label{eq:Poynting}
\end{align}
\end{widetext}
Therefore, Eq.~(\ref{eq:Poynting}) corresponds to the Poynting flux. We may define
\begin{widetext}
\begin{align}
&L_\mathrm{Poy} \equiv \oint_{\cal H} \sqrt{\gamma} \left[\frac{B^2}{4\pi}\left(v^r + \beta^r\right)-\frac{\alpha}{4\pi w} \left(B^j u_j\right)B^r\right]d\theta d\varphi. 
\end{align}
\end{widetext}

The momentum flux luminosity and its counterpart for the electromagnetic field are defined:
\begin{widetext}
\begin{align}
&{\cal L}_{\rm HD} \equiv \oint_{\cal H}\alpha\sqrt{\gamma} \left({T^r}_\varphi\right)^{\rm (HD)}d\theta d\varphi = \oint_{\cal H}\sqrt{\gamma} D v^r h u_\varphi d\theta d\varphi,\\
&{\cal L}_{\rm EM} \equiv \oint_{\cal H} \alpha\sqrt{\gamma}\left({T^r}_\varphi\right)^{\rm (EM)}d\theta d\varphi = \oint_{\cal H} \frac{\sqrt{\gamma}}{4\pi} 
\left[ 
b^2 w v^r u_\varphi - \alpha b^r b_\varphi 
\right] d\theta d\varphi.
\end{align}
\end{widetext}
The ingoing (outgoing) luminosity implies the black-hole spin-up (spin-down). 

Practically, we measure the Poynting flux and the angular momentum flux for the electromagnetic field with the condition $\sigma_B \ge 1$~\cite{Gottlieb:2023est}. 

The isotropic-equivalent luminosity is defined by
\begin{align}
L_{\rm Poy, iso,\theta < \theta_j} \equiv \frac{2L_{EM,\theta < \theta_j}}{1-\cos\theta_j},
\end{align}
where $L_{EM,\theta<\theta_j}$ is Eq.~(\ref{eq:Poy}) integrated for $0<\theta<\theta_j$ on the sphere with the radius of $500~{\rm km}$.

\begin{figure*}[t]
 	 \includegraphics[width=0.45\linewidth]{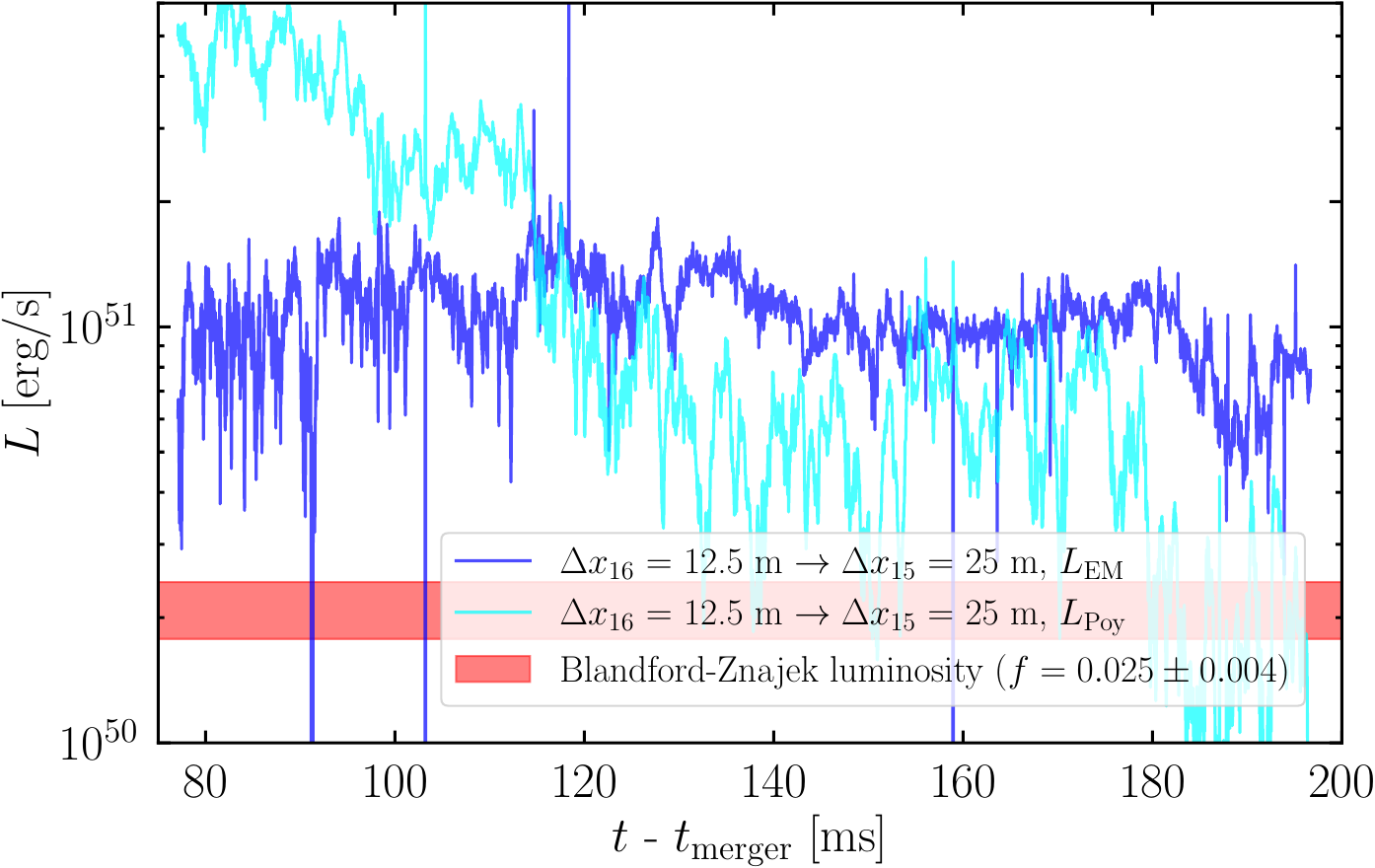}
 	 \includegraphics[width=0.45\linewidth]{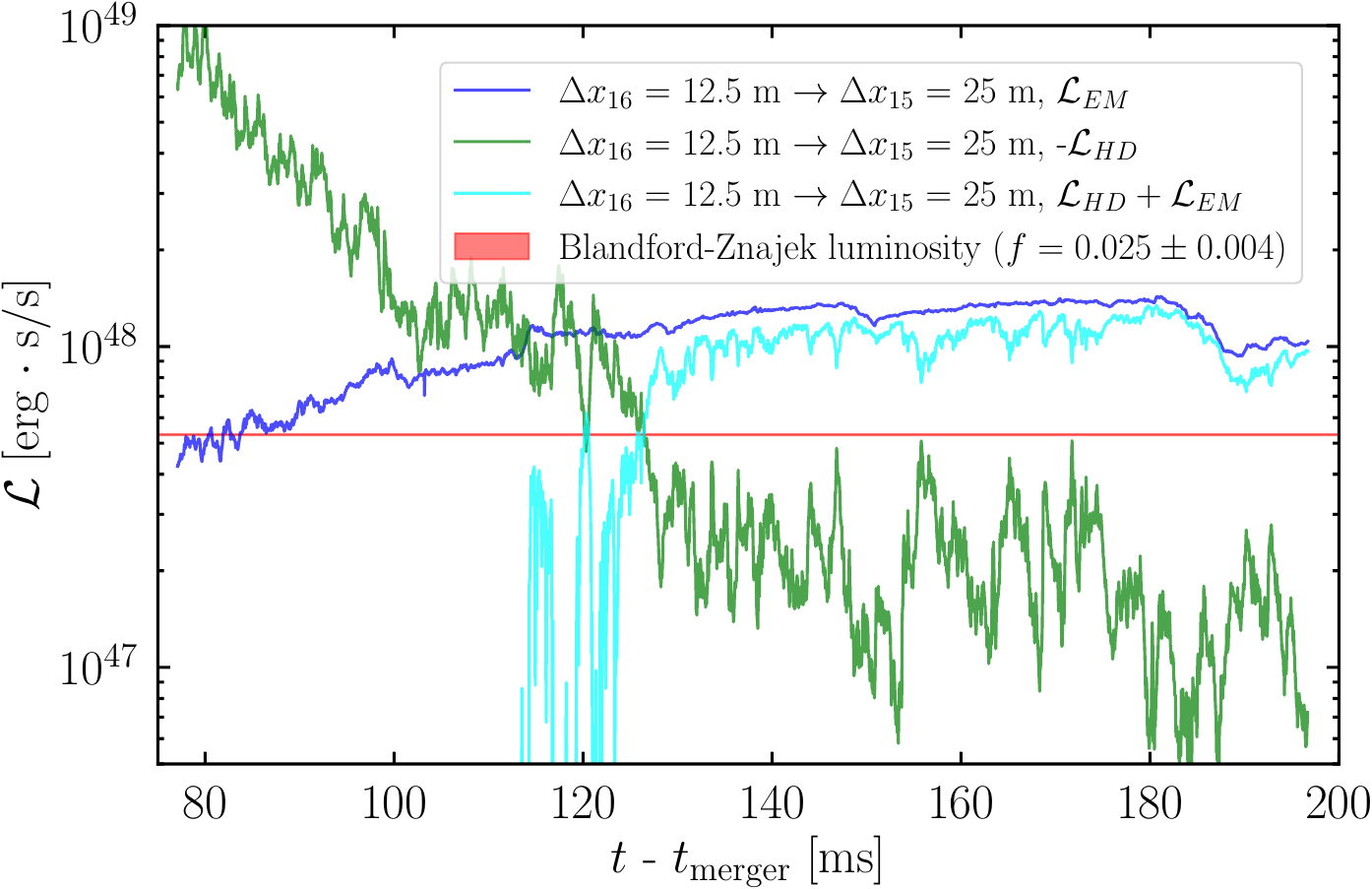}
 	 \caption{(Left) Poynting flux luminosity. (Right) Momentum flux luminosity for the electromagnetic field (blue), ingoing momentum flux luminosity for the relativistic hydrodynamics fluid (green), and net momentum flux luminosity (cyan). All quantities are measured on the apparent horizon as a function of the post-merger time. In the left panel, the red band is an analytical estimate for the Blandford-Znajek mechanism with uncertainty $f$. 
      }\label{fig:LBZ}
\end{figure*}

Figure~\ref{fig:LBZ} plots the Poynting flux on the left panel and the momentum flux for the electromagnetic field $\mathcal{L}_{EM}$, the ingoing momentum flux for the relativistic hydrodynamics fluid $(-\mathcal{L}_{HD})$, and the {\it net} momentum flux $(\mathcal{L}_{HD}+\mathcal{L}_{EM})$ on the right panel as a function of the post-merger time. 

\section{Estimation of the radial magnetic field on the horizon and the $f$ parameter in the Blandford-Znajek mechanism}
\begin{figure*}[t]
 	 \includegraphics[width=0.45\linewidth]{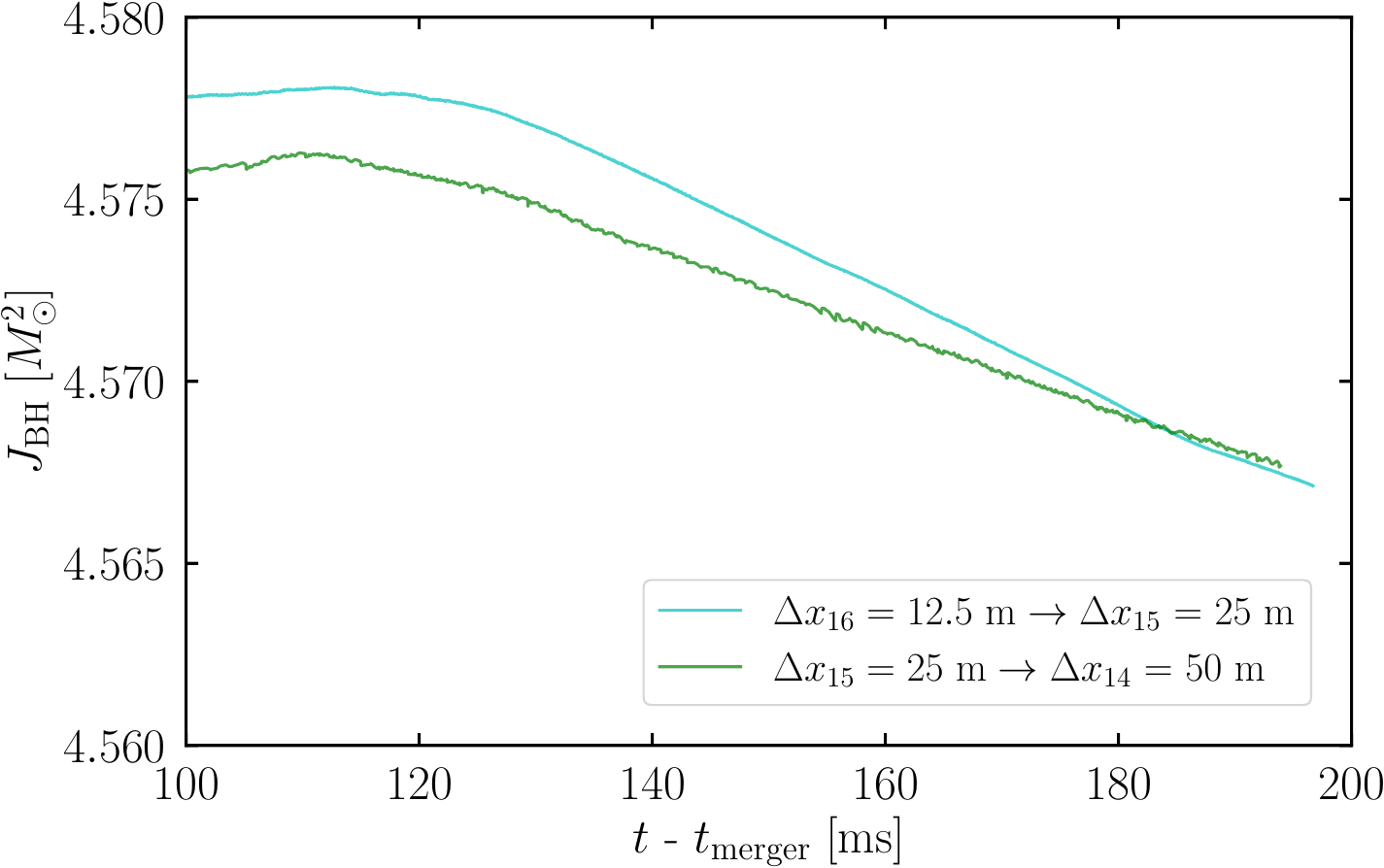}
 	 \includegraphics[width=0.45\linewidth]{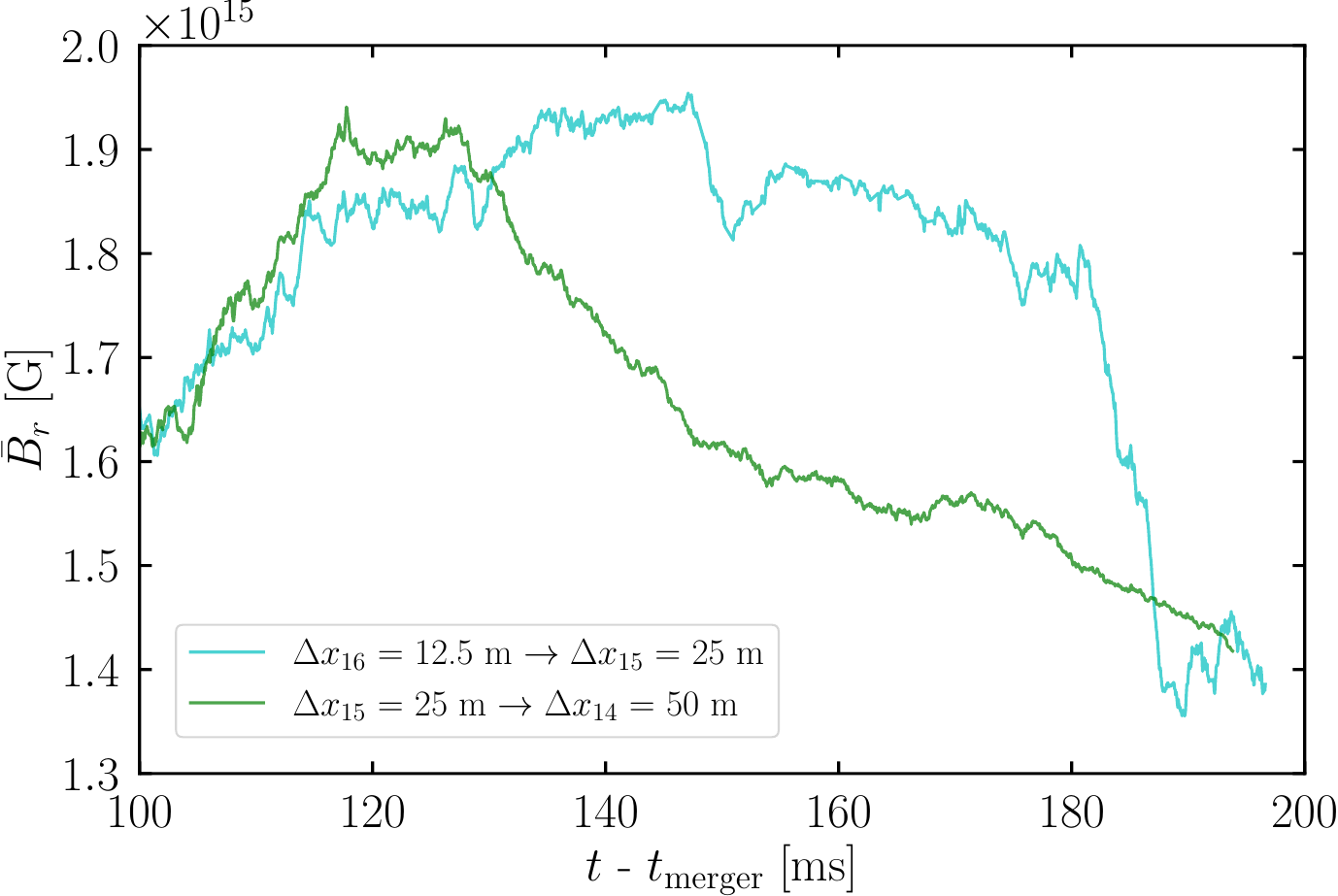}
 	 \caption{(Left) Black hole angular momentum as a function of the post-merger time. (Right) Azimuthally averaged radial magnetic field on the apparent horizon as a function of the post-merger time.
      }\label{fig:Br}
\end{figure*}

The right panel of Fig.~\ref{fig:Br} plots the polar angle and azimuthally averaged radial magnetic field strength on the apparent horizon as a function of the post-merger time. We furthermore average in time for $100~{\rm ms}\lesssim t-t_{\rm merger} \lesssim 200~{\rm ms}$, and obtain $\langle\bar{B}^r\rangle\approx 1.8\times10^{15}~{\rm G}$ for the $\Delta x_{15}=25~{\rm m}$ resolution and $\approx 1.7\times 10^{15}~{\rm G}$ for the $\Delta x_{14}=50~{\rm m}$ resolution, respectively.

\begin{figure*}[t]
    \centering
    \includegraphics[width=0.48\textwidth]{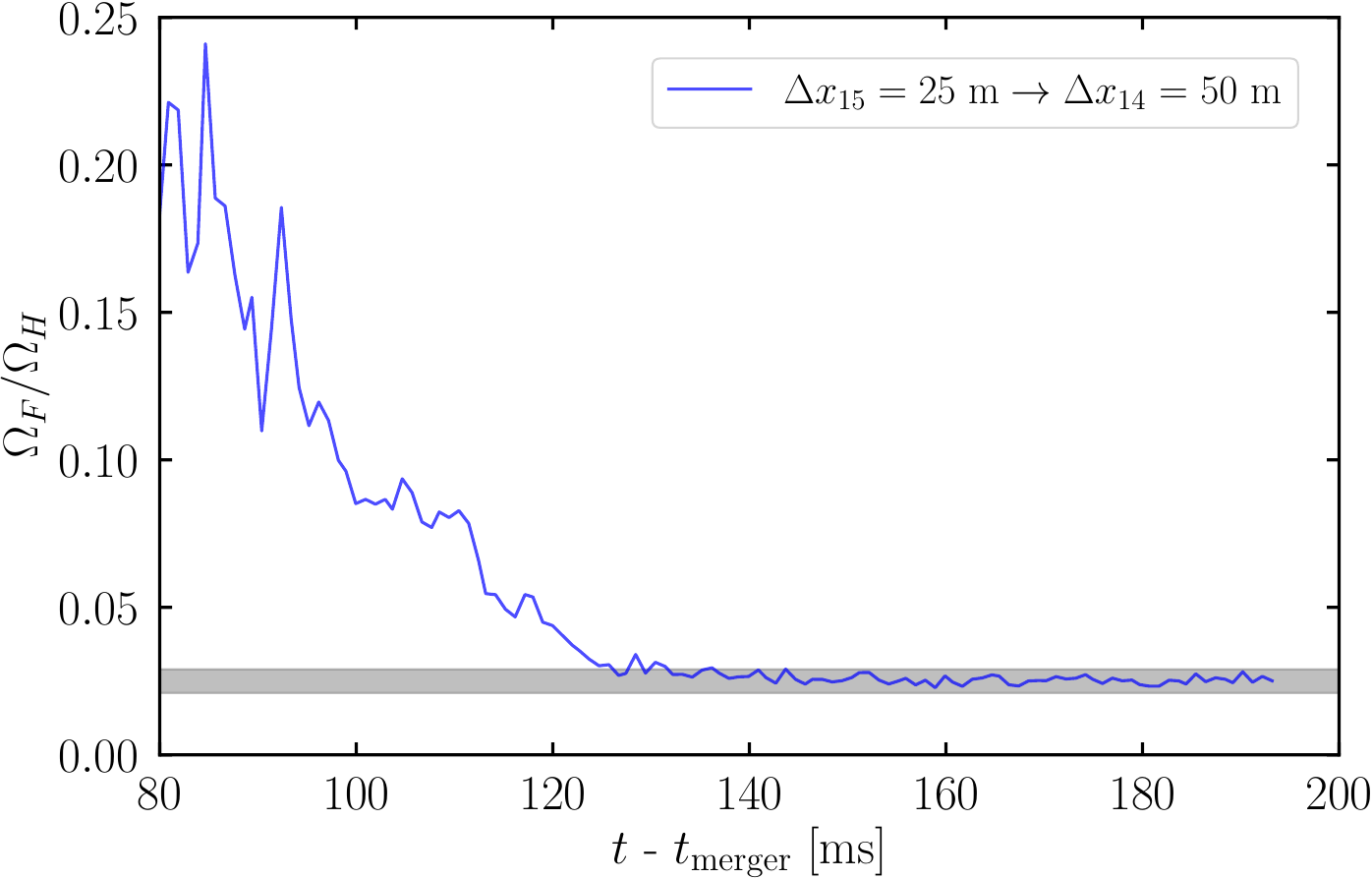}
    \hfill
    \includegraphics[width=0.48\textwidth]{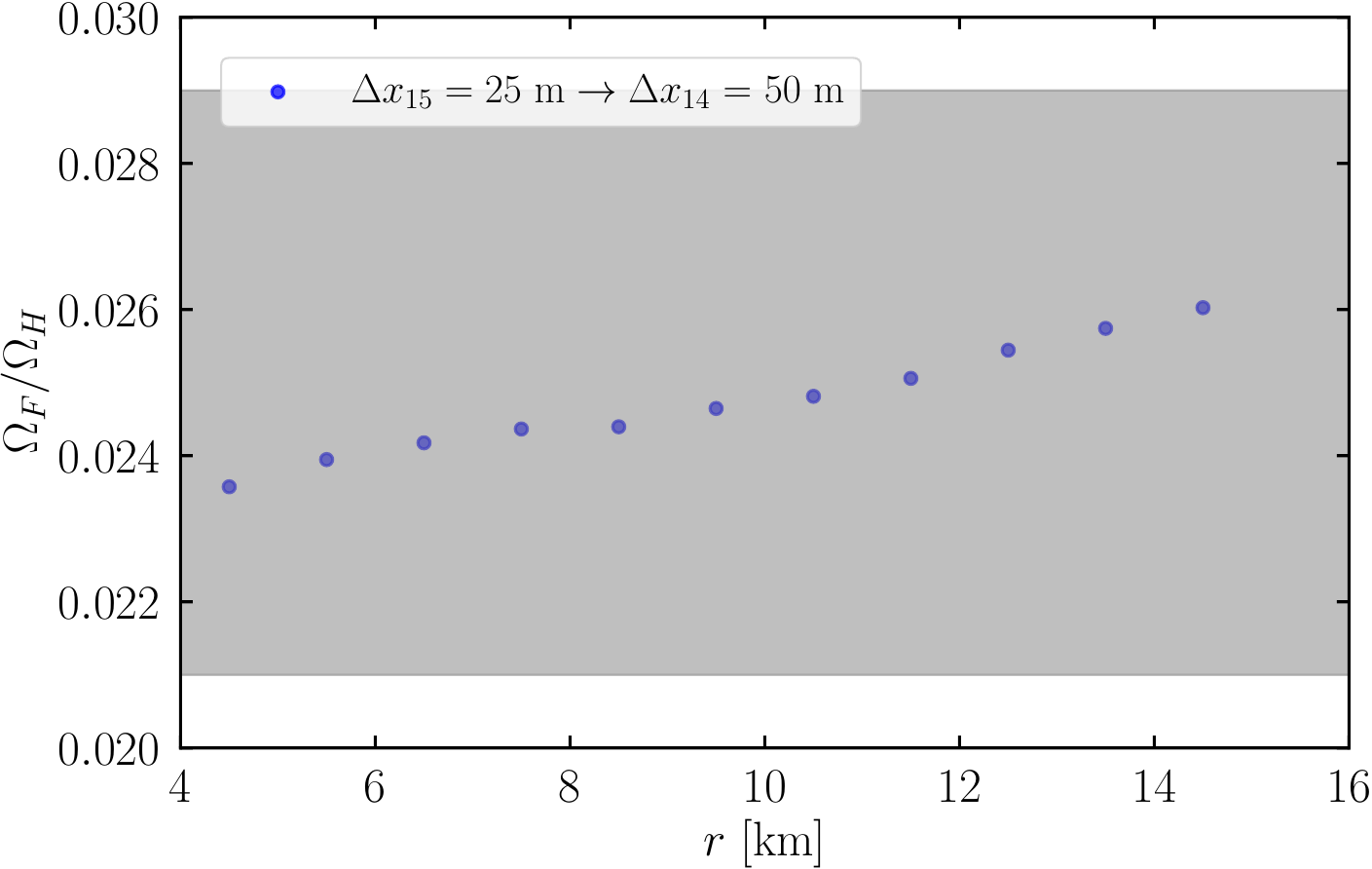}
    \vspace{0.5em}
    \includegraphics[width=0.48\textwidth]{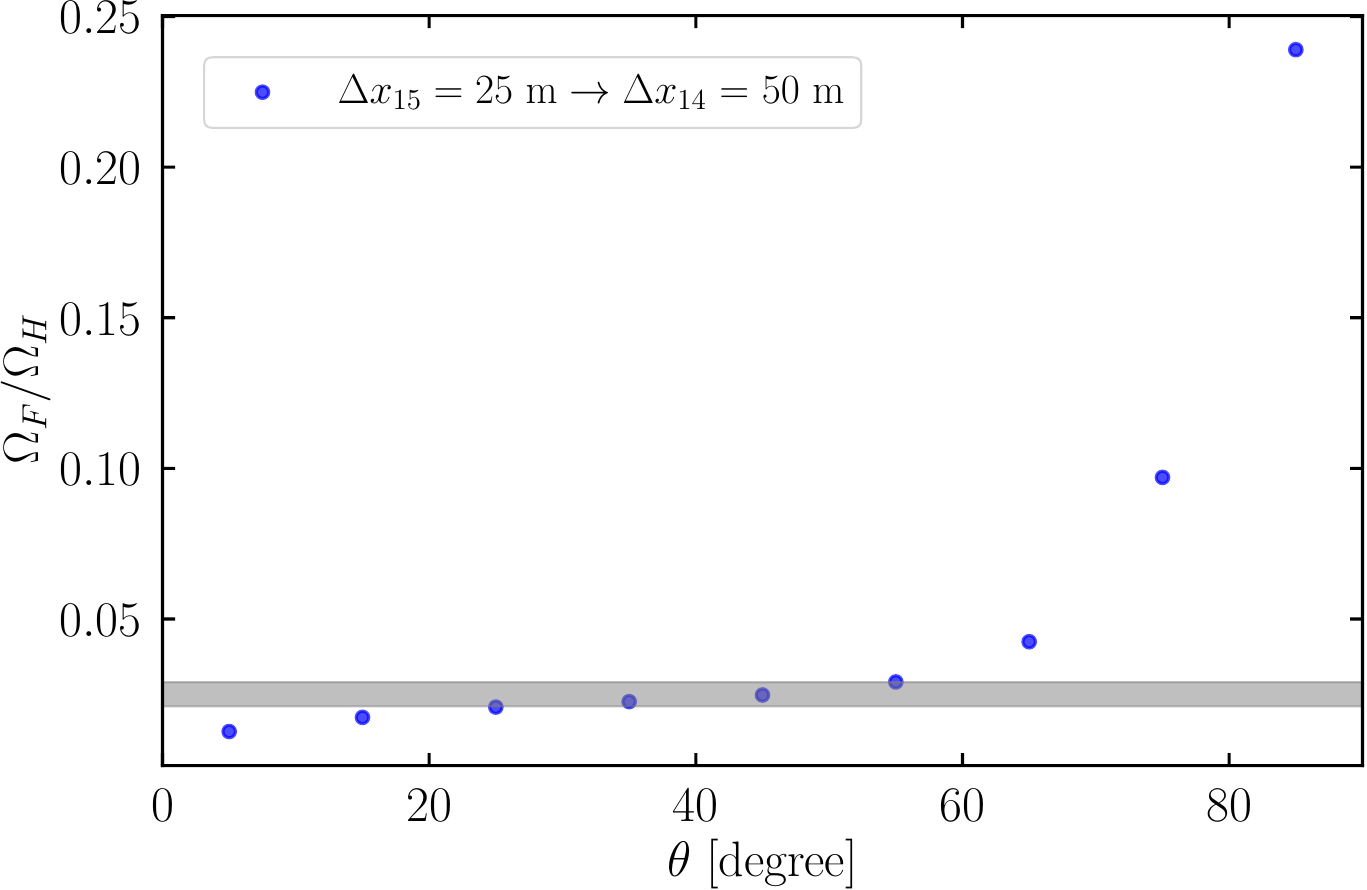}
    \hfill
    \includegraphics[width=0.48\textwidth]{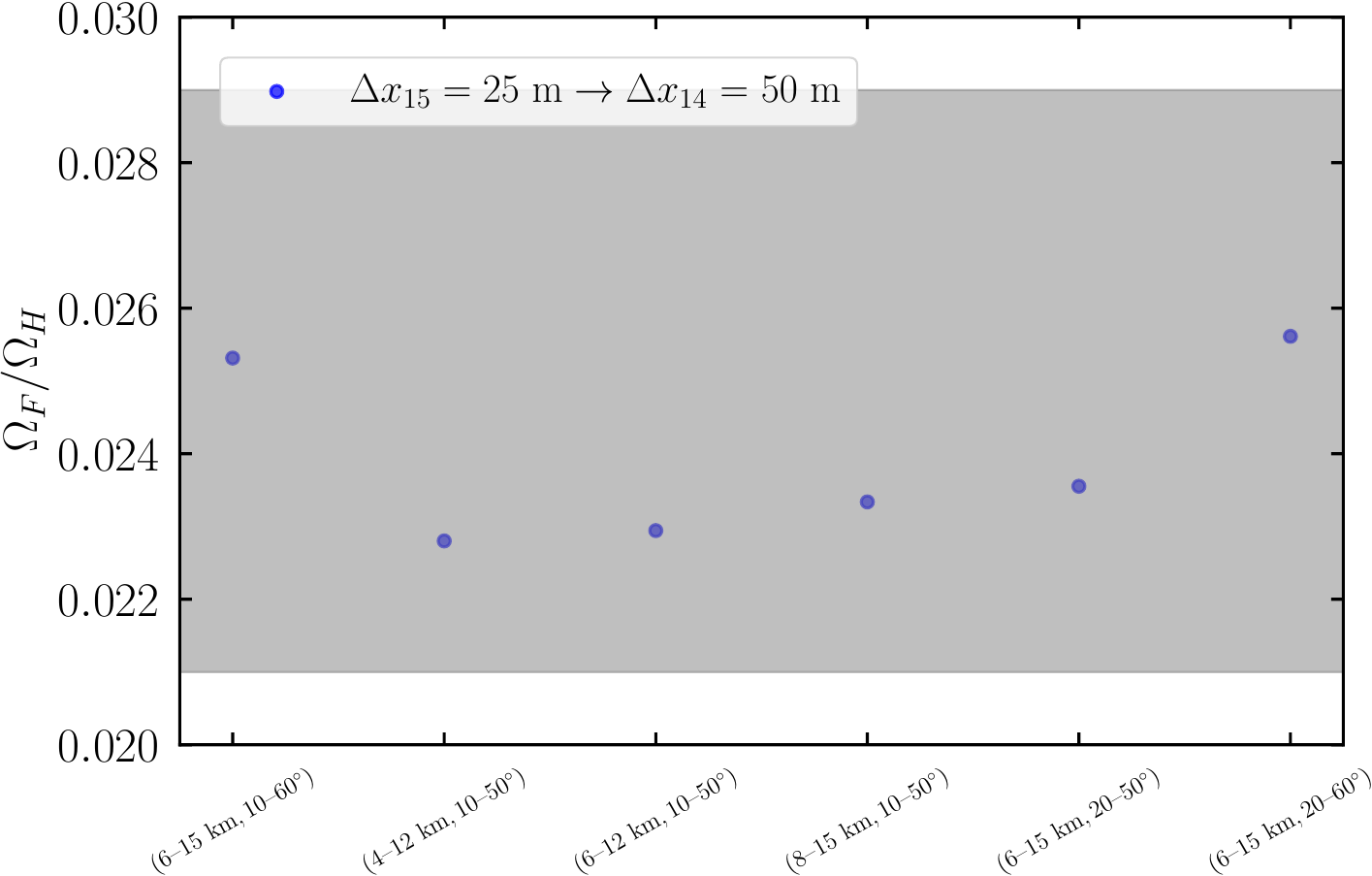}
    \caption{Dependence of $f=\Omega_F/\Omega_H$ on the post-merger time and on the integration domain. Top-left: time evolution for the reference domain. Top-right: radial profile for $10^\circ\leq\theta\leq60^\circ$. Bottom-left: angular profile for $6~{\rm km}\leq r\leq15~{\rm km}$. Bottom-right: values obtained with different radial and angular cuts. The horizontal axis label shows the range in $r~{\rm [km]}$ and $\theta^\circ$. The profiles and cut tests use data at $t-t_{\rm merger} \geq 150$~ms. The horizontal gray band presents Eq.~(\ref{eq:f_result}). 
    }
    \label{fig:f_tests}
\end{figure*}

The spin-down luminosity in the Blandford-Znajek mechanism depends on $f$. 
To compare the luminosity obtained in our simulation to the canonical Blandford-Znajek power, we must define an effective $\Omega_F$ and measure it during the spin-down phase. For a stationary, axisymmetric, and degenerate electromagnetic field, the field-line angular velocity is defined by \citep{Blandford:1977, gralla2014spacetime}
\begin{equation}
    \Omega_F = -F_{tA}/F_{\varphi A},
    \qquad A\in\{R,z\}.
    \label{eq:omegaf_definition}
\end{equation}
Here $F_{\mu \nu}$ is the Faraday tensor and $(R,\varphi,z)$ are cylindrical coordinates around the symmetry axis. The post-merger system is only approximately axisymmetric and quasi-stationary during the spin-down phase, so applying Eqs.~\eqref{eq:omegaf_definition} may give different results depending on position and time, and on which of the two relations is used ($A =R $ or $z$). Here we interpret Eqs.~\eqref{eq:omegaf_definition} as a definition of an effective field-line angular velocity, obtained by combining both relations and averaging over the funnel during the spin-down phase. Particularly, we minimize the residual
\begin{equation}
    \mathcal{E}(\Omega_F) := \int_{\mathcal D} \left[ \left(F_{tR}+\Omega_F F_{\varphi R}\right)^2+ \left(F_{tz}+\Omega_F F_{\varphi z}\right)^2 \right] d^3x\,,
\end{equation}
where $\mathcal{D}$ is the integration domain (the funnel). The minimizing value reads
\begin{equation}
    \Omega_F = -\frac{ \displaystyle\int_{\mathcal D} \left( F_{\varphi R}F_{tR}+ F_{\varphi z}F_{tz} \right)d^3x}{\displaystyle\int_{\mathcal D}\left(F_{\varphi R}^2+F_{\varphi z}^2 \right)d^3x}.
    \label{eq:omega_f}
\end{equation}
For the present comparison, we adopt $M_{\rm BH} =2.57\,M_\odot$ 
and $\chi=0.69$, which give
\begin{equation}
    \Omega_H \approx 1.581\times10^4~{\rm s^{-1}}.
    \label{eq:omega_H}
\end{equation}
In Fig.~\ref{fig:f_tests}, we summarize the time evolution of $f$ and its dependence on the integration domain of Eq.~\eqref{eq:omega_f}.  At each time, the reference value is obtained using $6~{\rm km}\leq r\leq15~{\rm km}$, $10^\circ\leq\theta\leq60^\circ$, and $\sigma_B\geq1$. 
Here, $r = \sqrt{R^2 + z^2}$. The near-axis region is excluded because the determination of $\Omega_F$ becomes ill-conditioned as $R\rightarrow0$. The radial and angular profiles are obtained by combining the data at $t-t_{\rm merger} \geq 153$~ms. The ratio $f$ decreases rapidly during the early evolution and settles after $t-t_{\rm merger} \simeq 53$~ms. Averaging over the subsequent spin-down phase, and accounting for the dependence on the spatial cuts, we obtain 
\begin{equation}
    f\approx0.025\pm0.004. 
    \label{eq:f_result}
\end{equation}

\bibliography{reference}

\begin{thebibliography}{73}%
\makeatletter
\providecommand \@ifxundefined [1]{%
 \@ifx{#1\undefined}
}%
\providecommand \@ifnum [1]{%
 \ifnum #1\expandafter \@firstoftwo
 \else \expandafter \@secondoftwo
 \fi
}%
\providecommand \@ifx [1]{%
 \ifx #1\expandafter \@firstoftwo
 \else \expandafter \@secondoftwo
 \fi
}%
\providecommand \natexlab [1]{#1}%
\providecommand \enquote  [1]{``#1''}%
\providecommand \bibnamefont  [1]{#1}%
\providecommand \bibfnamefont [1]{#1}%
\providecommand \citenamefont [1]{#1}%
\providecommand \href@noop [0]{\@secondoftwo}%
\providecommand \href [0]{\begingroup \@sanitize@url \@href}%
\providecommand \@href[1]{\@@startlink{#1}\@@href}%
\providecommand \@@href[1]{\endgroup#1\@@endlink}%
\providecommand \@sanitize@url [0]{\catcode `\\12\catcode `\$12\catcode
  `\&12\catcode `\#12\catcode `\^12\catcode `\_12\catcode `\%12\relax}%
\providecommand \@@startlink[1]{}%
\providecommand \@@endlink[0]{}%
\providecommand \url  [0]{\begingroup\@sanitize@url \@url }%
\providecommand \@url [1]{\endgroup\@href {#1}{\urlprefix }}%
\providecommand \urlprefix  [0]{URL }%
\providecommand \Eprint [0]{\href }%
\providecommand \doibase [0]{http://dx.doi.org/}%
\providecommand \selectlanguage [0]{\@gobble}%
\providecommand \bibinfo  [0]{\@secondoftwo}%
\providecommand \bibfield  [0]{\@secondoftwo}%
\providecommand \translation [1]{[#1]}%
\providecommand \BibitemOpen [0]{}%
\providecommand \bibitemStop [0]{}%
\providecommand \bibitemNoStop [0]{.\EOS\space}%
\providecommand \EOS [0]{\spacefactor3000\relax}%
\providecommand \BibitemShut  [1]{\csname bibitem#1\endcsname}%
\let\auto@bib@innerbib\@empty
\bibitem [{\citenamefont {Goldstein}\ \emph {et~al.}(2017)\citenamefont
  {Goldstein} \emph {et~al.}}]{Goldstein:2017mmi}%
  \BibitemOpen
  \bibfield  {author} {\bibinfo {author} {\bibfnamefont {A.}~\bibnamefont
  {Goldstein}} \emph {et~al.},\ }\href {\doibase 10.3847/2041-8213/aa8f41}
  {\bibfield  {journal} {\bibinfo  {journal} {Astrophys. J. Lett.}\ }\textbf
  {\bibinfo {volume} {848}},\ \bibinfo {pages} {L14} (\bibinfo {year}
  {2017})},\ \Eprint {http://arxiv.org/abs/1710.05446} {arXiv:1710.05446
  [astro-ph.HE]} \BibitemShut {NoStop}%
\bibitem [{\citenamefont {Savchenko}\ \emph {et~al.}(2017)\citenamefont
  {Savchenko} \emph {et~al.}}]{Savchenko:2017ffs}%
  \BibitemOpen
  \bibfield  {author} {\bibinfo {author} {\bibfnamefont {V.}~\bibnamefont
  {Savchenko}} \emph {et~al.},\ }\href {\doibase 10.3847/2041-8213/aa8f94}
  {\bibfield  {journal} {\bibinfo  {journal} {Astrophys. J. Lett.}\ }\textbf
  {\bibinfo {volume} {848}},\ \bibinfo {pages} {L15} (\bibinfo {year}
  {2017})},\ \Eprint {http://arxiv.org/abs/1710.05449} {arXiv:1710.05449
  [astro-ph.HE]} \BibitemShut {NoStop}%
\bibitem [{\citenamefont {Abbott}\ \emph
  {et~al.}(2017{\natexlab{a}})\citenamefont {Abbott} \emph
  {et~al.}}]{LIGOScientific:2017vwq}%
  \BibitemOpen
  \bibfield  {author} {\bibinfo {author} {\bibfnamefont {B.~P.}\ \bibnamefont
  {Abbott}} \emph {et~al.} (\bibinfo {collaboration} {LIGO Scientific,
  Virgo}),\ }\href {\doibase 10.1103/PhysRevLett.119.161101} {\bibfield
  {journal} {\bibinfo  {journal} {Phys. Rev. Lett.}\ }\textbf {\bibinfo
  {volume} {119}},\ \bibinfo {pages} {161101} (\bibinfo {year}
  {2017}{\natexlab{a}})},\ \Eprint {http://arxiv.org/abs/1710.05832}
  {arXiv:1710.05832 [gr-qc]} \BibitemShut {NoStop}%
\bibitem [{\citenamefont {Abbott}\ \emph
  {et~al.}(2017{\natexlab{b}})\citenamefont {Abbott} \emph
  {et~al.}}]{LIGOScientific:2017ync}%
  \BibitemOpen
  \bibfield  {author} {\bibinfo {author} {\bibfnamefont {B.~P.}\ \bibnamefont
  {Abbott}} \emph {et~al.} (\bibinfo {collaboration} {LIGO Scientific, Virgo,
  Fermi GBM, INTEGRAL, IceCube, AstroSat Cadmium Zinc Telluride Imager Team,
  IPN, Insight-Hxmt, ANTARES, Swift, AGILE Team, 1M2H Team, Dark Energy Camera
  GW-EM, DES, DLT40, GRAWITA, Fermi-LAT, ATCA, ASKAP, Las Cumbres Observatory
  Group, OzGrav, DWF (Deeper Wider Faster Program), AST3, CAASTRO, VINROUGE,
  MASTER, J-GEM, GROWTH, JAGWAR, CaltechNRAO, TTU-NRAO, NuSTAR, Pan-STARRS,
  MAXI Team, TZAC Consortium, KU, Nordic Optical Telescope, ePESSTO, GROND,
  Texas Tech University, SALT Group, TOROS, BOOTES, MWA, CALET, IKI-GW
  Follow-up, H.E.S.S., LOFAR, LWA, HAWC, Pierre Auger, ALMA, Euro VLBI Team, Pi
  of Sky, Chandra Team at McGill University, DFN, ATLAS Telescopes, High Time
  Resolution Universe Survey, RIMAS, RATIR, SKA South Africa/MeerKAT}),\ }\href
  {\doibase 10.3847/2041-8213/aa91c9} {\bibfield  {journal} {\bibinfo
  {journal} {Astrophys. J. Lett.}\ }\textbf {\bibinfo {volume} {848}},\
  \bibinfo {pages} {L12} (\bibinfo {year} {2017}{\natexlab{b}})},\ \Eprint
  {http://arxiv.org/abs/1710.05833} {arXiv:1710.05833 [astro-ph.HE]}
  \BibitemShut {NoStop}%
\bibitem [{\citenamefont {Eichler}\ \emph {et~al.}(1989)\citenamefont
  {Eichler}, \citenamefont {Livio}, \citenamefont {Piran},\ and\ \citenamefont
  {Schramm}}]{Eichler:1989}%
  \BibitemOpen
  \bibfield  {author} {\bibinfo {author} {\bibfnamefont {D.}~\bibnamefont
  {Eichler}}, \bibinfo {author} {\bibfnamefont {M.}~\bibnamefont {Livio}},
  \bibinfo {author} {\bibfnamefont {T.}~\bibnamefont {Piran}}, \ and\ \bibinfo
  {author} {\bibfnamefont {D.~N.}\ \bibnamefont {Schramm}},\ }\href {\doibase
  10.1038/340126a0} {\bibfield  {journal} {\bibinfo  {journal} {Nature}\
  }\textbf {\bibinfo {volume} {340}},\ \bibinfo {pages} {126} (\bibinfo {year}
  {1989})}\BibitemShut {NoStop}%
\bibitem [{\citenamefont {Narayan}\ \emph {et~al.}(1992)\citenamefont
  {Narayan}, \citenamefont {Paczynski},\ and\ \citenamefont
  {Piran}}]{Narayan:1992iy}%
  \BibitemOpen
  \bibfield  {author} {\bibinfo {author} {\bibfnamefont {R.}~\bibnamefont
  {Narayan}}, \bibinfo {author} {\bibfnamefont {B.}~\bibnamefont {Paczynski}},
  \ and\ \bibinfo {author} {\bibfnamefont {T.}~\bibnamefont {Piran}},\ }\href
  {\doibase 10.1086/186493} {\bibfield  {journal} {\bibinfo  {journal}
  {Astrophys. J. Lett.}\ }\textbf {\bibinfo {volume} {395}},\ \bibinfo {pages}
  {L83} (\bibinfo {year} {1992})},\ \Eprint
  {http://arxiv.org/abs/astro-ph/9204001} {arXiv:astro-ph/9204001} \BibitemShut
  {NoStop}%
\bibitem [{\citenamefont {Sadeh}\ and\ \citenamefont
  {Waxman}(2025)}]{Sadeh:2024ywm}%
  \BibitemOpen
  \bibfield  {author} {\bibinfo {author} {\bibfnamefont {G.}~\bibnamefont
  {Sadeh}}\ and\ \bibinfo {author} {\bibfnamefont {E.}~\bibnamefont {Waxman}},\
  }\href {\doibase 10.3847/1538-4357/ade150} {\bibfield  {journal} {\bibinfo
  {journal} {Astrophys. J.}\ }\textbf {\bibinfo {volume} {987}},\ \bibinfo
  {pages} {178} (\bibinfo {year} {2025})},\ \Eprint
  {http://arxiv.org/abs/2410.02166} {arXiv:2410.02166 [astro-ph.HE]}
  \BibitemShut {NoStop}%
\bibitem [{\citenamefont {Metzger}\ \emph {et~al.}(2011)\citenamefont
  {Metzger}, \citenamefont {Giannios}, \citenamefont {Thompson}, \citenamefont
  {Bucciantini},\ and\ \citenamefont {Quataert}}]{Metzger:2010pp}%
  \BibitemOpen
  \bibfield  {author} {\bibinfo {author} {\bibfnamefont {B.~D.}\ \bibnamefont
  {Metzger}}, \bibinfo {author} {\bibfnamefont {D.}~\bibnamefont {Giannios}},
  \bibinfo {author} {\bibfnamefont {T.~A.}\ \bibnamefont {Thompson}}, \bibinfo
  {author} {\bibfnamefont {N.}~\bibnamefont {Bucciantini}}, \ and\ \bibinfo
  {author} {\bibfnamefont {E.}~\bibnamefont {Quataert}},\ }\href {\doibase
  10.1111/j.1365-2966.2011.18280.x} {\bibfield  {journal} {\bibinfo  {journal}
  {Mon. Not. Roy. Astron. Soc.}\ }\textbf {\bibinfo {volume} {413}},\ \bibinfo
  {pages} {2031} (\bibinfo {year} {2011})},\ \Eprint
  {http://arxiv.org/abs/1012.0001} {arXiv:1012.0001 [astro-ph.HE]} \BibitemShut
  {NoStop}%
\bibitem [{\citenamefont {Metzger}\ \emph {et~al.}(2018)\citenamefont
  {Metzger}, \citenamefont {Thompson},\ and\ \citenamefont
  {Quataert}}]{Metzger:2018qfl}%
  \BibitemOpen
  \bibfield  {author} {\bibinfo {author} {\bibfnamefont {B.~D.}\ \bibnamefont
  {Metzger}}, \bibinfo {author} {\bibfnamefont {T.~A.}\ \bibnamefont
  {Thompson}}, \ and\ \bibinfo {author} {\bibfnamefont {E.}~\bibnamefont
  {Quataert}},\ }\href {\doibase 10.3847/1538-4357/aab095} {\bibfield
  {journal} {\bibinfo  {journal} {Astrophys. J.}\ }\textbf {\bibinfo {volume}
  {856}},\ \bibinfo {pages} {101} (\bibinfo {year} {2018})},\ \Eprint
  {http://arxiv.org/abs/1801.04286} {arXiv:1801.04286 [astro-ph.HE]}
  \BibitemShut {NoStop}%
\bibitem [{\citenamefont {Margalit}\ and\ \citenamefont
  {Metzger}(2017)}]{Margalit:2017dij}%
  \BibitemOpen
  \bibfield  {author} {\bibinfo {author} {\bibfnamefont {B.}~\bibnamefont
  {Margalit}}\ and\ \bibinfo {author} {\bibfnamefont {B.~D.}\ \bibnamefont
  {Metzger}},\ }\href {\doibase 10.3847/2041-8213/aa991c} {\bibfield  {journal}
  {\bibinfo  {journal} {Astrophys. J. Lett.}\ }\textbf {\bibinfo {volume}
  {850}},\ \bibinfo {pages} {L19} (\bibinfo {year} {2017})},\ \Eprint
  {http://arxiv.org/abs/1710.05938} {arXiv:1710.05938 [astro-ph.HE]}
  \BibitemShut {NoStop}%
\bibitem [{\citenamefont {Shibata}\ \emph {et~al.}(2017)\citenamefont
  {Shibata}, \citenamefont {Fujibayashi}, \citenamefont {Hotokezaka},
  \citenamefont {Kiuchi}, \citenamefont {Kyutoku}, \citenamefont {Sekiguchi},\
  and\ \citenamefont {Tanaka}}]{Shibata:2017xdx}%
  \BibitemOpen
  \bibfield  {author} {\bibinfo {author} {\bibfnamefont {M.}~\bibnamefont
  {Shibata}}, \bibinfo {author} {\bibfnamefont {S.}~\bibnamefont
  {Fujibayashi}}, \bibinfo {author} {\bibfnamefont {K.}~\bibnamefont
  {Hotokezaka}}, \bibinfo {author} {\bibfnamefont {K.}~\bibnamefont {Kiuchi}},
  \bibinfo {author} {\bibfnamefont {K.}~\bibnamefont {Kyutoku}}, \bibinfo
  {author} {\bibfnamefont {Y.}~\bibnamefont {Sekiguchi}}, \ and\ \bibinfo
  {author} {\bibfnamefont {M.}~\bibnamefont {Tanaka}},\ }\href {\doibase
  10.1103/PhysRevD.96.123012} {\bibfield  {journal} {\bibinfo  {journal} {Phys.
  Rev. D}\ }\textbf {\bibinfo {volume} {96}},\ \bibinfo {pages} {123012}
  (\bibinfo {year} {2017})},\ \Eprint {http://arxiv.org/abs/1710.07579}
  {arXiv:1710.07579 [astro-ph.HE]} \BibitemShut {NoStop}%
\bibitem [{\citenamefont {Rezzolla}\ \emph {et~al.}(2018)\citenamefont
  {Rezzolla}, \citenamefont {Most},\ and\ \citenamefont
  {Weih}}]{Rezzolla:2017aly}%
  \BibitemOpen
  \bibfield  {author} {\bibinfo {author} {\bibfnamefont {L.}~\bibnamefont
  {Rezzolla}}, \bibinfo {author} {\bibfnamefont {E.~R.}\ \bibnamefont {Most}},
  \ and\ \bibinfo {author} {\bibfnamefont {L.~R.}\ \bibnamefont {Weih}},\
  }\href {\doibase 10.3847/2041-8213/aaa401} {\bibfield  {journal} {\bibinfo
  {journal} {Astrophys. J. Lett.}\ }\textbf {\bibinfo {volume} {852}},\
  \bibinfo {pages} {L25} (\bibinfo {year} {2018})},\ \Eprint
  {http://arxiv.org/abs/1711.00314} {arXiv:1711.00314 [astro-ph.HE]}
  \BibitemShut {NoStop}%
\bibitem [{\citenamefont {Nakar}(2007)}]{Nakar:2007yr}%
  \BibitemOpen
  \bibfield  {author} {\bibinfo {author} {\bibfnamefont {E.}~\bibnamefont
  {Nakar}},\ }\href {\doibase 10.1016/j.physrep.2007.02.005} {\bibfield
  {journal} {\bibinfo  {journal} {Phys. Rept.}\ }\textbf {\bibinfo {volume}
  {442}},\ \bibinfo {pages} {166} (\bibinfo {year} {2007})},\ \Eprint
  {http://arxiv.org/abs/astro-ph/0701748} {arXiv:astro-ph/0701748} \BibitemShut
  {NoStop}%
\bibitem [{\citenamefont {Berger}(2014)}]{Berger:2013jza}%
  \BibitemOpen
  \bibfield  {author} {\bibinfo {author} {\bibfnamefont {E.}~\bibnamefont
  {Berger}},\ }\href {\doibase 10.1146/annurev-astro-081913-035926} {\bibfield
  {journal} {\bibinfo  {journal} {Ann. Rev. Astron. Astrophys.}\ }\textbf
  {\bibinfo {volume} {52}},\ \bibinfo {pages} {43} (\bibinfo {year} {2014})},\
  \Eprint {http://arxiv.org/abs/1311.2603} {arXiv:1311.2603 [astro-ph.HE]}
  \BibitemShut {NoStop}%
\bibitem [{\citenamefont {Blandford}\ and\ \citenamefont
  {Znajek}(1977)}]{Blandford:1977}%
  \BibitemOpen
  \bibfield  {author} {\bibinfo {author} {\bibfnamefont {R.~D.}\ \bibnamefont
  {Blandford}}\ and\ \bibinfo {author} {\bibfnamefont {R.~L.}\ \bibnamefont
  {Znajek}},\ }\href {\doibase 10.1093/mnras/179.3.433} {\bibfield  {journal}
  {\bibinfo  {journal} {Mon. Not. Roy. Astron. Soc.}\ }\textbf {\bibinfo
  {volume} {179}},\ \bibinfo {pages} {433} (\bibinfo {year}
  {1977})}\BibitemShut {NoStop}%
\bibitem [{\citenamefont {Fern\'andez}\ \emph {et~al.}(2019)\citenamefont
  {Fern\'andez}, \citenamefont {Tchekhovskoy}, \citenamefont {Quataert},
  \citenamefont {Foucart},\ and\ \citenamefont {Kasen}}]{Fernandez:2018kax}%
  \BibitemOpen
  \bibfield  {author} {\bibinfo {author} {\bibfnamefont {R.}~\bibnamefont
  {Fern\'andez}}, \bibinfo {author} {\bibfnamefont {A.}~\bibnamefont
  {Tchekhovskoy}}, \bibinfo {author} {\bibfnamefont {E.}~\bibnamefont
  {Quataert}}, \bibinfo {author} {\bibfnamefont {F.}~\bibnamefont {Foucart}}, \
  and\ \bibinfo {author} {\bibfnamefont {D.}~\bibnamefont {Kasen}},\ }\href
  {\doibase 10.1093/mnras/sty2932} {\bibfield  {journal} {\bibinfo  {journal}
  {Mon. Not. Roy. Astron. Soc.}\ }\textbf {\bibinfo {volume} {482}},\ \bibinfo
  {pages} {3373} (\bibinfo {year} {2019})},\ \Eprint
  {http://arxiv.org/abs/1808.00461} {arXiv:1808.00461 [astro-ph.HE]}
  \BibitemShut {NoStop}%
\bibitem [{\citenamefont {Christie}\ \emph {et~al.}(2019)\citenamefont
  {Christie}, \citenamefont {Lalakos}, \citenamefont {Tchekhovskoy},
  \citenamefont {Fern\'andez}, \citenamefont {Foucart}, \citenamefont
  {Quataert},\ and\ \citenamefont {Kasen}}]{Christie:2019lim}%
  \BibitemOpen
  \bibfield  {author} {\bibinfo {author} {\bibfnamefont {I.~M.}\ \bibnamefont
  {Christie}}, \bibinfo {author} {\bibfnamefont {A.}~\bibnamefont {Lalakos}},
  \bibinfo {author} {\bibfnamefont {A.}~\bibnamefont {Tchekhovskoy}}, \bibinfo
  {author} {\bibfnamefont {R.}~\bibnamefont {Fern\'andez}}, \bibinfo {author}
  {\bibfnamefont {F.}~\bibnamefont {Foucart}}, \bibinfo {author} {\bibfnamefont
  {E.}~\bibnamefont {Quataert}}, \ and\ \bibinfo {author} {\bibfnamefont
  {D.}~\bibnamefont {Kasen}},\ }\href {\doibase 10.1093/mnras/stz2552}
  {\bibfield  {journal} {\bibinfo  {journal} {Mon. Not. Roy. Astron. Soc.}\
  }\textbf {\bibinfo {volume} {490}},\ \bibinfo {pages} {4811} (\bibinfo {year}
  {2019})},\ \Eprint {http://arxiv.org/abs/1907.02079} {arXiv:1907.02079
  [astro-ph.HE]} \BibitemShut {NoStop}%
\bibitem [{\citenamefont {Gottlieb}\ \emph
  {et~al.}(2023{\natexlab{a}})\citenamefont {Gottlieb} \emph
  {et~al.}}]{Gottlieb:2023est}%
  \BibitemOpen
  \bibfield  {author} {\bibinfo {author} {\bibfnamefont {O.}~\bibnamefont
  {Gottlieb}} \emph {et~al.},\ }\href {\doibase 10.3847/2041-8213/aceeff}
  {\bibfield  {journal} {\bibinfo  {journal} {Astrophys. J. Lett.}\ }\textbf
  {\bibinfo {volume} {954}},\ \bibinfo {pages} {L21} (\bibinfo {year}
  {2023}{\natexlab{a}})},\ \Eprint {http://arxiv.org/abs/2306.14947}
  {arXiv:2306.14947 [astro-ph.HE]} \BibitemShut {NoStop}%
\bibitem [{\citenamefont {Gottlieb}\ \emph
  {et~al.}(2023{\natexlab{b}})\citenamefont {Gottlieb}, \citenamefont
  {Metzger}, \citenamefont {Quataert}, \citenamefont {Issa}, \citenamefont
  {Martineau}, \citenamefont {Foucart}, \citenamefont {Duez}, \citenamefont
  {Kidder}, \citenamefont {Pfeiffer},\ and\ \citenamefont
  {Scheel}}]{Gottlieb:2023sja}%
  \BibitemOpen
  \bibfield  {author} {\bibinfo {author} {\bibfnamefont {O.}~\bibnamefont
  {Gottlieb}}, \bibinfo {author} {\bibfnamefont {B.~D.}\ \bibnamefont
  {Metzger}}, \bibinfo {author} {\bibfnamefont {E.}~\bibnamefont {Quataert}},
  \bibinfo {author} {\bibfnamefont {D.}~\bibnamefont {Issa}}, \bibinfo {author}
  {\bibfnamefont {T.}~\bibnamefont {Martineau}}, \bibinfo {author}
  {\bibfnamefont {F.}~\bibnamefont {Foucart}}, \bibinfo {author} {\bibfnamefont
  {M.~D.}\ \bibnamefont {Duez}}, \bibinfo {author} {\bibfnamefont {L.~E.}\
  \bibnamefont {Kidder}}, \bibinfo {author} {\bibfnamefont {H.~P.}\
  \bibnamefont {Pfeiffer}}, \ and\ \bibinfo {author} {\bibfnamefont {M.~A.}\
  \bibnamefont {Scheel}},\ }\href {\doibase 10.3847/2041-8213/ad096e}
  {\bibfield  {journal} {\bibinfo  {journal} {Astrophys. J. Lett.}\ }\textbf
  {\bibinfo {volume} {958}},\ \bibinfo {pages} {L33} (\bibinfo {year}
  {2023}{\natexlab{b}})},\ \Eprint {http://arxiv.org/abs/2309.00038}
  {arXiv:2309.00038 [astro-ph.HE]} \BibitemShut {NoStop}%
\bibitem [{\citenamefont {Gottlieb}\ \emph {et~al.}(2025)\citenamefont
  {Gottlieb}, \citenamefont {Metzger}, \citenamefont {Foucart},\ and\
  \citenamefont {Ramirez-Ruiz}}]{Gottlieb:2024mwu}%
  \BibitemOpen
  \bibfield  {author} {\bibinfo {author} {\bibfnamefont {O.}~\bibnamefont
  {Gottlieb}}, \bibinfo {author} {\bibfnamefont {B.~D.}\ \bibnamefont
  {Metzger}}, \bibinfo {author} {\bibfnamefont {F.}~\bibnamefont {Foucart}}, \
  and\ \bibinfo {author} {\bibfnamefont {E.}~\bibnamefont {Ramirez-Ruiz}},\
  }\href {\doibase 10.3847/1538-4357/adc577} {\bibfield  {journal} {\bibinfo
  {journal} {Astrophys. J.}\ }\textbf {\bibinfo {volume} {984}},\ \bibinfo
  {pages} {77} (\bibinfo {year} {2025})},\ \Eprint
  {http://arxiv.org/abs/2411.13657} {arXiv:2411.13657 [astro-ph.HE]}
  \BibitemShut {NoStop}%
\bibitem [{\citenamefont {Rainho}\ \emph {et~al.}(2026)\citenamefont {Rainho},
  \citenamefont {Bamber}, \citenamefont {Guerra}, \citenamefont
  {Miravet-Ten{\'e}s}, \citenamefont {Ruiz}, \citenamefont {Tsokaros},\ and\
  \citenamefont {Shapiro}}]{Rainho:2025ykl}%
  \BibitemOpen
  \bibfield  {author} {\bibinfo {author} {\bibfnamefont {I.}~\bibnamefont
  {Rainho}}, \bibinfo {author} {\bibfnamefont {J.}~\bibnamefont {Bamber}},
  \bibinfo {author} {\bibfnamefont {D.}~\bibnamefont {Guerra}}, \bibinfo
  {author} {\bibfnamefont {M.}~\bibnamefont {Miravet-Ten{\'e}s}}, \bibinfo
  {author} {\bibfnamefont {M.}~\bibnamefont {Ruiz}}, \bibinfo {author}
  {\bibfnamefont {A.}~\bibnamefont {Tsokaros}}, \ and\ \bibinfo {author}
  {\bibfnamefont {S.~L.}\ \bibnamefont {Shapiro}},\ }\href {\doibase
  10.1103/vbc4-2mrk} {\bibfield  {journal} {\bibinfo  {journal} {Phys. Rev. D}\
  }\textbf {\bibinfo {volume} {114}},\ \bibinfo {pages} {083011} (\bibinfo
  {year} {2026})},\ \Eprint {http://arxiv.org/abs/2510.17511} {arXiv:2510.17511
  [astro-ph.HE]} \BibitemShut {NoStop}%
\bibitem [{Note1()}]{Note1}%
  \BibitemOpen
  \bibinfo {note} {Although Ref.~\cite {Rainho:2025ykl} and related works
  initialized the magnetic field during the inspiral phase, the strong Poynting
  flux is launched only if they initialized the stellar-scale field strength of
  $\gtrsim 3.5\times 10^{16}~{\protect \rm G}$, which can not be justified by
  the Kelvin-Helmholtz instability-driven kinematic dynamo. Their weakly
  magnetized models with initial magnetic field strengths of $6.4$--$9.5\times
  10^{15}~{\protect \rm G}$ could not reproduce the strong Poynting flux. Note
  that their field strength $B_{\protect \rm max}$ seems to absorb a
  $1/\protect \sqrt {4\pi }$ factor. Therefore, we correct the field strength
  mentioned above}\BibitemShut {NoStop}%
\bibitem [{\citenamefont {Shibata}\ \emph {et~al.}(2024)\citenamefont
  {Shibata}, \citenamefont {Fujibayashi}, \citenamefont {Lam}, \citenamefont
  {Ioka},\ and\ \citenamefont {Sekiguchi}}]{Shibata:2023tho}%
  \BibitemOpen
  \bibfield  {author} {\bibinfo {author} {\bibfnamefont {M.}~\bibnamefont
  {Shibata}}, \bibinfo {author} {\bibfnamefont {S.}~\bibnamefont
  {Fujibayashi}}, \bibinfo {author} {\bibfnamefont {A.~T.-L.}\ \bibnamefont
  {Lam}}, \bibinfo {author} {\bibfnamefont {K.}~\bibnamefont {Ioka}}, \ and\
  \bibinfo {author} {\bibfnamefont {Y.}~\bibnamefont {Sekiguchi}},\ }\href
  {\doibase 10.1103/PhysRevD.109.043051} {\bibfield  {journal} {\bibinfo
  {journal} {Phys. Rev. D}\ }\textbf {\bibinfo {volume} {109}},\ \bibinfo
  {pages} {043051} (\bibinfo {year} {2024})},\ \Eprint
  {http://arxiv.org/abs/2309.12086} {arXiv:2309.12086 [astro-ph.HE]}
  \BibitemShut {NoStop}%
\bibitem [{\citenamefont {{Rasio}}\ and\ \citenamefont
  {{Shapiro}}(1999)}]{Rasio:1999}%
  \BibitemOpen
  \bibfield  {author} {\bibinfo {author} {\bibfnamefont {F.~A.}\ \bibnamefont
  {{Rasio}}}\ and\ \bibinfo {author} {\bibfnamefont {S.~L.}\ \bibnamefont
  {{Shapiro}}},\ }\href {\doibase 10.1088/0264-9381/16/6/201} {\bibfield
  {journal} {\bibinfo  {journal} {Classical and Quantum Gravity}\ }\textbf
  {\bibinfo {volume} {16}},\ \bibinfo {pages} {R1} (\bibinfo {year} {1999})},\
  \Eprint {http://arxiv.org/abs/gr-qc/9902019} {arXiv:gr-qc/9902019 [gr-qc]}
  \BibitemShut {NoStop}%
\bibitem [{\citenamefont {Balbus}\ and\ \citenamefont
  {Hawley}(1991)}]{Balbus-Hawley:1991}%
  \BibitemOpen
  \bibfield  {author} {\bibinfo {author} {\bibfnamefont {S.~A.}\ \bibnamefont
  {Balbus}}\ and\ \bibinfo {author} {\bibfnamefont {J.~F.}\ \bibnamefont
  {Hawley}},\ }\href {\doibase 10.1086/170270} {\bibfield  {journal} {\bibinfo
  {journal} {Astrophys. J.}\ }\textbf {\bibinfo {volume} {376}},\ \bibinfo
  {pages} {214} (\bibinfo {year} {1991})}\BibitemShut {NoStop}%
\bibitem [{\citenamefont {Guilet}\ \emph {et~al.}(2017)\citenamefont {Guilet},
  \citenamefont {Bauswein}, \citenamefont {Just},\ and\ \citenamefont
  {Janka}}]{Guilet:2016sqd}%
  \BibitemOpen
  \bibfield  {author} {\bibinfo {author} {\bibfnamefont {J.}~\bibnamefont
  {Guilet}}, \bibinfo {author} {\bibfnamefont {A.}~\bibnamefont {Bauswein}},
  \bibinfo {author} {\bibfnamefont {O.}~\bibnamefont {Just}}, \ and\ \bibinfo
  {author} {\bibfnamefont {H.-T.}\ \bibnamefont {Janka}},\ }\href {\doibase
  10.1093/mnras/stx1739} {\bibfield  {journal} {\bibinfo  {journal} {Mon. Not.
  Roy. Astron. Soc.}\ }\textbf {\bibinfo {volume} {471}},\ \bibinfo {pages}
  {1879} (\bibinfo {year} {2017})},\ \Eprint {http://arxiv.org/abs/1610.08532}
  {arXiv:1610.08532 [astro-ph.HE]} \BibitemShut {NoStop}%
\bibitem [{\citenamefont {Kiuchi}\ \emph {et~al.}(2024)\citenamefont {Kiuchi},
  \citenamefont {Reboul-Salze}, \citenamefont {Shibata},\ and\ \citenamefont
  {Sekiguchi}}]{Kiuchi:2023obe}%
  \BibitemOpen
  \bibfield  {author} {\bibinfo {author} {\bibfnamefont {K.}~\bibnamefont
  {Kiuchi}}, \bibinfo {author} {\bibfnamefont {A.}~\bibnamefont
  {Reboul-Salze}}, \bibinfo {author} {\bibfnamefont {M.}~\bibnamefont
  {Shibata}}, \ and\ \bibinfo {author} {\bibfnamefont {Y.}~\bibnamefont
  {Sekiguchi}},\ }\href {\doibase 10.1038/s41550-024-02194-y} {\bibfield
  {journal} {\bibinfo  {journal} {Nature Astron.}\ }\textbf {\bibinfo {volume}
  {8}},\ \bibinfo {pages} {298} (\bibinfo {year} {2024})},\ \Eprint
  {http://arxiv.org/abs/2306.15721} {arXiv:2306.15721 [astro-ph.HE]}
  \BibitemShut {NoStop}%
\bibitem [{\citenamefont {Kiuchi}\ \emph
  {et~al.}(2026{\natexlab{a}})\citenamefont {Kiuchi}, \citenamefont
  {Reboul-Salze}, \citenamefont {Sekiguchi},\ and\ \citenamefont
  {Shibata}}]{Kiuchi:2026pgb}%
  \BibitemOpen
  \bibfield  {author} {\bibinfo {author} {\bibfnamefont {K.}~\bibnamefont
  {Kiuchi}}, \bibinfo {author} {\bibfnamefont {A.}~\bibnamefont
  {Reboul-Salze}}, \bibinfo {author} {\bibfnamefont {Y.}~\bibnamefont
  {Sekiguchi}}, \ and\ \bibinfo {author} {\bibfnamefont {M.}~\bibnamefont
  {Shibata}},\ }\href@noop {} {\  (\bibinfo {year} {2026}{\natexlab{a}})},\
  \Eprint {http://arxiv.org/abs/2606.11299, PRL in press} {arXiv:2606.11299,
  PRL in press [astro-ph.HE]} \BibitemShut {NoStop}%
\bibitem [{\citenamefont {Brandenburg}\ and\ \citenamefont
  {Subramanian}(2005)}]{Brandenburg:2004jv}%
  \BibitemOpen
  \bibfield  {author} {\bibinfo {author} {\bibfnamefont {A.}~\bibnamefont
  {Brandenburg}}\ and\ \bibinfo {author} {\bibfnamefont {K.}~\bibnamefont
  {Subramanian}},\ }\href {\doibase 10.1016/j.physrep.2005.06.005} {\bibfield
  {journal} {\bibinfo  {journal} {Phys. Rept.}\ }\textbf {\bibinfo {volume}
  {417}},\ \bibinfo {pages} {1} (\bibinfo {year} {2005})},\ \Eprint
  {http://arxiv.org/abs/astro-ph/0405052} {arXiv:astro-ph/0405052} \BibitemShut
  {NoStop}%
\bibitem [{\citenamefont {{Reboul-Salze}}\ \emph {et~al.}(2021)\citenamefont
  {{Reboul-Salze}}, \citenamefont {{Guilet}}, \citenamefont {{Raynaud}},\ and\
  \citenamefont {{Bugli}}}]{Reboul-Salze:2021}%
  \BibitemOpen
  \bibfield  {author} {\bibinfo {author} {\bibfnamefont {A.}~\bibnamefont
  {{Reboul-Salze}}}, \bibinfo {author} {\bibfnamefont {J.}~\bibnamefont
  {{Guilet}}}, \bibinfo {author} {\bibfnamefont {R.}~\bibnamefont {{Raynaud}}},
  \ and\ \bibinfo {author} {\bibfnamefont {M.}~\bibnamefont {{Bugli}}},\
  }\href@noop {} {\bibfield  {journal} {\bibinfo  {journal} {arXiv e-prints}\
  ,\ \bibinfo {eid} {arXiv:2111.02148}} (\bibinfo {year} {2021})},\ \Eprint
  {http://arxiv.org/abs/2111.02148} {arXiv:2111.02148 [astro-ph.HE]}
  \BibitemShut {NoStop}%
\bibitem [{\citenamefont {Kiuchi}\ \emph
  {et~al.}(2026{\natexlab{b}})\citenamefont {Kiuchi}, \citenamefont
  {Fujibayashi}, \citenamefont {Hayashi}, \citenamefont {Kawaguchi},
  \citenamefont {Pognan}, \citenamefont {Reboul-Salze}, \citenamefont
  {Sekiguchi}, \citenamefont {Shibata},\ and\ \citenamefont
  {Wanajo}}]{Kiuchi:2026thl}%
  \BibitemOpen
  \bibfield  {author} {\bibinfo {author} {\bibfnamefont {K.}~\bibnamefont
  {Kiuchi}}, \bibinfo {author} {\bibfnamefont {S.}~\bibnamefont {Fujibayashi}},
  \bibinfo {author} {\bibfnamefont {K.}~\bibnamefont {Hayashi}}, \bibinfo
  {author} {\bibfnamefont {K.}~\bibnamefont {Kawaguchi}}, \bibinfo {author}
  {\bibfnamefont {Q.}~\bibnamefont {Pognan}}, \bibinfo {author} {\bibfnamefont
  {A.}~\bibnamefont {Reboul-Salze}}, \bibinfo {author} {\bibfnamefont
  {Y.}~\bibnamefont {Sekiguchi}}, \bibinfo {author} {\bibfnamefont
  {M.}~\bibnamefont {Shibata}}, \ and\ \bibinfo {author} {\bibfnamefont
  {S.}~\bibnamefont {Wanajo}},\ }\href@noop {} {\  (\bibinfo {year}
  {2026}{\natexlab{b}})},\ \Eprint {http://arxiv.org/abs/2608.27555}
  {arXiv:2608.27555 [astro-ph.HE]} \BibitemShut {NoStop}%
\bibitem [{\citenamefont {Kiuchi}\ \emph {et~al.}(2023)\citenamefont {Kiuchi},
  \citenamefont {Fujibayashi}, \citenamefont {Hayashi}, \citenamefont
  {Kyutoku}, \citenamefont {Sekiguchi},\ and\ \citenamefont
  {Shibata}}]{Kiuchi:2022nin}%
  \BibitemOpen
  \bibfield  {author} {\bibinfo {author} {\bibfnamefont {K.}~\bibnamefont
  {Kiuchi}}, \bibinfo {author} {\bibfnamefont {S.}~\bibnamefont {Fujibayashi}},
  \bibinfo {author} {\bibfnamefont {K.}~\bibnamefont {Hayashi}}, \bibinfo
  {author} {\bibfnamefont {K.}~\bibnamefont {Kyutoku}}, \bibinfo {author}
  {\bibfnamefont {Y.}~\bibnamefont {Sekiguchi}}, \ and\ \bibinfo {author}
  {\bibfnamefont {M.}~\bibnamefont {Shibata}},\ }\href {\doibase
  10.1103/PhysRevLett.131.011401} {\bibfield  {journal} {\bibinfo  {journal}
  {Phys. Rev. Lett.}\ }\textbf {\bibinfo {volume} {131}},\ \bibinfo {pages}
  {011401} (\bibinfo {year} {2023})},\ \Eprint
  {http://arxiv.org/abs/2211.07637} {arXiv:2211.07637 [astro-ph.HE]}
  \BibitemShut {NoStop}%
\bibitem [{\citenamefont {Kiuchi}\ \emph {et~al.}(2022)\citenamefont {Kiuchi},
  \citenamefont {Held}, \citenamefont {Sekiguchi},\ and\ \citenamefont
  {Shibata}}]{Kiuchi:2022}%
  \BibitemOpen
  \bibfield  {author} {\bibinfo {author} {\bibfnamefont {K.}~\bibnamefont
  {Kiuchi}}, \bibinfo {author} {\bibfnamefont {L.~E.}\ \bibnamefont {Held}},
  \bibinfo {author} {\bibfnamefont {Y.}~\bibnamefont {Sekiguchi}}, \ and\
  \bibinfo {author} {\bibfnamefont {M.}~\bibnamefont {Shibata}},\ }\href
  {\doibase 10.1103/PhysRevD.106.124041} {\bibfield  {journal} {\bibinfo
  {journal} {Phys. Rev. D}\ }\textbf {\bibinfo {volume} {106}},\ \bibinfo
  {pages} {124041} (\bibinfo {year} {2022})},\ \Eprint
  {http://arxiv.org/abs/2205.04487} {arXiv:2205.04487 [astro-ph.HE]}
  \BibitemShut {NoStop}%
\bibitem [{\citenamefont {Kiuchi}\ \emph {et~al.}(2012)\citenamefont {Kiuchi},
  \citenamefont {Kyutoku},\ and\ \citenamefont {Shibata}}]{Kiuchi:2012qv}%
  \BibitemOpen
  \bibfield  {author} {\bibinfo {author} {\bibfnamefont {K.}~\bibnamefont
  {Kiuchi}}, \bibinfo {author} {\bibfnamefont {K.}~\bibnamefont {Kyutoku}}, \
  and\ \bibinfo {author} {\bibfnamefont {M.}~\bibnamefont {Shibata}},\ }\href
  {\doibase 10.1103/PhysRevD.86.064008} {\bibfield  {journal} {\bibinfo
  {journal} {Phys. Rev. D}\ }\textbf {\bibinfo {volume} {86}},\ \bibinfo
  {pages} {064008} (\bibinfo {year} {2012})},\ \Eprint
  {http://arxiv.org/abs/1207.6444} {arXiv:1207.6444 [astro-ph.HE]} \BibitemShut
  {NoStop}%
\bibitem [{\citenamefont {Steiner}\ \emph {et~al.}(2013)\citenamefont
  {Steiner}, \citenamefont {Hempel},\ and\ \citenamefont
  {Fischer}}]{Steiner:2012rk}%
  \BibitemOpen
  \bibfield  {author} {\bibinfo {author} {\bibfnamefont {A.~W.}\ \bibnamefont
  {Steiner}}, \bibinfo {author} {\bibfnamefont {M.}~\bibnamefont {Hempel}}, \
  and\ \bibinfo {author} {\bibfnamefont {T.}~\bibnamefont {Fischer}},\ }\href
  {\doibase 10.1088/0004-637X/774/1/17} {\bibfield  {journal} {\bibinfo
  {journal} {Astrophys. J.}\ }\textbf {\bibinfo {volume} {774}},\ \bibinfo
  {pages} {17} (\bibinfo {year} {2013})},\ \Eprint
  {http://arxiv.org/abs/1207.2184} {arXiv:1207.2184 [astro-ph.SR]} \BibitemShut
  {NoStop}%
\bibitem [{\citenamefont {Sekiguchi}\ \emph {et~al.}(2015)\citenamefont
  {Sekiguchi}, \citenamefont {Kiuchi}, \citenamefont {Kyutoku},\ and\
  \citenamefont {Shibata}}]{Sekiguchi:2015dma}%
  \BibitemOpen
  \bibfield  {author} {\bibinfo {author} {\bibfnamefont {Y.}~\bibnamefont
  {Sekiguchi}}, \bibinfo {author} {\bibfnamefont {K.}~\bibnamefont {Kiuchi}},
  \bibinfo {author} {\bibfnamefont {K.}~\bibnamefont {Kyutoku}}, \ and\
  \bibinfo {author} {\bibfnamefont {M.}~\bibnamefont {Shibata}},\ }\href
  {\doibase 10.1103/PhysRevD.91.064059} {\bibfield  {journal} {\bibinfo
  {journal} {Phys. Rev. D}\ }\textbf {\bibinfo {volume} {91}},\ \bibinfo
  {pages} {064059} (\bibinfo {year} {2015})},\ \Eprint
  {http://arxiv.org/abs/1502.06660} {arXiv:1502.06660 [astro-ph.HE]}
  \BibitemShut {NoStop}%
\bibitem [{\citenamefont {Fujibayashi}\ \emph {et~al.}(2023)\citenamefont
  {Fujibayashi}, \citenamefont {Kiuchi}, \citenamefont {Wanajo}, \citenamefont
  {Kyutoku}, \citenamefont {Sekiguchi},\ and\ \citenamefont
  {Shibata}}]{Fujibayashi:2022ftg}%
  \BibitemOpen
  \bibfield  {author} {\bibinfo {author} {\bibfnamefont {S.}~\bibnamefont
  {Fujibayashi}}, \bibinfo {author} {\bibfnamefont {K.}~\bibnamefont {Kiuchi}},
  \bibinfo {author} {\bibfnamefont {S.}~\bibnamefont {Wanajo}}, \bibinfo
  {author} {\bibfnamefont {K.}~\bibnamefont {Kyutoku}}, \bibinfo {author}
  {\bibfnamefont {Y.}~\bibnamefont {Sekiguchi}}, \ and\ \bibinfo {author}
  {\bibfnamefont {M.}~\bibnamefont {Shibata}},\ }\href {\doibase
  10.3847/1538-4357/ac9ce0} {\bibfield  {journal} {\bibinfo  {journal}
  {Astrophys. J.}\ }\textbf {\bibinfo {volume} {942}},\ \bibinfo {pages} {39}
  (\bibinfo {year} {2023})},\ \Eprint {http://arxiv.org/abs/2205.05557}
  {arXiv:2205.05557 [astro-ph.HE]} \BibitemShut {NoStop}%
\bibitem [{\citenamefont {Grandclement}(2010)}]{Grandclement:2009ju}%
  \BibitemOpen
  \bibfield  {author} {\bibinfo {author} {\bibfnamefont {P.}~\bibnamefont
  {Grandclement}},\ }\href {\doibase 10.1016/j.jcp.2010.01.005} {\bibfield
  {journal} {\bibinfo  {journal} {J. Comput. Phys.}\ }\textbf {\bibinfo
  {volume} {229}},\ \bibinfo {pages} {3334} (\bibinfo {year} {2010})},\ \Eprint
  {http://arxiv.org/abs/0909.1228} {arXiv:0909.1228 [gr-qc]} \BibitemShut
  {NoStop}%
\bibitem [{\citenamefont {{Papenfort}}\ \emph {et~al.}(2021)\citenamefont
  {{Papenfort}}, \citenamefont {{Tootle}}, \citenamefont {{Grandcl{\'e}ment}},
  \citenamefont {{Most}},\ and\ \citenamefont {{Rezzolla}}}]{Papenfort:2011}%
  \BibitemOpen
  \bibfield  {author} {\bibinfo {author} {\bibfnamefont {L.~J.}\ \bibnamefont
  {{Papenfort}}}, \bibinfo {author} {\bibfnamefont {S.~D.}\ \bibnamefont
  {{Tootle}}}, \bibinfo {author} {\bibfnamefont {P.}~\bibnamefont
  {{Grandcl{\'e}ment}}}, \bibinfo {author} {\bibfnamefont {E.~R.}\ \bibnamefont
  {{Most}}}, \ and\ \bibinfo {author} {\bibfnamefont {L.}~\bibnamefont
  {{Rezzolla}}},\ }\href {\doibase 10.1103/PhysRevD.104.024057} {\bibfield
  {journal} {\bibinfo  {journal} {\prd}\ }\textbf {\bibinfo {volume} {104}},\
  \bibinfo {eid} {024057} (\bibinfo {year} {2021})},\ \Eprint
  {http://arxiv.org/abs/2103.09911} {arXiv:2103.09911 [gr-qc]} \BibitemShut
  {NoStop}%
\bibitem [{Note2()}]{Note2}%
  \BibitemOpen
  \bibinfo {note} {The grid index runs from $-N-1$ to $N$ in each direction in
  a nested domain.}\BibitemShut {Stop}%
\bibitem [{\citenamefont {Neuweiler}\ \emph {et~al.}(2024)\citenamefont
  {Neuweiler}, \citenamefont {Dietrich}, \citenamefont {Br{\"u}gmann},
  \citenamefont {Giangrandi}, \citenamefont {Kiuchi}, \citenamefont
  {Schianchi}, \citenamefont {M{\"o}sta}, \citenamefont {Shankar},
  \citenamefont {Giacomazzo},\ and\ \citenamefont
  {Shibata}}]{Neuweiler:2024jae}%
  \BibitemOpen
  \bibfield  {author} {\bibinfo {author} {\bibfnamefont {A.}~\bibnamefont
  {Neuweiler}}, \bibinfo {author} {\bibfnamefont {T.}~\bibnamefont {Dietrich}},
  \bibinfo {author} {\bibfnamefont {B.}~\bibnamefont {Br{\"u}gmann}}, \bibinfo
  {author} {\bibfnamefont {E.}~\bibnamefont {Giangrandi}}, \bibinfo {author}
  {\bibfnamefont {K.}~\bibnamefont {Kiuchi}}, \bibinfo {author} {\bibfnamefont
  {F.}~\bibnamefont {Schianchi}}, \bibinfo {author} {\bibfnamefont
  {P.}~\bibnamefont {M{\"o}sta}}, \bibinfo {author} {\bibfnamefont
  {S.}~\bibnamefont {Shankar}}, \bibinfo {author} {\bibfnamefont
  {B.}~\bibnamefont {Giacomazzo}}, \ and\ \bibinfo {author} {\bibfnamefont
  {M.}~\bibnamefont {Shibata}},\ }\href {\doibase 10.1103/PhysRevD.110.084046}
  {\bibfield  {journal} {\bibinfo  {journal} {Phys. Rev. D}\ }\textbf {\bibinfo
  {volume} {110}},\ \bibinfo {pages} {084046} (\bibinfo {year} {2024})},\
  \Eprint {http://arxiv.org/abs/2407.20946} {arXiv:2407.20946 [gr-qc]}
  \BibitemShut {NoStop}%
\bibitem [{\citenamefont {{Kiuchi}}\ \emph {et~al.}(2014)\citenamefont
  {{Kiuchi}}, \citenamefont {{Kyutoku}}, \citenamefont {{Sekiguchi}},
  \citenamefont {{Shibata}},\ and\ \citenamefont {{Wada}}}]{Kiuchi:2014}%
  \BibitemOpen
  \bibfield  {author} {\bibinfo {author} {\bibfnamefont {K.}~\bibnamefont
  {{Kiuchi}}}, \bibinfo {author} {\bibfnamefont {K.}~\bibnamefont {{Kyutoku}}},
  \bibinfo {author} {\bibfnamefont {Y.}~\bibnamefont {{Sekiguchi}}}, \bibinfo
  {author} {\bibfnamefont {M.}~\bibnamefont {{Shibata}}}, \ and\ \bibinfo
  {author} {\bibfnamefont {T.}~\bibnamefont {{Wada}}},\ }\href {\doibase
  10.1103/PhysRevD.90.041502} {\bibfield  {journal} {\bibinfo  {journal}
  {\prd}\ }\textbf {\bibinfo {volume} {90}},\ \bibinfo {eid} {041502} (\bibinfo
  {year} {2014})},\ \Eprint {http://arxiv.org/abs/1407.2660} {arXiv:1407.2660
  [astro-ph.HE]} \BibitemShut {NoStop}%
\bibitem [{\citenamefont {Lorimer}(2008)}]{Lorimer:2008se}%
  \BibitemOpen
  \bibfield  {author} {\bibinfo {author} {\bibfnamefont {D.~R.}\ \bibnamefont
  {Lorimer}},\ }\href {\doibase 10.12942/lrr-2008-8} {\bibfield  {journal}
  {\bibinfo  {journal} {Living Rev. Rel.}\ }\textbf {\bibinfo {volume} {11}},\
  \bibinfo {pages} {8} (\bibinfo {year} {2008})},\ \Eprint
  {http://arxiv.org/abs/0811.0762} {arXiv:0811.0762 [astro-ph]} \BibitemShut
  {NoStop}%
\bibitem [{Note3()}]{Note3}%
  \BibitemOpen
  \bibinfo {note} {We measure the torus mass at $\approx 30~{\protect \rm ms}$
  after the black hole formation (see also the Supplemental
  Material)}\BibitemShut {NoStop}%
\bibitem [{\citenamefont {Christodoulou}(1970)}]{Christodoulou:1970wf}%
  \BibitemOpen
  \bibfield  {author} {\bibinfo {author} {\bibfnamefont {D.}~\bibnamefont
  {Christodoulou}},\ }\href {\doibase 10.1103/PhysRevLett.25.1596} {\bibfield
  {journal} {\bibinfo  {journal} {Phys. Rev. Lett.}\ }\textbf {\bibinfo
  {volume} {25}},\ \bibinfo {pages} {1596} (\bibinfo {year}
  {1970})}\BibitemShut {NoStop}%
\bibitem [{\citenamefont {Aguilera-Miret}\ \emph {et~al.}(2020)\citenamefont
  {Aguilera-Miret}, \citenamefont {Vigan{\`o}}, \citenamefont {Carrasco},
  \citenamefont {Mi{\~n}ano},\ and\ \citenamefont
  {Palenzuela}}]{Aguilera-Miret:2020dhz}%
  \BibitemOpen
  \bibfield  {author} {\bibinfo {author} {\bibfnamefont {R.}~\bibnamefont
  {Aguilera-Miret}}, \bibinfo {author} {\bibfnamefont {D.}~\bibnamefont
  {Vigan{\`o}}}, \bibinfo {author} {\bibfnamefont {F.}~\bibnamefont
  {Carrasco}}, \bibinfo {author} {\bibfnamefont {B.}~\bibnamefont
  {Mi{\~n}ano}}, \ and\ \bibinfo {author} {\bibfnamefont {C.}~\bibnamefont
  {Palenzuela}},\ }\href {\doibase 10.1103/PhysRevD.102.103006} {\bibfield
  {journal} {\bibinfo  {journal} {Phys. Rev. D}\ }\textbf {\bibinfo {volume}
  {102}},\ \bibinfo {pages} {103006} (\bibinfo {year} {2020})},\ \Eprint
  {http://arxiv.org/abs/2009.06669} {arXiv:2009.06669 [gr-qc]} \BibitemShut
  {NoStop}%
\bibitem [{\citenamefont {Aguilera-Miret}\ \emph {et~al.}(2022)\citenamefont
  {Aguilera-Miret}, \citenamefont {Vigan\`o},\ and\ \citenamefont
  {Palenzuela}}]{Aguilera-Miret:2021fre}%
  \BibitemOpen
  \bibfield  {author} {\bibinfo {author} {\bibfnamefont {R.}~\bibnamefont
  {Aguilera-Miret}}, \bibinfo {author} {\bibfnamefont {D.}~\bibnamefont
  {Vigan\`o}}, \ and\ \bibinfo {author} {\bibfnamefont {C.}~\bibnamefont
  {Palenzuela}},\ }\href {\doibase 10.3847/2041-8213/ac50a7} {\bibfield
  {journal} {\bibinfo  {journal} {Astrophys. J. Lett.}\ }\textbf {\bibinfo
  {volume} {926}},\ \bibinfo {pages} {L31} (\bibinfo {year} {2022})},\ \Eprint
  {http://arxiv.org/abs/2112.08406} {arXiv:2112.08406 [gr-qc]} \BibitemShut
  {NoStop}%
\bibitem [{\citenamefont {Aguilera-Miret}\ \emph {et~al.}(2023)\citenamefont
  {Aguilera-Miret}, \citenamefont {Palenzuela}, \citenamefont {Carrasco},\ and\
  \citenamefont {Vigan{\`o}}}]{Aguilera-Miret:2023qih}%
  \BibitemOpen
  \bibfield  {author} {\bibinfo {author} {\bibfnamefont {R.}~\bibnamefont
  {Aguilera-Miret}}, \bibinfo {author} {\bibfnamefont {C.}~\bibnamefont
  {Palenzuela}}, \bibinfo {author} {\bibfnamefont {F.}~\bibnamefont
  {Carrasco}}, \ and\ \bibinfo {author} {\bibfnamefont {D.}~\bibnamefont
  {Vigan{\`o}}},\ }\href {\doibase 10.1103/PhysRevD.108.103001} {\bibfield
  {journal} {\bibinfo  {journal} {Phys. Rev. D}\ }\textbf {\bibinfo {volume}
  {108}},\ \bibinfo {pages} {103001} (\bibinfo {year} {2023})},\ \Eprint
  {http://arxiv.org/abs/2307.04837} {arXiv:2307.04837 [astro-ph.HE]}
  \BibitemShut {NoStop}%
\bibitem [{\citenamefont {Aguilera-Miret}\ \emph {et~al.}(2024)\citenamefont
  {Aguilera-Miret}, \citenamefont {Palenzuela}, \citenamefont {Carrasco},
  \citenamefont {Rosswog},\ and\ \citenamefont
  {Vigan{\`o}}}]{Aguilera-Miret:2024cor}%
  \BibitemOpen
  \bibfield  {author} {\bibinfo {author} {\bibfnamefont {R.}~\bibnamefont
  {Aguilera-Miret}}, \bibinfo {author} {\bibfnamefont {C.}~\bibnamefont
  {Palenzuela}}, \bibinfo {author} {\bibfnamefont {F.}~\bibnamefont
  {Carrasco}}, \bibinfo {author} {\bibfnamefont {S.}~\bibnamefont {Rosswog}}, \
  and\ \bibinfo {author} {\bibfnamefont {D.}~\bibnamefont {Vigan{\`o}}},\
  }\href {\doibase 10.1103/PhysRevD.110.083014} {\bibfield  {journal} {\bibinfo
   {journal} {Phys. Rev. D}\ }\textbf {\bibinfo {volume} {110}},\ \bibinfo
  {pages} {083014} (\bibinfo {year} {2024})},\ \Eprint
  {http://arxiv.org/abs/2407.20335} {arXiv:2407.20335 [astro-ph.HE]}
  \BibitemShut {NoStop}%
\bibitem [{\citenamefont {Aguilera-Miret}\ \emph {et~al.}(2025)\citenamefont
  {Aguilera-Miret}, \citenamefont {Christian}, \citenamefont {Rosswog},\ and\
  \citenamefont {Palenzuela}}]{Aguilera-Miret:2025nts}%
  \BibitemOpen
  \bibfield  {author} {\bibinfo {author} {\bibfnamefont {R.}~\bibnamefont
  {Aguilera-Miret}}, \bibinfo {author} {\bibfnamefont {J.-E.}\ \bibnamefont
  {Christian}}, \bibinfo {author} {\bibfnamefont {S.}~\bibnamefont {Rosswog}},
  \ and\ \bibinfo {author} {\bibfnamefont {C.}~\bibnamefont {Palenzuela}},\
  }\href {\doibase 10.1093/mnras/staf1291} {\bibfield  {journal} {\bibinfo
  {journal} {Mon. Not. Roy. Astron. Soc.}\ }\textbf {\bibinfo {volume} {542}},\
  \bibinfo {pages} {3067} (\bibinfo {year} {2025})},\ \Eprint
  {http://arxiv.org/abs/2504.10604} {arXiv:2504.10604 [astro-ph.HE]}
  \BibitemShut {NoStop}%
\bibitem [{\citenamefont {Palenzuela}\ \emph {et~al.}(2022)\citenamefont
  {Palenzuela}, \citenamefont {Aguilera-Miret}, \citenamefont {Carrasco},
  \citenamefont {Ciolfi}, \citenamefont {Kalinani}, \citenamefont {Kastaun},
  \citenamefont {Mi{\~n}ano},\ and\ \citenamefont
  {Vigan{\`o}}}]{Palenzuela:2021gdo}%
  \BibitemOpen
  \bibfield  {author} {\bibinfo {author} {\bibfnamefont {C.}~\bibnamefont
  {Palenzuela}}, \bibinfo {author} {\bibfnamefont {R.}~\bibnamefont
  {Aguilera-Miret}}, \bibinfo {author} {\bibfnamefont {F.}~\bibnamefont
  {Carrasco}}, \bibinfo {author} {\bibfnamefont {R.}~\bibnamefont {Ciolfi}},
  \bibinfo {author} {\bibfnamefont {J.~V.}\ \bibnamefont {Kalinani}}, \bibinfo
  {author} {\bibfnamefont {W.}~\bibnamefont {Kastaun}}, \bibinfo {author}
  {\bibfnamefont {B.}~\bibnamefont {Mi{\~n}ano}}, \ and\ \bibinfo {author}
  {\bibfnamefont {D.}~\bibnamefont {Vigan{\`o}}},\ }\href {\doibase
  10.1103/PhysRevD.106.023013} {\bibfield  {journal} {\bibinfo  {journal}
  {Phys. Rev. D}\ }\textbf {\bibinfo {volume} {106}},\ \bibinfo {pages}
  {023013} (\bibinfo {year} {2022})},\ \Eprint
  {http://arxiv.org/abs/2112.08413} {arXiv:2112.08413 [gr-qc]} \BibitemShut
  {NoStop}%
\bibitem [{\citenamefont {Kiuchi}\ \emph {et~al.}(2018)\citenamefont {Kiuchi},
  \citenamefont {Kyutoku}, \citenamefont {Sekiguchi},\ and\ \citenamefont
  {Shibata}}]{Kiuchi:2017zzg}%
  \BibitemOpen
  \bibfield  {author} {\bibinfo {author} {\bibfnamefont {K.}~\bibnamefont
  {Kiuchi}}, \bibinfo {author} {\bibfnamefont {K.}~\bibnamefont {Kyutoku}},
  \bibinfo {author} {\bibfnamefont {Y.}~\bibnamefont {Sekiguchi}}, \ and\
  \bibinfo {author} {\bibfnamefont {M.}~\bibnamefont {Shibata}},\ }\href
  {\doibase 10.1103/PhysRevD.97.124039} {\bibfield  {journal} {\bibinfo
  {journal} {Phys. Rev. D}\ }\textbf {\bibinfo {volume} {97}},\ \bibinfo
  {pages} {124039} (\bibinfo {year} {2018})},\ \Eprint
  {http://arxiv.org/abs/1710.01311} {arXiv:1710.01311 [astro-ph.HE]}
  \BibitemShut {NoStop}%
\bibitem [{\citenamefont {{Kazantsev}}(1968)}]{Kazantsev:1968}%
  \BibitemOpen
  \bibfield  {author} {\bibinfo {author} {\bibfnamefont {A.~P.}\ \bibnamefont
  {{Kazantsev}}},\ }\href@noop {} {\bibfield  {journal} {\bibinfo  {journal}
  {Soviet Journal of Experimental and Theoretical Physics}\ }\textbf {\bibinfo
  {volume} {26}},\ \bibinfo {pages} {1031} (\bibinfo {year}
  {1968})}\BibitemShut {NoStop}%
\bibitem [{\citenamefont {Hayashi}\ \emph {et~al.}(2022)\citenamefont
  {Hayashi}, \citenamefont {Fujibayashi}, \citenamefont {Kiuchi}, \citenamefont
  {Kyutoku}, \citenamefont {Sekiguchi},\ and\ \citenamefont
  {Shibata}}]{Hayashi:2021oxy}%
  \BibitemOpen
  \bibfield  {author} {\bibinfo {author} {\bibfnamefont {K.}~\bibnamefont
  {Hayashi}}, \bibinfo {author} {\bibfnamefont {S.}~\bibnamefont
  {Fujibayashi}}, \bibinfo {author} {\bibfnamefont {K.}~\bibnamefont {Kiuchi}},
  \bibinfo {author} {\bibfnamefont {K.}~\bibnamefont {Kyutoku}}, \bibinfo
  {author} {\bibfnamefont {Y.}~\bibnamefont {Sekiguchi}}, \ and\ \bibinfo
  {author} {\bibfnamefont {M.}~\bibnamefont {Shibata}},\ }\href {\doibase
  10.1103/PhysRevD.106.023008} {\bibfield  {journal} {\bibinfo  {journal}
  {Phys. Rev. D}\ }\textbf {\bibinfo {volume} {106}},\ \bibinfo {pages}
  {023008} (\bibinfo {year} {2022})},\ \Eprint
  {http://arxiv.org/abs/2111.04621} {arXiv:2111.04621 [astro-ph.HE]}
  \BibitemShut {NoStop}%
\bibitem [{\citenamefont {Hayashi}\ \emph {et~al.}(2023)\citenamefont
  {Hayashi}, \citenamefont {Kiuchi}, \citenamefont {Kyutoku}, \citenamefont
  {Sekiguchi},\ and\ \citenamefont {Shibata}}]{Hayashi:2022cdq}%
  \BibitemOpen
  \bibfield  {author} {\bibinfo {author} {\bibfnamefont {K.}~\bibnamefont
  {Hayashi}}, \bibinfo {author} {\bibfnamefont {K.}~\bibnamefont {Kiuchi}},
  \bibinfo {author} {\bibfnamefont {K.}~\bibnamefont {Kyutoku}}, \bibinfo
  {author} {\bibfnamefont {Y.}~\bibnamefont {Sekiguchi}}, \ and\ \bibinfo
  {author} {\bibfnamefont {M.}~\bibnamefont {Shibata}},\ }\href {\doibase
  10.1103/PhysRevD.107.123001} {\bibfield  {journal} {\bibinfo  {journal}
  {Phys. Rev. D}\ }\textbf {\bibinfo {volume} {107}},\ \bibinfo {pages}
  {123001} (\bibinfo {year} {2023})},\ \Eprint
  {http://arxiv.org/abs/2211.07158} {arXiv:2211.07158 [astro-ph.HE]}
  \BibitemShut {NoStop}%
\bibitem [{\citenamefont {Hayashi}\ \emph {et~al.}(2025)\citenamefont
  {Hayashi}, \citenamefont {Kiuchi}, \citenamefont {Kyutoku}, \citenamefont
  {Sekiguchi},\ and\ \citenamefont {Shibata}}]{Hayashi:2024jwt}%
  \BibitemOpen
  \bibfield  {author} {\bibinfo {author} {\bibfnamefont {K.}~\bibnamefont
  {Hayashi}}, \bibinfo {author} {\bibfnamefont {K.}~\bibnamefont {Kiuchi}},
  \bibinfo {author} {\bibfnamefont {K.}~\bibnamefont {Kyutoku}}, \bibinfo
  {author} {\bibfnamefont {Y.}~\bibnamefont {Sekiguchi}}, \ and\ \bibinfo
  {author} {\bibfnamefont {M.}~\bibnamefont {Shibata}},\ }\href {\doibase
  10.1103/PhysRevLett.134.211407} {\bibfield  {journal} {\bibinfo  {journal}
  {Phys. Rev. Lett.}\ }\textbf {\bibinfo {volume} {134}},\ \bibinfo {pages}
  {211407} (\bibinfo {year} {2025})},\ \Eprint
  {http://arxiv.org/abs/2410.10958} {arXiv:2410.10958 [astro-ph.HE]}
  \BibitemShut {NoStop}%
\bibitem [{\citenamefont {Held}\ and\ \citenamefont
  {Mamatsashvili}(2022)}]{Held:2022gds}%
  \BibitemOpen
  \bibfield  {author} {\bibinfo {author} {\bibfnamefont {L.~E.}\ \bibnamefont
  {Held}}\ and\ \bibinfo {author} {\bibfnamefont {G.}~\bibnamefont
  {Mamatsashvili}},\ }\href {\doibase 10.1093/mnras/stac2656} {\bibfield
  {journal} {\bibinfo  {journal} {Mon. Not. Roy. Astron. Soc.}\ }\textbf
  {\bibinfo {volume} {517}},\ \bibinfo {pages} {2309} (\bibinfo {year}
  {2022})},\ \Eprint {http://arxiv.org/abs/2206.00497} {arXiv:2206.00497
  [astro-ph.HE]} \BibitemShut {NoStop}%
\bibitem [{FUG()}]{FUGAKU2026D}%
  \BibitemOpen
  \href@noop {} {}\bibinfo {note}
  {\url{http://www2.yukawa.kyoto-u.ac.jp/~kenta.kiuchi/anime/FUGAKU2026D/out_yuv420p_3D.mp4}}\BibitemShut
  {NoStop}%
\bibitem [{Note4()}]{Note4}%
  \BibitemOpen
  \bibinfo {note} {Strictly speaking, the decrease of $\chi =J_{\protect \rm
  BH}/M_{\protect \rm BH}^2$ does not necessarily mean the black-hole spin down
  because the black-hole mass could increase due to the mass accretion. We
  confirm that $J_{\protect \rm BH}$ decreases, i.e., the spin-down (see the
  Supplemental Material).}\BibitemShut {Stop}%
\bibitem [{\citenamefont {Fujibayashi}\ \emph {et~al.}(2020)\citenamefont
  {Fujibayashi}, \citenamefont {Shibata}, \citenamefont {Wanajo}, \citenamefont
  {Kiuchi}, \citenamefont {Kyutoku},\ and\ \citenamefont
  {Sekiguchi}}]{Fujibayashi:2020qda}%
  \BibitemOpen
  \bibfield  {author} {\bibinfo {author} {\bibfnamefont {S.}~\bibnamefont
  {Fujibayashi}}, \bibinfo {author} {\bibfnamefont {M.}~\bibnamefont
  {Shibata}}, \bibinfo {author} {\bibfnamefont {S.}~\bibnamefont {Wanajo}},
  \bibinfo {author} {\bibfnamefont {K.}~\bibnamefont {Kiuchi}}, \bibinfo
  {author} {\bibfnamefont {K.}~\bibnamefont {Kyutoku}}, \ and\ \bibinfo
  {author} {\bibfnamefont {Y.}~\bibnamefont {Sekiguchi}},\ }\href {\doibase
  10.1103/PhysRevD.101.083029} {\bibfield  {journal} {\bibinfo  {journal}
  {Phys. Rev. D}\ }\textbf {\bibinfo {volume} {101}},\ \bibinfo {pages}
  {083029} (\bibinfo {year} {2020})},\ \Eprint
  {http://arxiv.org/abs/2001.04467} {arXiv:2001.04467 [astro-ph.HE]}
  \BibitemShut {NoStop}%
\bibitem [{Note5()}]{Note5}%
  \BibitemOpen
  \bibinfo {note} {The lifetime of the hypermassive neutron star is $\approx
  16$--$17~{\protect \rm ms}$, and the black hole mass and the non-dimensional
  spin are $\approx 2.54M_\odot $ and $0.62$--$0.66$, respectively, in this
  model. The accretion torus mass is $0.060$--$0.075M_\odot $ at $\approx
  30~{\protect \rm ms}$ after the black hole formation. The merger remnant
  resembles one in the Letter.}\BibitemShut {Stop}%
\bibitem [{\citenamefont {Kip S.~Thorne}(1986)}]{Membrane}%
  \BibitemOpen
  \bibfield  {author} {\bibinfo {author} {\bibfnamefont {D.~A.~M.}\
  \bibnamefont {Kip S.~Thorne}, \bibfnamefont {Richard H.~Price}},\ }\href@noop
  {} {\emph {\bibinfo {title} {{Black holes. The membrane paradigm}}}}\
  (\bibinfo  {publisher} {Yale University Press},\ \bibinfo {year}
  {1986})\BibitemShut {NoStop}%
\bibitem [{\citenamefont {Lee}\ \emph {et~al.}(2000)\citenamefont {Lee},
  \citenamefont {Wijers},\ and\ \citenamefont {Brown}}]{Lee:1999se}%
  \BibitemOpen
  \bibfield  {author} {\bibinfo {author} {\bibfnamefont {H.~K.}\ \bibnamefont
  {Lee}}, \bibinfo {author} {\bibfnamefont {R.~A. M.~J.}\ \bibnamefont
  {Wijers}}, \ and\ \bibinfo {author} {\bibfnamefont {G.~E.}\ \bibnamefont
  {Brown}},\ }\href {\doibase 10.1016/S0370-1573(99)00084-8} {\bibfield
  {journal} {\bibinfo  {journal} {Phys. Rept.}\ }\textbf {\bibinfo {volume}
  {325}},\ \bibinfo {pages} {83} (\bibinfo {year} {2000})},\ \Eprint
  {http://arxiv.org/abs/astro-ph/9906213} {arXiv:astro-ph/9906213} \BibitemShut
  {NoStop}%
\bibitem [{\citenamefont {Tchekhovskoy}\ \emph {et~al.}(2011)\citenamefont
  {Tchekhovskoy}, \citenamefont {Narayan},\ and\ \citenamefont
  {McKinney}}]{Tchekhovskoy:2011zx}%
  \BibitemOpen
  \bibfield  {author} {\bibinfo {author} {\bibfnamefont {A.}~\bibnamefont
  {Tchekhovskoy}}, \bibinfo {author} {\bibfnamefont {R.}~\bibnamefont
  {Narayan}}, \ and\ \bibinfo {author} {\bibfnamefont {J.~C.}\ \bibnamefont
  {McKinney}},\ }\href {\doibase 10.1111/j.1745-3933.2011.01147.x} {\bibfield
  {journal} {\bibinfo  {journal} {Mon. Not. Roy. Astron. Soc.}\ }\textbf
  {\bibinfo {volume} {418}},\ \bibinfo {pages} {L79} (\bibinfo {year}
  {2011})},\ \Eprint {http://arxiv.org/abs/1108.0412} {arXiv:1108.0412
  [astro-ph.HE]} \BibitemShut {NoStop}%
\bibitem [{\citenamefont {Lyutikov}\ and\ \citenamefont
  {McKinney}(2011)}]{Lyutikov:2011tk}%
  \BibitemOpen
  \bibfield  {author} {\bibinfo {author} {\bibfnamefont {M.}~\bibnamefont
  {Lyutikov}}\ and\ \bibinfo {author} {\bibfnamefont {J.~C.}\ \bibnamefont
  {McKinney}},\ }\href {\doibase 10.1103/PhysRevD.84.084019} {\bibfield
  {journal} {\bibinfo  {journal} {Phys. Rev. D}\ }\textbf {\bibinfo {volume}
  {84}},\ \bibinfo {pages} {084019} (\bibinfo {year} {2011})},\ \Eprint
  {http://arxiv.org/abs/1109.0584} {arXiv:1109.0584 [astro-ph.HE]} \BibitemShut
  {NoStop}%
\bibitem [{\citenamefont {Beaudoin}\ \emph {et~al.}(2026)\citenamefont
  {Beaudoin}, \citenamefont {Ujevic}, \citenamefont {Jaeger}, \citenamefont
  {Neuweiler}, \citenamefont {Gieg}, \citenamefont {Kiuchi},\ and\
  \citenamefont {Dietrich}}]{Beaudoin:2026kka}%
  \BibitemOpen
  \bibfield  {author} {\bibinfo {author} {\bibfnamefont {M.}~\bibnamefont
  {Beaudoin}}, \bibinfo {author} {\bibfnamefont {M.}~\bibnamefont {Ujevic}},
  \bibinfo {author} {\bibfnamefont {R.}~\bibnamefont {Jaeger}}, \bibinfo
  {author} {\bibfnamefont {A.}~\bibnamefont {Neuweiler}}, \bibinfo {author}
  {\bibfnamefont {H.}~\bibnamefont {Gieg}}, \bibinfo {author} {\bibfnamefont
  {K.}~\bibnamefont {Kiuchi}}, \ and\ \bibinfo {author} {\bibfnamefont
  {T.}~\bibnamefont {Dietrich}},\ }\href {\doibase 10.1103/xg9g-bnht}
  {\bibfield  {journal} {\bibinfo  {journal} {Phys. Rev. D}\ }\textbf {\bibinfo
  {volume} {114}},\ \bibinfo {pages} {103003} (\bibinfo {year} {2026})},\
  \Eprint {http://arxiv.org/abs/2607.11670} {arXiv:2607.11670 [astro-ph.HE]}
  \BibitemShut {NoStop}%
\bibitem [{\citenamefont {Held}\ \emph {et~al.}(2024)\citenamefont {Held},
  \citenamefont {Mamatsashvili},\ and\ \citenamefont {Pessah}}]{Held:2023yre}%
  \BibitemOpen
  \bibfield  {author} {\bibinfo {author} {\bibfnamefont {L.~E.}\ \bibnamefont
  {Held}}, \bibinfo {author} {\bibfnamefont {G.}~\bibnamefont {Mamatsashvili}},
  \ and\ \bibinfo {author} {\bibfnamefont {M.~E.}\ \bibnamefont {Pessah}},\
  }\href {\doibase 10.1093/mnras/stae929} {\bibfield  {journal} {\bibinfo
  {journal} {Mon. Not. Roy. Astron. Soc.}\ }\textbf {\bibinfo {volume} {530}},\
  \bibinfo {pages} {2232} (\bibinfo {year} {2024})},\ \Eprint
  {http://arxiv.org/abs/2310.00453} {arXiv:2310.00453 [astro-ph.HE]}
  \BibitemShut {NoStop}%
\bibitem [{\citenamefont {Gourgoulhon}(2007)}]{Gourgoulhon:2007ue}%
  \BibitemOpen
  \bibfield  {author} {\bibinfo {author} {\bibfnamefont {E.}~\bibnamefont
  {Gourgoulhon}},\ }\href@noop {} {\  (\bibinfo {year} {2007})},\ \Eprint
  {http://arxiv.org/abs/gr-qc/0703035} {arXiv:gr-qc/0703035} \BibitemShut
  {NoStop}%
\bibitem [{\citenamefont {Shibata}(2016)}]{Shibata-textbook}%
  \BibitemOpen
  \bibfield  {author} {\bibinfo {author} {\bibfnamefont {M.}~\bibnamefont
  {Shibata}},\ }\href@noop {} {\emph {\bibinfo {title} {{Numerical
  Relativity}}}}\ (\bibinfo  {publisher} {World Scientific Publishing
  Company},\ \bibinfo {year} {2016})\BibitemShut {NoStop}%
\bibitem [{Note6()}]{Note6}%
  \BibitemOpen
  \bibinfo {note} {We factor out the contributions from the gravitational
  waves, the neutrino, and the black hole by limiting the integration
  volume/only taking into account the stress-energy tensor for the
  magnetohydrodynamics fluid.}\BibitemShut {Stop}%
\bibitem [{\citenamefont {Kiuchi}\ \emph {et~al.}(2009)\citenamefont {Kiuchi},
  \citenamefont {Sekiguchi}, \citenamefont {Shibata},\ and\ \citenamefont
  {Taniguchi}}]{Kiuchi:2009jt}%
  \BibitemOpen
  \bibfield  {author} {\bibinfo {author} {\bibfnamefont {K.}~\bibnamefont
  {Kiuchi}}, \bibinfo {author} {\bibfnamefont {Y.}~\bibnamefont {Sekiguchi}},
  \bibinfo {author} {\bibfnamefont {M.}~\bibnamefont {Shibata}}, \ and\
  \bibinfo {author} {\bibfnamefont {K.}~\bibnamefont {Taniguchi}},\ }\href
  {\doibase 10.1103/PhysRevD.80.064037} {\bibfield  {journal} {\bibinfo
  {journal} {Phys. Rev. D}\ }\textbf {\bibinfo {volume} {80}},\ \bibinfo
  {pages} {064037} (\bibinfo {year} {2009})},\ \Eprint
  {http://arxiv.org/abs/0904.4551} {arXiv:0904.4551 [gr-qc]} \BibitemShut
  {NoStop}%
\bibitem [{\citenamefont {Hawley}\ \emph {et~al.}(2011)\citenamefont {Hawley},
  \citenamefont {Guan},\ and\ \citenamefont {Krolik}}]{Hawley:2011tq}%
  \BibitemOpen
  \bibfield  {author} {\bibinfo {author} {\bibfnamefont {J.~F.}\ \bibnamefont
  {Hawley}}, \bibinfo {author} {\bibfnamefont {X.}~\bibnamefont {Guan}}, \ and\
  \bibinfo {author} {\bibfnamefont {J.~H.}\ \bibnamefont {Krolik}},\ }\href
  {\doibase 10.1088/0004-637X/738/1/84} {\bibfield  {journal} {\bibinfo
  {journal} {Astrophys. J.}\ }\textbf {\bibinfo {volume} {738}},\ \bibinfo
  {pages} {84} (\bibinfo {year} {2011})},\ \Eprint
  {http://arxiv.org/abs/1103.5987} {arXiv:1103.5987 [astro-ph.HE]} \BibitemShut
  {NoStop}%
\bibitem [{\citenamefont {Gralla}\ and\ \citenamefont
  {Jacobson}(2014)}]{gralla2014spacetime}%
  \BibitemOpen
  \bibfield  {author} {\bibinfo {author} {\bibfnamefont {S.~E.}\ \bibnamefont
  {Gralla}}\ and\ \bibinfo {author} {\bibfnamefont {T.}~\bibnamefont
  {Jacobson}},\ }\href@noop {} {\bibfield  {journal} {\bibinfo  {journal}
  {Monthly Notices of the Royal Astronomical Society}\ }\textbf {\bibinfo
  {volume} {445}},\ \bibinfo {pages} {2500} (\bibinfo {year}
  {2014})}\BibitemShut {NoStop}%
\end{thebibliography}%

\end{document}